\documentclass[aps,pre,twocolumn,10pt,amsmath,amssymb,nofootinbib,nobibnotes,floatfix]{revtex4-2}
\usepackage{bm}
\usepackage{xcolor}
\usepackage{hyperref}
\usepackage{microtype}
\usepackage{graphicx}
\hypersetup{colorlinks=true,allcolors=black,
pdftitle={Thermodynamics of Finite Systems with Arbitrary Dynamics},
pdfauthor={Mingnan Ding}}
\newcommand{\dd}{\mathrm d}
\newcommand{\md}{\mathrm{md}}
\newcommand{\KL}{D_{\mathrm{KL}}}

\newcommand{\be}{\begin{equation}}
\newcommand{\ee}{\end{equation}}
\newcommand{\ba}{\begin{eqnarray}}
\newcommand{\ea}{\end{eqnarray}}

\begin{document}
\title{Thermodynamics of Finite Systems with Arbitrary Dynamics}
\author{Mingnan Ding}
\email{dmnphy0@gmail.com}
\affiliation{DAMTP, Centre for Mathematical Sciences, University of Cambridge, Wilberforce Road, Cambridge CB3 0WA, United Kingdom}
\date{December 24, 2026}
\begin{abstract}
Irreversibility is usually linked to the thermodynamic limit or to a large heat bath, yet it already appears in systems of a few particles. Here we construct a thermodynamics for finite systems with arbitrary dynamics, including dissipative and stochastic dynamics, and use it to understand how irreversibility arises. The conditional phase-space volume (CPV) counts the microstates compatible with given values of selected macroscopic variables. Its logarithm gives the Boltzmann entropy of a single system, and its dependence on energy defines heat and temperature. With the CPV as the measure, the Gibbs entropy of the selected variables is the microscopic dynamical entropy (MDE). The motion itself transports the CPV, so that the measure depends on time. The change of the MDE is then the entropy production alone, because the deterministic pumping of entropy is already contained in the CPV. A string that damps a particle shows that this is more than a construction: the outgoing wave carries away exactly the phase-space area that the particle loses. The CPV thus records a real change in the phase space of the unmonitored variables. The MDE grows when information passes from the selected variables to the others, or when noise spreads the probability relative to the CPV, and it can decrease only if the information returns. The maximum work that a finite system can deliver in contact with a heat bath is fixed by its mean energy and the MDE. We derive it without first defining an entropy, so that work can measure entropy differences. The first and second laws and the fluctuation relations hold for systems of any size, but the zeroth law in general cannot, whatever the definition of temperature: in separate pairwise contacts, the mean heat transfers between three samples of the same gas can form a cycle. In quantum mechanics the CPV is an operator defined before any measurement is chosen.
\end{abstract}
\maketitle
\raggedbottom

\section{Introduction}
\label{sec:intro}
Irreversibility requires neither the thermodynamic limit nor a large heat bath. It arises when we describe a system by only some of its variables. When the partition confining ten hard disks to the left half of a box is removed, their centroid tends to move towards the centre, although no force pulls it there, because far more configurations place it near the centre than near a wall [Fig.~\ref{fig:box}(a)]. The motion of all the disks is reversible and conserves the Gibbs entropy of their full distribution, but the entropy of the two variables that we select, the centroid and the total energy, can grow~\cite{Gibbs1902}. If every velocity is reversed after the expansion~\cite{Loschmidt1876}, the gas returns to the left half, and this entropy falls back to its initial value. There is no contradiction. The entropy grows because information about the initial state passes from the two variables to all the others. The reversal leaves the two variables unchanged but brings this information back.

To describe this growth we need the entropy of the selected variables $r$, and we cannot write it down without a measure. The expression $-\int\dd r\,P\log P$ for their probability density $P(r)$ changes with the choice of coordinates~\cite{Jaynes1968}, and it treats all positions of the centroid alike, although some are compatible with far more microstates than others. The Gibbs entropy, however, has contained a measure from the start. It is defined on phase space, which has a volume of its own, given by the symplectic form. In canonical variables this volume has unit density, and the measure therefore does not appear in the usual expression $-\int\dd q\,\dd p\,\rho\log\rho$. In other variables it does. If we keep only the variables $r$, the measure is $\dd\mu=\Omega(r)\,\dd r$, where $\Omega(r)$ is the phase-space volume of all the microstates compatible with $r$, per unit $\dd r$. We treat these microstates alike, each with the same probability density $\tilde p(r)$ in phase space, and the Gibbs entropy becomes $-\int\dd\mu\,\tilde p\log\tilde p$. This is its general form, and it has the same value in all coordinates. Written with the density $P$ of $r$ itself, $P\,\dd r=\tilde p\,\dd\mu$, it takes the more familiar form of a relative entropy, $-\int\dd r\,P\log(P/\Omega)$. Ding and Cates~\cite{MDE1,MDE2} introduced this measure, the conditional phase-space volume (CPV), and this entropy, the microscopic dynamical entropy (MDE), for finite Hamiltonian systems. In the following we refer to these two papers as MDE~I and II.

In a Hamiltonian system the symplectic form supplies the measure, and the motion preserves it. For many other systems we do not even know a Hamiltonian, but only the equations of motion of a few variables, which may be dissipative or stochastic. There is then no symplectic form that supplies the measure. It is enough, however, to specify the CPV at preparation, because the motion itself transports it. This extends the Gibbs entropy to arbitrary variables and dynamics. The CPV belongs to the individual system, the probability to an ensemble, and the thermodynamics of a single system is contained in the CPV. Its logarithm is the Boltzmann entropy, its dependence on energy defines heat and temperature, and its transport records the entropy that nonconservative forces pump out. Irreversibility is the spreading of the probability relative to the CPV. On this basis we construct a thermodynamics for finite systems with arbitrary dynamics, and use it to understand how their irreversibility arises. The first and second laws and the fluctuation relations hold for systems of any size. The zeroth law, however, cannot hold in general, whatever the definition of temperature.

Our construction achieves the following. (i)~Under invertible motion only one evolution of the measure conserves the MDE of every ensemble, namely its transport by the motion (Secs.~\ref{sec:transport} and~\ref{sec:transported}). If only some of the variables are selected, the MDE grows because information passes to the others, and it can decrease only if this information returns (Sec.~\ref{sec:closure}). (ii)~The maximum work that can be drawn by acting on the selected variables determines their entropy, however strongly they are coupled to the others, and this entropy is the MDE. Differences of entropy, and the relative numbers of microstates of two states, can thus be measured as differences of work. Without a heat bath the MDE still limits the work (Sec.~\ref{sec:work}). (iii)~At short times Hamiltonian and stochastic dynamics produce entropy in the same way: the CPV tells us how many microstates a region contains, the fluctuations of the motion determine how far the system spreads, and the two together fix how fast the entropy grows (Sec.~\ref{sec:langevin}). (iv)~The transported CPV records the entropy that a nonconservative force pumps out of a system. When a string damps a particle, the outgoing wave carries away precisely the symplectic area lost by the particle, and the transported CPV is the area of particle and wave together per unit area of the particle (Secs.~\ref{sec:pumped} and~\ref{sec:string}). (v)~The housekeeping entropy belongs to a slow variable that has not been selected, such as the division of energy between two reservoirs (Secs.~\ref{sec:langevin} and~\ref{sec:two-reservoirs}). (vi)~The zeroth law in general fails for finite systems. Zero mean heat exchange is not transitive, and in separate pairwise contacts the mean heat transfers between three samples of the same molecular gas can form a cycle. No temperature assigned to each body separately then predicts the direction of every transfer (Sec.~\ref{sec:small-T}). This answers in the negative the general question of Hilbert, H\"anggi and Dunkel~\cite{HilbertHanggiDunkel2014,HanggiHilbertDunkel2016}, who found counterexamples for several proposed temperatures, including the Gibbs (volume) and the Boltzmann (surface) temperature. For a body in contact with gases of all sizes, a temperature that predicts every direction exists if and only if the density of states of the body is a power law of its energy (Sec.~\ref{sec:gas-criterion}). The definitions of the CPV and the MDE for Hamiltonian systems, the division of energy between a system and a finite bath with its Clausius relation, and the fluctuation relations are taken from MDE~I and II and extended here to non-Hamiltonian motion.

Stochastic thermodynamics~\cite{Jarzynski2011,Seifert2012} obtains the entropy of the environment from the heat that a system exchanges with baths of given temperatures. Here the system includes its bath, which may be finite and strongly coupled~\cite{TalknerHanggi2020}, and one measure gives the entropy of both. Classically the MDE is an observational entropy~\cite{Safranek2019,Safranek2021}. In quantum mechanics the CPV becomes an operator and the two entropies differ, because observational entropy refers to a chosen measurement and the CPV does not (Sec.~\ref{sec:quantum}). The MDE is also a relevant entropy in the sense of projection methods~\cite{Grabert1982,Balian1999}. What is new is how the phase-space volumes in it evolve. The transported volume is the metric factor of non-Hamiltonian molecular dynamics~\cite{TuckermanLiuCiccottiMartyna2001}, where the freedom in the initial volume has led to doubts about the physical meaning of the conserved entropy~\cite{Ezra2004}. Here the preparation fixes this volume, and a microscopic model of friction shows what it measures (Sec.~\ref{sec:string}).

The equations of motion alone do not determine the thermodynamics. We must also choose the variables and count the microstates at preparation. The choice of variables decides how much work can be extracted from the same gas, and the counting decides how much entropy the same motion produces (Sec.~\ref{sec:examples}).

The paper is organized as follows. In Sec.~\ref{sec:single-cpv} we define the CPV of a single system, let the motion transport it and show that it contains the pumped entropy. In Sec.~\ref{sec:ensembles} we obtain the MDE by counting the microstates of many copies and from the maximum work, and derive its conservation, its growth and the fluctuation relations. Section~\ref{sec:thermo} defines heat, work and temperature for a finite system. Section~\ref{sec:small-T} treats the exchange of heat between finite systems and the failure of the zeroth law. Section~\ref{sec:examples} applies the theory to a gas of hard disks, a particle damped by a string, a particle coupled to two reservoirs and a population of phase oscillators. Section~\ref{sec:quantum} extends it to quantum systems, compares the MDE with observational entropy and calculates the work that can be extracted from a qubit. We conclude in Sec.~\ref{sec:discussion}. The Appendices contain proofs, details of the calculations and further examples.

\section{The CPV of a single system}
\label{sec:single-cpv}
In this Section we define the CPV of a single system, without reference to an ensemble, and let the motion transport it. By arbitrary dynamics we mean any motion for which we know how states are carried from one time to another, through an invertible flow of the microstates or through a transition kernel for the selected variables. One further input is needed, the counting measure at preparation, which the equations of motion do not supply. Some results need more. If the other variables start in conditional equilibrium, that is, uniformly distributed over the microstates compatible with the selected ones, the MDE never falls below its initial value (Sec.~\ref{sec:closure}). If probability and CPV share a transition kernel, it does not decrease (Secs.~\ref{sec:closure} and~\ref{sec:stochastic}). The fluctuation relations also require a time reversal (Sec.~\ref{sec:ft}), heat and temperature require an energy with the weights of its shells (Sec.~\ref{sec:thermo}), and the maximum work requires a heat bath (Sec.~\ref{sec:work}).

\subsection{Definition, Boltzmann entropy and visiting frequencies}
\label{sec:function}
Let $X$ denote the variables selected for study, usually macroscopic variables or an order parameter, and $Y$ the remaining, unmonitored degrees of freedom. As in MDE~II, $X$ and $Y$ need not be spatially separate parts of the system, and $X$ need not consist of canonical coordinates and momenta. More generally $r=\mathcal R_t(\Gamma)$ denotes all the selected variables, which may include the total energy as well as $X$. To count microstates we need a positive measure $\dd\mu^\Gamma_t=\Omega_\Gamma(\Gamma,t)\,\dd\Gamma$ on the microscopic phase space, the counting measure, whose integral over the whole space need not be finite. The volume $\mu(A)$ of a set $A$ of reduced states is the volume of all the microstates with $\mathcal R_t(\Gamma)\in A$, and its density with respect to $\dd r$ is the CPV
\begin{equation}
 \Omega_r(r,t)=\int\dd\Gamma\,\Omega_\Gamma(\Gamma,t)\,\delta[r-\mathcal R_t(\Gamma)].
 \label{eq:fiber}
\end{equation}
We write $\dd\mu=\Omega_r\,\dd r$ and usually omit the subscript $r$. A small cell of coordinate volume $\delta V$ about $r$ thus represents the phase-space volume $\Omega_r\,\delta V$, and for discrete microstates of unit weight the CPV is simply the degeneracy of $r$. The CPV of a function $u=\mathcal U(r)$ follows by integrating $\Omega_r$ at fixed $u$, and different levels of coarse-graining lead to different entropies.

\begin{figure*}[t]
\centering
\includegraphics[width=\textwidth]{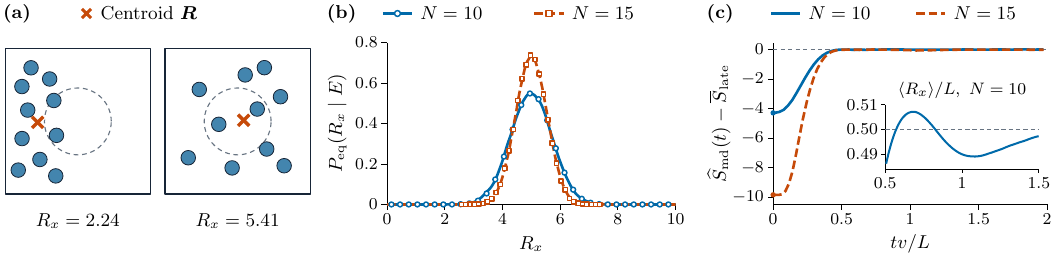}
\caption{Centroid of hard disks of radius $a=0.5$ in a square of side $L=10$. (a)~Two schematic configurations of ten disks. Crosses mark the centroids $\bm R$. Many more configurations have their centroid near the centre of the box (dashed circle) than near a wall. (b)~Marginal equilibrium density of $R_x$. Lines give the frequencies from a single molecular dynamics trajectory for each $N$. Symbols give the marginal of $\Omega_{\bm R E}/Z$ from Monte Carlo integration (every third point shown). (c)~Estimated MDE of the centroid measured from its late-time mean after release from the left half of the box, $v=(E/Nm)^{1/2}$. The dots at $t=0$ use the initial configurations. The inset shows $\langle R_x\rangle/L$ against $tv/L$ for ten disks. Panel (a) is adapted from Fig.~2 of Ref.~\cite{MDE1}. Panels (b) and (c) use the data of Figs.~3 and 4 of Ref.~\cite{MDE1}, also used in Fig.~1 of Ref.~\cite{MDE2}. The time windows and choice of zero in (c) are described in Appendix~\ref{app:simulation}.}
\label{fig:box}
\end{figure*}

For a Hamiltonian system the counting measure is the Liouville measure, with $\Omega_\Gamma=1$ in canonical coordinates. Taking $r=(X,E)$, with $\mathcal X(\Gamma)$ the microscopic expression for $X$ and $\mathcal H_\lambda(\Gamma)$ the full Hamiltonian at control parameter $\lambda$, we obtain the CPV of MDE~I and II,
\begin{equation}
 \Omega_{XE}(X,E;\lambda)=\int\dd\Gamma\,\delta[X-\mathcal X(\Gamma)]\,\delta[E-\mathcal H_\lambda(\Gamma)].
 \label{eq:energy-count}
\end{equation}
For $\dd\Gamma=\dd X\dd Y$ this is $\int\dd Y\,\delta[E-H_{XY}(X,Y;\lambda)]$, the volume per unit energy available to $Y$ at fixed $X$, denoted by $\Omega_Y(x,E)$ in MDE~I and II. Equal volumes in $X$ generally correspond to unequal volumes in the full phase space (Fig.~\ref{fig:box}).

\label{sec:state-entropy}
If all we know about an individual system is that $r$ lies in a cell $A$, its Boltzmann entropy is the logarithm of the phase-space volume of the compatible microstates. For a cell of any size, and for a small cell of coordinate volume $1/\delta_r$, this gives
\begin{equation}
 s_A=\log\int_A\dd r\,\Omega_r(r),\quad
 s_r=\log\Omega_r(r,t)-\log\delta_r(r),
 \label{eq:state-entropy}
\end{equation}
where $\delta_r$ is the probability density of a system known to lie in the small cell. Both $\Omega_r$ and $\delta_r$ change with the choice of coordinates, but their ratio does not. This counting goes back to Boltzmann~\cite{Lebowitz1993,GoldsteinLebowitz2004}, and related constructions occur in fluctuation theory~\cite{Einstein1910}, irreversible thermodynamics~\cite{Onsager1931} and projection methods~\cite{Zwanzig1961,Grabert1982}.

\label{sec:equilibrium}
The CPV also gives the equilibrium distribution of $X$ on an energy shell, as in MDE~I. Let $Z(E,\lambda)=\int\dd X\,\Omega_{XE}(X,E;\lambda)$ be finite and nonzero. Integrating the microcanonical distribution over the unmonitored variables gives the equilibrium distribution $P_{\rm eq}$. If the microscopic dynamics is ergodic on the shell, the fraction of time that $X$ spends in a set $A$ along a single trajectory agrees with it for almost every initial microstate,
\begin{equation}
 \begin{aligned}
 P_{\rm eq}(X|E)&=\frac{\Omega_{XE}(X,E;\lambda)}{Z(E,\lambda)},\\
 \lim_{T\to\infty}\frac{1}{T}\int_0^T\dd t\,\mathbf 1_A(X_t)&=\int_A\dd X\,P_{\rm eq}(X|E).
 \end{aligned}
 \label{eq:microcanonical-reference}
\end{equation}
This is the form taken here by Einstein's fluctuation formula $P\propto e^S$~\cite{Einstein1910}, and Fig.~\ref{fig:box}(b) compares the two sides for the centroid of the gas. Additional conserved quantities $C$ prevent ergodicity on the energy shell. If they affect the reduced dynamics, we have to select them as well, with a further factor $\delta[C-\mathcal C(\Gamma)]$ in Eq.~\eqref{eq:energy-count}, or fix their values at the outset. The normalized CPV at given $(E,C)$ then gives the visiting frequencies if the motion is ergodic at these values. In the linear Zwanzig model discussed in MDE~I, for example, specifying $E$ alone gives incorrect frequencies~\cite{MDE1}. More generally, a single trajectory samples only the ergodic component in which it was prepared, and the weights of different components in an ensemble depend on how the ensemble was prepared.

On one energy shell the normalization of the CPV is a matter of convention, and we may use $\Omega_{XE}/Z$. To define a temperature (Sec.~\ref{sec:heat}) or to predict how two bodies divide their energy (Sec.~\ref{sec:cyclic-heat}), however, we must keep the relative weights of different shells. The weight $\dd\nu(E)=Z(E,\lambda)\,\dd E$ of an energy interval is part of the counting measure, and need not coincide with the energy distribution of the preparation.

\subsection{Transported CPV}
\label{sec:transport}
Hamiltonian motion preserves the Liouville measure, whereas a nonconservative force such as friction can change it. For general dynamics we therefore specify the counting measure at preparation and let the motion transport it. Let $K_{t,s}(r|r')$ be the transition kernel for $r$ from time $s$ to time $t$, where $r$ may comprise all the microscopic variables, $r=\Gamma$, or only selected variables whose equations of motion are given. The CPV $\Omega_s$ at preparation then determines the {\em transported CPV}
\begin{equation}
 \Omega^{\rm tr}_t(r)=\int\dd r'\,K_{t,s}(r|r')\,\Omega_s(r').
 \label{eq:general-transport}
\end{equation}
For stochastic dynamics it obeys the same Fokker--Planck equation as a probability density (Sec.~\ref{sec:stochastic}). In the rest of this subsection we consider smooth deterministic dynamics, $\dot r=v(r,t)$. A small cell that moves from $r_s$ to $r_t$ then changes its coordinate volume $\delta V$ but keeps its phase-space volume $\Omega^{\rm tr}\delta V$, and therefore
\begin{align}
 \frac{\Omega_t^{\rm tr}(r_t)}{\Omega_s(r_s)}&=\frac{\delta V_s}{\delta V_t}=\exp\Big[-\int_s^t\dd\tau\,\nabla\!\cdot v(r_\tau,\tau)\Big],
 \label{eq:cc-jac}\\
 \partial_t\Omega_t^{\rm tr}&=-\nabla\!\cdot(\Omega_t^{\rm tr}v),
 \label{eq:moving}
\end{align}
where the second line follows by differentiating the first. The CPV is thus carried like the density of a compressible fluid, and for Hamiltonian dynamics in canonical coordinates it stays constant along the motion by Liouville's theorem. If the flow cannot be continued backwards to the preparation time from every point, the transported CPV vanishes outside the region reached. Equation~\eqref{eq:moving} is the defining equation of a Jacobi last multiplier~\cite{Jacobi1844,NucciLeach2002}, and the standard equation for the invariant phase-space measure of non-Hamiltonian dynamics such as thermostatted molecular dynamics~\cite{Tuckerman1999,Ramshaw2002,Ezra2004,Tarasov2005}.

If the dynamics is known for the complete microscopic state, as a smooth invertible flow $\dot\Gamma=V_t(\Gamma)$, the counting density $\Omega_\Gamma(\Gamma,t)$ is the transported CPV with $r=\Gamma$. Changing the integration variable in Eq.~\eqref{eq:fiber} to the initial state then gives
\begin{equation}
 \Omega_r(r,t)=\int\dd\Gamma_s\,\Omega_\Gamma(\Gamma_s,s)\,\delta[r-\mathcal R_t(\Gamma_t)],
 \label{eq:count-from-trajectories}
\end{equation}
in which each initial volume element contributes its volume at the value of $r$ that it reaches. Since Hamiltonian dynamics carries the Liouville measure into itself, the transported CPV of $r=(X,E)$ is at every time Eq.~\eqref{eq:energy-count} at the instantaneous control $\lambda(t)$. By Eq.~\eqref{eq:moving} for $\Omega_\Gamma$, if boundary terms vanish, $\Omega_r$ obeys the continuity equation $\partial_t\Omega_r=-\partial_i(\Omega_r\langle\dot r_i\rangle^0_{r,t})$, where $\langle\,\cdot\,\rangle^0_{r,t}$ is the average over the microstates compatible with $r$, weighted by $\Omega_\Gamma$. For Hamiltonian motion with $r=(X,E)$ and $\mathcal X$ independent of time, only the drift $\dot E=\dot\lambda_t\,\partial_\lambda\mathcal H_{\lambda_t}$ due to work contributes. This equation is in general not closed, because we may need the microscopic dynamics to calculate the average. Two microstates with the same $r$ can have quite different values of $\dot r$, and this is what allows the entropy of a reduced description to grow (Sec.~\ref{sec:closure}).

If $r$ itself obeys a deterministic equation, $\dot r=v(r,t)$, all the microstates compatible with $r$ have the same $\dot r$, whatever their probabilities, and transporting the CPV with this equation gives the same result as integrating out the unmonitored variables. If the equations of motion of $r$ only approximate the microscopic dynamics, as a Langevin equation usually does, the two calculations agree only to the same accuracy.

If the velocity does not depend on time, $\dot r=F(r)$, the transported CPV is static precisely when its initial value satisfies
\begin{equation}
 \nabla\!\cdot(\Omega_0F)=0.
 \label{eq:div}
\end{equation}
For Hamiltonian flow a constant $\Omega_0$ in canonical coordinates is one solution, and noncanonical dynamics and purely even dynamics, in which all the variables are even under time reversal, give others (Appendix~\ref{sec:even-example}). In one dimension $\dot X=f(X)$ has the invariant density $\Omega_0\propto1/|f|$ where $f\neq0$, in proportion to the time that a trajectory spends near $X$. A regular static CPV does not, however, always exist. A smooth, nonzero one requires $\nabla\!\cdot F=0$ at every fixed point. Away from fixed points a local solution always exists, by integration along the trajectories from a surface that the flow crosses. A global one, bounded above and away from zero, also requires $\oint\nabla\!\cdot F\,\dd t=0$ on every periodic orbit, which for a transitive hyperbolic flow is also sufficient~\cite{Livsic1972}.

If these conditions fail, the CPV accumulates where the flow contracts. At a sink, such as a damped particle coming to rest at the minimum of its potential, an invariant density is singular, as it can also be in contact Hamiltonian dynamics~\cite{BravettiTapias2015}, and a regular transported CPV must depend on time. Since transport conserves the total volume $\int\dd r\,\Omega_t$, a finite total volume concentrates on the attractor of a persistently contracting flow, where $\Omega_t$ becomes singular~\cite{Ramshaw2002}, whereas a CPV that stays regular while growing requires an infinite total volume. With noise, however, the stationary Fokker--Planck equation can have a smooth positive solution.

Transport fixes the CPV only once its initial value and the time of preparation have been chosen. For Hamiltonian motion this time does not matter. Otherwise the CPV, and with it the entropy, refers to a given preparation, and counting afresh at a later time in general gives a different entropy (Sec.~\ref{sec:kuramoto}). The initial CPV has to be chosen according to the physical origin of the dynamics. A stationary measure of the actual motion need not be suitable: for the damped particle it is concentrated at the sink, and we use instead the Liouville measure of the particle before the damping is switched on (Sec.~\ref{sec:pumped}). Nor does a Hamiltonian form settle the choice. For example, $H=P\cdot F(X)$, with $P$ conjugate to $X$, gives $\dot X=F(X)$ for any $F$. In one dimension the integral over $P$ at fixed $X$ and $E$ gives the invariant density $1/|F|$ found above, although the energy shell is unbounded and $H$ is odd in $P$. Likewise, in Sec.~\ref{sec:thermal-string} the same Fokker--Planck equation transports two different CPVs, depending on whether a string is treated as a bath or as an agent.

\subsection{CPV and entropy pumping}
\label{sec:pumped}
A momentum-dependent force such as friction can contract the phase space of a particle, and in the absence of noise the Gibbs entropy then decreases by the entropy pumped out of the particle~\cite{KimQian2004,MunakataRosinberg2012,MunakataRosinberg2014}. We now show that the transported CPV contains this pumped entropy, and that the Gibbs entropy taken with respect to it is conserved, as for a Hamiltonian system. Consider a particle in canonical coordinates $(q,p)$ with $H=p^2/2m+V(q)$, acted on without noise by an external force proportional to its velocity, as in the cold damping of a cantilever by velocity feedback~\cite{KimQian2004}:
\begin{equation}
 \dot q=\frac pm,\qquad
 \dot p=-V'(q)-\gamma p .
 \label{eq:damped}
\end{equation}
We attribute this force to an agent, an external system whose action on the particle is prescribed. Unlike a thermal bath, such an agent can exert friction without noise, and we assign it no temperature. In our description a bath and an agent differ only in the initial counting measure: for a bath we count all the states compatible with its energy, for an agent only the state in which it was prepared. If the particle is prepared with the damping switched off, the natural initial measure is the Liouville measure, $\Omega_0=1$. When the damping is switched on at $t=0$, $\nabla\!\cdot v=-\gamma$ and Eq.~\eqref{eq:cc-jac} gives $\Omega_t^{\rm tr}(q,p)=e^{\gamma t}$. Along each trajectory the probability density of any ensemble grows by the same factor. Its Gibbs entropy $S^G=-\int\dd q\,\dd p\,P\log P$ therefore decreases at the rate $\gamma$ at which the agent pumps entropy out, whereas $-\int\dd q\,\dd p\,P\log(P/\Omega^{\rm tr}_t)=S^G+\gamma t$ is conserved. The pumped entropy is thus part of the entropy, namely the change of $\langle\log\Omega^{\rm tr}_t\rangle$, just as the heat exchanged with a bath enters through the CPV of the bath (Sec.~\ref{sec:heat}).

Although uniform in phase space, the factor $e^{\gamma t}$ is not a mere normalization, because the motion fixes it once the initial measure is specified, and a reverse process that undoes the contraction must expand the area by the same factor. It also has a geometric meaning: if we include the agent in the description, the states that the complete system reaches have a symplectic area $e^{\gamma t}$ times their area in the particle plane (Sec.~\ref{sec:string}).

For a time-dependent potential $V(q,\lambda_t)$ and a general force $f(q,p,t)$, the motion with $f$ switched off preserves $\dd q\,\dd p$ for any protocol, so that $\nabla\!\cdot v=\nabla_p\!\cdot f$. Counting the entropy $a$ pumped out of the particle as positive, we obtain along each trajectory, and for the ensemble average,
\begin{align}
 \log\frac{\Omega_t^{\rm tr}(r_t)}{\Omega_s(r_s)}
 &=-\int_s^t\dd\tau\,\nabla_p\!\cdot f(r_\tau,\tau)
 =\Delta a,\nonumber\\
 \dot S^G+\langle\dot a_t\rangle&=0,\qquad
 \langle\dot a_t\rangle=-\langle\nabla\!\cdot v\rangle .
 \label{eq:cc-pump}
\end{align}
For $\Omega_0=1$ we write $\Omega_t^{\rm tr}(r_t)=e^{a_t}$, where $a_t$ is the entropy pumped out since preparation. In one dimension $f=g(q,t)-\gamma(t)p$, for example, gives $a_t=\int_0^t\gamma(\tau)\,\dd\tau$ for every trajectory, whatever the drive $g$, whereas if $\gamma$ also depends on position, the drive can affect the pumping through $q_\tau$. Without noise the endpoint and the elapsed time fix $a_t$, but with a thermal bath it can depend on the noisy path even at given endpoints (Appendix~\ref{app:record}).

Phase space may also contract in the absence of the agent. Let $F_{\rm ref}$ describe the motion with the agent switched off and all other controls unchanged, and write the full motion as $\dot\Gamma=F=F_{\rm ref}+F_{\rm ag}$, which requires no energy function. A natural initial counting density $w(\Gamma)$ is a stationary measure of the reference motion with the controls frozen at their initial values, when one is available on the states of interest, although the equations of motion alone may leave a choice. Transporting $w$ with $F$ gives $\Omega_\Gamma$, and transporting it with $F_{\rm ref}$, now following the prescribed controls, gives $\Omega_\Gamma^{\rm ref}$. For smooth invertible flows and positive densities, we define the entropy pumped out since preparation, relative to $F_{\rm ref}$, as the logarithmic loss of volume of a small cell that follows the actual trajectory $\Gamma_t$, measured with $\Omega_\Gamma^{\rm ref}$, which by Eq.~\eqref{eq:moving} is
\begin{equation}
 a_t=\log\frac{\Omega_\Gamma(\Gamma_t,t)}
                    {\Omega_\Gamma^{\rm ref}(\Gamma_t,t)},\qquad
 \dot a_t=-\frac{\nabla_\Gamma\!\cdot(\Omega_\Gamma^{\rm ref}F_{\rm ag})}{\Omega_\Gamma^{\rm ref}}.
 \label{eq:pump-ref}
\end{equation}
Both densities are evaluated at the actual endpoint, which the two motions may reach from different initial states. Sergi and Giaquinta~\cite{SergiGiaquinta2007} used a density evolved with an interaction removed to define a relative entropy, whereas here we follow a single moving volume element. The Gibbs entropy measured with $\Omega_\Gamma^{\rm ref}\,\dd\Gamma$ decreases by $\langle a_t\rangle$. What counts as pumped thus depends on which force is switched off. For $\dot x=-(\kappa+\gamma)x$ with $w=1$, for example, an agent that supplies $-\gamma x$ pumps out $a_t=\gamma t$, although for $\kappa>0$ the reference motion has no smooth positive invariant density at the origin. Taking $F_{\rm ref}=0$ would preserve any $w$, but would assign $(\kappa+\gamma)t$ to the agent. If $\nabla_\Gamma\!\cdot(wF_{\rm ref})=0$ at every control, then $\Omega_\Gamma^{\rm ref}=w$ throughout the protocol, which gives Eq.~\eqref{eq:cc-pump} for the particle. Otherwise, under driving, the CPV $\Omega_\Gamma^{\rm ref}$ transported with the agent switched off can differ from the instantaneous CPV $\Omega_\Gamma^{\rm inst}$, that of a system prepared at the current control (Sec.~\ref{sec:thermo}).

Contraction is defined only relative to a volume element, and relative to a different one the same flow may show no contraction at all. For a magnetic moment the reference measure is the area element on the sphere~\cite{DingWuXing2024,DingWuXing2024spin,DingWuXing2026}. The motion of the damped particle is also generated by the Caldirola--Kanai Hamiltonian $H_{\rm CK}=e^{-\gamma t}P^2/2m+e^{\gamma t}V(q)$, with $P=e^{\gamma t}p$~\cite{Caldirola1941,Kanai1948}, whose Liouville measure $\dd q\,\dd P$ is the transported CPV. Conversely, a contraction can be a coordinate effect with nothing pumped, as in the Hamiltonian example of Appendix~\ref{sec:transfer-example}. Contraction alone, however, provides neither the reverse process that a reversible transfer of entropy requires (Sec.~\ref{sec:ft}) nor the entropy balance that entropy production requires~\cite{CohenRondoni1998}.

Finally, when $F_{\rm ref}$ preserves $w\,\dd\Gamma$, a static CPV limits the pumping. If the full flow preserves a positive density $\Omega_*$, then $\Delta a=\Delta\log(\Omega_*/w)$ along a trajectory, and if this ratio is bounded above and away from zero, the long-time pumping rate vanishes. For a time-independent flow and a trajectory typical of an ergodic invariant measure, the mean pumping rate is minus the sum of the Lyapunov exponents, provided $\Delta\log w$ grows sublinearly in time.

\section{Microscopic entropy from the CPV}
\label{sec:ensembles}
We obtain the MDE from the CPV, first by counting the microstates of many copies of the system and then from the maximum work that a finite system can deliver. We then ask when it grows. An ensemble is described by a probability density $\rho(\Gamma)$ on the full phase space and by its marginal for the selected variables, $P(r)=\int\dd\Gamma\,\rho(\Gamma)\,\delta[r-\mathcal R(\Gamma)]$. MDE~II reserves the term MDE for the case in which the entropy of the selected variables increases monotonically on the slow time scale, because the unmonitored variables relax much faster, or more generally because $P$ and the CPV evolve under the same Markov propagator (Sec.~\ref{sec:closure}). Here we also wish to bound the decrease of the entropy when this autonomy fails, and therefore use the term MDE for this functional throughout, stating separately the dynamical conditions under which it does not decrease.

\subsection{From a single system to an ensemble}
\label{sec:lift}
The Boltzmann entropy~\eqref{eq:state-entropy} requires no ensemble. If instead we know only the probability density $P$ of the selected variables, we count the microstates of $\mathcal N$ distinguishable, noninteracting copies of the system that are compatible with $P$. We divide the reduced space of each copy into cells $B_a$ of phase-space volume $\mu_a=\mu(B_a)$, and select for the assembly of copies the numbers $n_a=\mathcal Np_a$ of copies in the cells. The compatible phase-space volume is the number of ways of assigning the copies to the cells times the number of microstates within the cells, and Stirling's formula gives its logarithm per copy,
\begin{align}
 \mathcal W(\{n_a\})&=\frac{\mathcal N!}{\prod_an_a!}\prod_a\mu_a^{n_a},\nonumber\\
 \lim_{\mathcal N\to\infty}\frac{\log\mathcal W}{\mathcal N}
 &=-\sum_ap_a\log\frac{p_a}{\mu_a}.
 \label{eq:replica-count}
\end{align}
This is Boltzmann's counting of complexions~\cite{Boltzmann1877}, applied to copies of a whole system rather than to the molecules of a gas, and no interactions within a copy are neglected. For interacting copies we would have to replace the product by the appropriate joint volume. The cells are refined only after the limit has been taken, because in the opposite order most cells would hold no copy. With $p_a\simeq P(r_a)|B_a|$ and $\mu_a\simeq\Omega_r(r_a)|B_a|$ the cell size cancels, and the logarithm of $\mathcal W$ per copy becomes the MDE
\begin{equation}
 S_{\md}[P]=-\int\dd r\,P\log\frac{P}{\Omega_r}
 =-\int\dd\mu\,\tilde p\log\tilde p,
 \label{eq:geometric}
\end{equation}
where $\dd\mu=\Omega_r\,\dd r$, and $\tilde p=P/\Omega_r$ is the probability density per unit microscopic phase-space volume, normalized by $\int\dd r\,P=\int\dd\mu\,\tilde p=1$. The MDE is thus the mean Boltzmann entropy of a small cell in Eq.~\eqref{eq:state-entropy}, with $\delta_r$ replaced by $P$. The only large number in the argument is $\mathcal N$; the system and its bath, if present, can be small in every copy.

The MDE does not depend on the choice of coordinates. When we change from $r$ to other coordinates, $P$ and $\Omega_r$ are multiplied by the same Jacobian, and the value of $\tilde p$ at a given state stays the same. The two contributions in $S_{\md}=S^G[P]+\langle\log\Omega_r\rangle$, with $S^G[P]=-\int\dd r\,P\log P$, do change, and only their sum is invariant. Jaynes used the first form in Eq.~\eqref{eq:geometric} as the entropy of a continuous distribution~\cite{Jaynes1968}, with a measure that represents complete ignorance. Here the measure is the CPV, which counts the microstates. The second form is the Gibbs entropy with the phase-space volume $\dd\mu$ in place of $\dd r$. As in MDE~I, we also write the MDE as $-\KL(P\|\Omega_r)$, even when $\Omega_r$ is not normalized.

The CPV assigns a volume to every region of the reduced space, but it does not tell us how far apart two points are. For a single variable $x$ with $\Omega_x>0$ the coordinate $y=\int^x\Omega_x(x')\,\dd x'$ makes the CPV uniform and the MDE the ordinary Gibbs entropy of $y$, and for several variables it suffices to replace one of them in this way. In such coordinates the centroid of the gas does not drift towards the centre of the box but spreads until it is distributed uniformly. What cannot be absorbed into the coordinates appears when we add the motion, which supplies a distance (Sec.~\ref{sec:langevin}), and when we ask for the work that the system can deliver, which measures the volume (Sec.~\ref{sec:work}).

When all microscopic variables are selected, the MDE is the fine-grained entropy $S^\Gamma[\rho]=-\int\dd\Gamma\,\rho\log(\rho/\Omega_\Gamma)$, which for the Liouville measure is the usual Gibbs entropy. When only some of them are selected, the MDE of $P$ is the fine-grained entropy of a different microscopic distribution, the flattened distribution $\bar\rho$. It has the same marginal $P$ as $\rho$, but the conditional distribution of the unmonitored variables is replaced by the conditional equilibrium distribution $q^0(\Gamma|r)=\Omega_\Gamma(\Gamma)\,\delta[r-\mathcal R(\Gamma)]/\Omega_r(r)$, which is uniform per unit phase-space volume over the microstates compatible with $r$. This gives
\begin{equation}
 \bar\rho(\Gamma)=\Omega_\Gamma(\Gamma)\,\tilde p\big(\mathcal R(\Gamma)\big),\qquad
 S_{\md}[P]=S^\Gamma[\bar\rho].
 \label{eq:flatten}
\end{equation}
In this non-destructive coarse-graining of MDE~I and II, $\bar\rho$ is used only to evaluate the entropy, and the microscopic distribution that we evolve is still $\rho$. As the relevant ensemble of projection operator theory~\cite{Zwanzig1960,Grabert1982}, $\bar\rho$ has the largest fine-grained entropy of all the microscopic distributions with the same $P$, and its excess over $S^\Gamma[\rho]$ measures the information lost in the reduction to the selected variables.

Suppose now that we know only that $r$ lies in a region $A$ of finite phase-space volume. Jensen's inequality applied to Eq.~\eqref{eq:geometric} gives $S_{\md}[P]\le\log\mu(A)$, the Boltzmann entropy of a single system known only to lie in $A$, with equality if and only if $P=\Omega_r/\mu(A)$ on $A$. The deficit $\log\mu(A)-S_{\md}[P]$ has a meaning that requires neither an energy nor a heat bath. If we draw the copies at random from the normalized CPV on $A$, the probability of finding the occupation numbers $\mathcal Np_a$ is about $\exp\{-\mathcal N(\log\mu(A)-S_{\md}[P])\}$ by Eq.~\eqref{eq:replica-count}. The deficit thus tells us how well the selected variables distinguish the ensemble $P$ from the reference ensemble described by the CPV. At fixed external parameters the maximum-entropy distribution is stationary if $A$ is invariant and the dynamics preserves the CPV restricted to $A$, but maximizing the MDE does not by itself ensure stationarity. 
For $\dot x=-x$, for example, $\Omega_t(x)=e^t\Omega_0(e^tx)$. If $\Omega_0$ is normalized to unity and the ensemble starts from $P_0=\Omega_0$, then $P_t=\Omega_t$ at all times and the MDE keeps its maximum value, zero. The distribution nevertheless contracts continuously towards the origin, and its Gibbs entropy $S^G=-\int\dd x\,P_t\log P_t$ decreases at unit rate, which is compensated by the increase of $\langle\log\Omega_t\rangle$.

For a member of an ensemble with the distribution $P_t$ we define the trajectory MDE
\begin{equation}
 s_{\md}(r,t)=-\log\tilde p_t(r)=-\log P_t(r)+\log\Omega_r(r,t),
 \label{eq:trajectory-entropy}
\end{equation}
whose mean is $S_{\md}$. It is the entropy of an individual system, given what $P_t$ tells us about it. The ensemble enters only through the first term, which averages to the Gibbs entropy $S^G[P]$, whereas the second is the Boltzmann entropy of the selected state. If $\tilde p_t$ is uniform on a cell $A$, $s_{\md}=\log\mu(A)$ at every point of $A$. For a state known exactly, $s_{\md}=-\infty$ if $r$ is continuous, whereas for discrete microstates of unit weight it is the logarithm of the degeneracy of $r$.

If the total energy of a Hamiltonian system is selected along with $X$, the MDE separates into an energy part and a part from each shell. With $P_E=\int\dd X\,P$ and $S^G_E=-\int\dd E\,P_E\log P_E$,
\begin{align}
 S^{XE}_{\md}&=S^G_E+\int\dd E\,P_E\,S^{X|E}_{\md},\nonumber\\
 S^{X|E}_{\md}&=\log Z(E,\lambda)-\KL\big(P_{X|E}\big\|\Omega_{XE}/Z\big),
 \label{eq:shell}
\end{align}
the entropies used in MDE~II~\cite{MDE2} for an arbitrary energy distribution and in MDE~I~\cite{MDE1} on an exact energy shell. The shell weights of Sec.~\ref{sec:equilibrium} cannot be dropped here, because omitting $\langle\log Z\rangle$ can change entropy differences.

\subsection{Maximum work and the MDE}
\label{sec:work}
We now reach the MDE by a route that starts from work and not from the counting of copies. In thermodynamics the maximum work that a body can deliver in contact with a heat bath is its free energy in excess of the equilibrium value, and this work therefore determines its entropy. We derive the maximum mean work of a copy from the canonical distribution and the Jarzynski equality. The system is Hamiltonian here, the counting measure is the Liouville measure and $r=(X,E)$, but the derivation is the same for any counting measure that the complete motion preserves throughout the protocol.

We first need the equilibrium distribution of a copy that exchanges energy with a large heat bath through a coupling that is negligible in the phase-space volume, though the coupling within the copy can be strong. At fixed total energy $E_{\rm tot}$ the phase-space volume of copy and bath with the copy at $(X,E)$ is proportional to $\Omega_{XE}(X,E)\,\Omega_{E_{\rm bath}}(E_{\rm tot}-E)$, where $\Omega_{E_{\rm bath}}$ is the density of states of the bath. For a large bath with inverse temperature $\beta$, $\log\Omega_{E_{\rm bath}}$ is linear with slope $\beta$ over the energies that the copy exchanges, and hence $P_\beta=\Omega_{XE}\,e^{-\beta E}/\mathcal Z$ with $\mathcal Z=\int\dd\mu\,e^{-\beta E}$, which we also obtain by integrating the canonical distribution of the complete copy over the unmonitored variables. The copy can be finite, and the bath can consist of the other copies of Sec.~\ref{sec:lift}. Maximizing $\log\mathcal W$ at fixed total energy of this assembly gives the same $P_\beta$, as in Schr\"odinger's derivation of the canonical ensemble~\cite{Schrodinger1946}, with the CPV of a copy in place of its density of states.

\textit{Maximum work in contact with a heat bath.} The work available from a copy depends on which variables the agent can control. Suppose that the agent acts only on the selected variables, with the unmonitored variables initially in conditional equilibrium. Let the copy exchange energy with the bath at temperature $T=1/\beta$, and let $W_{\rm ext}$ be the work that the agent extracts in one run of a protocol that restores the initial control. Since the motion of copy and bath preserves their phase-space volume, the Boltzmann factor of their total energy has the same integral over the final states as over the initial ones, which for a copy that starts in equilibrium gives the Jarzynski equality $\langle e^{\beta W_{\rm ext}}\rangle_\beta=1$~\cite{Jarzynski1997}. If its selected variables start instead with the distribution $P$, every initial microstate with $(X,E)=r_0$ has the weight $P(r_0)/P_\beta(r_0)$ relative to equilibrium, and therefore $\langle e^{\beta W_{\rm ext}}P_\beta(r_0)/P(r_0)\rangle_P\le1$, with equality if $P$ is positive wherever $P_\beta$ is. Jensen's inequality then bounds the mean work,
\begin{equation}
 \langle W_{\rm ext}\rangle_P\le T\,\KL(P\|P_\beta),
 \label{eq:min-work}
\end{equation}
and at least this mean work is needed to prepare $P$ from equilibrium. For the complete state of a system in contact with a heat bath the bound is known~\cite{ProcacciaLevine1976,EspositoVdB2011}, and Hasegawa \textit{et al.}~\cite{Hasegawa2010} derived it from the Jarzynski equality. Here $P$ is the distribution of the selected variables alone, and their coupling to the unmonitored ones can be strong.

To show that the bound can be attained, suppose first that the agent can only add a potential $V(X)$, as a uniform force field does for the centroid of the gas. Suppose also that at given $X$ the energy of the copy is already in equilibrium with the bath. Then $P/P_\beta=P_X/P_{\beta,X}$, where $P_X$ and $P_{\beta,X}$ are the densities of $X$ alone. Switching on $V=-T\log(P_X/P_{\beta,X})$ suddenly leaves $P$ unchanged and delivers the mean work $-\langle V\rangle_P=T\,\KL(P\|P_\beta)$. Since $P_\beta e^{-\beta V}=P$ is already normalized, $P$ is the equilibrium distribution in the presence of the potential, and the partition function is unchanged. Switching $V$ off quasistatically therefore costs no mean work and returns the copy to $P_\beta$, and the reverse sequence prepares $P$ at the same cost~\cite{EspositoVdB2011}. For a general $P(X,E)$ the same protocol needs a bias $V=-T\log(P/P_\beta)$ that depends on the energy of the copy as well, an idealization for which the work is finite only if the preparation leaves the energy with a finite spread. For an agent with such control the maximum mean work is $W_{\max}[P]=T\,\KL(P\|P_\beta)$.

\textit{The entropy that follows from the maximum work.} In thermodynamics a body of energy $E$ and entropy $S$ in contact with a bath at $T$ can deliver at most the work $E-TS-F$, where $F$ is its equilibrium free energy. We take the same relation as the definition of the entropy of a copy with the distribution $P$. With $F=-T\log\mathcal Z$ we find, for $T>0$ and any $P(X,E)$,
\begin{equation}
 \frac{\langle E\rangle_P-F-W_{\max}[P]}{T}
 =-\int\dd X\,\dd E\,P\log\frac{P}{\Omega_{XE}}.
 \label{eq:free}
\end{equation}
The entropy that the maximum work requires is thus the MDE, $S^{XE}_{\md}[P]$. The maximum work was derived without the MDE and without a second law, and the definition of the CPV refers neither to a bath nor to a source of work. We regard the agreement of this route with the counting of copies as the best justification for taking the MDE as the entropy of a finite system. When we are interested in work, the variables to select are those that the agent can control. Equation~\eqref{eq:free} also shows that the canonical distribution minimizes $\langle E\rangle-TS_{\md}$, with minimum $F$.

For two preparations $P_1$ and $P_2$, Eq.~\eqref{eq:free} gives $S^{XE}_{\md}[P_2]-S^{XE}_{\md}[P_1]=(\Delta\langle E\rangle-\Delta W_{\max})/T$, where $\Delta$ denotes the value for $P_2$ minus that for $P_1$. If the mean energies are equal, entropy differences can thus be measured by work alone, without $F$ or the unmonitored variables. The numerator is the mean heat that the copy takes up from the bath on a reversible path from $P_1$ to $P_2$, as in Clausius' definition of entropy. Since the CPV does not refer to the bath, baths at different temperatures give the same entropy difference, provided that the agent attains the bound. In thermodynamics the entropy of nonequilibrium states has been defined in the same way~\cite{GyftopoulosBeretta2005}, on the assumption that every state can be connected reversibly to equilibrium~\cite{LiebYngvason2013}. Here the protocol above provides the reversible path.

\textit{Work and the CPV.} The CPV itself can be measured in the same way. Consider a copy known to lie in a set $A$ of selected states on the shell at $E$ and otherwise equilibrated. Compressing the whole shell into $A$ at fixed $E$ preserves the joint volume of copy and bath, and the bath volume must therefore grow by at least the factor $Z(E)/\mu(A)$. At temperature $T$ this requires heat of at least $T\log[Z(E)/\mu(A)]$, supplied as work by the agent since the copy ends at the same energy. With sufficient control and an ideal bath, reversible compression approaches this cost in a single run with arbitrarily small failure probability~\cite{HorodeckiOppenheim2013}, and expansion releases the same work. For two sets $A$ and $B$ on the same shell we thus have
\begin{equation}
 W_A=T\log\frac{Z(E)}{\mu(A)},\qquad
 W_A-W_B=T\log\frac{\mu(B)}{\mu(A)} .
 \label{eq:single-shot}
\end{equation}
The relative number of microstates of two states can therefore be measured as a difference of work, even if we do not know what the unmonitored variables are, which gives the CPV a mechanical meaning. If the unmonitored variables form a large bath, $W_A-W_B$ is the difference of the potential of mean force~\cite{Kirkwood1935} between two small cells. For a general distribution $P$ the work varies from run to run (Appendix~\ref{app:single-run}).

\textit{Work without a heat bath.} Let the agent take an isolated copy, with the unmonitored variables initially in conditional equilibrium, through a cycle of the control. Since the dynamics preserves the counting measure, no process can bring the copy into a region with fewer microstates than the region it started from. The MDE therefore never falls below its initial value [see Eq.~\eqref{eq:hidden-production} below], and by Eq.~\eqref{eq:free} the canonical distribution has the lowest mean energy for a given MDE. Hence
\begin{equation}
 \langle W_{\rm ext}\rangle_P\le\langle E\rangle_P-U\big(S^{XE}_{\md}[P]\big),
 \label{eq:isolated-work}
\end{equation}
where $U(S)$ is the mean energy of the canonical distribution with MDE $S$. This is Gibbs's available energy~\cite{Gibbs1873}, with the MDE of a finite system in place of the thermodynamic entropy. The unmonitored variables, which may be few, take the place of the heat bath, and if they contain a large bath at $T$, Eq.~\eqref{eq:isolated-work} reduces to Eq.~\eqref{eq:min-work}. The gas attains the bound if it starts in canonical equilibrium in the left half of the box and pushes a slow piston (Sec.~\ref{sec:box-work}). In general, however, a single copy delivers less, because its exact maximum work, the ergotropy, is found by rearranging the probability density in phase space and depends not only on the mean energy and the MDE~\cite{Gardner1963,Allahverdyan2004,Campisi2026}. A large assembly of copies under joint control reaches the bound per copy, as is known for quantum systems~\cite{AlickiFannes2013}, since the region of lowest energy with the volume $\mathcal W$ of Eq.~\eqref{eq:replica-count} has the mean energy $U(S^{XE}_{\md}[P])$ per copy.

The bound~\eqref{eq:min-work} can also be read as a deficit of the MDE. If we count the large bath together with the copy at fixed total energy, as above, the CPV of $(X,E)$ is proportional to $\Omega_{XE}e^{-\beta E}$. Then $P_\beta$ is the normalized CPV, and the maximum work is $T$ times the deficit of the MDE of copy and bath. In this form the result carries over to quantum systems (Sec.~\ref{sec:guaranteed-work}).

\subsection{Conservation of the MDE under deterministic dynamics}
\label{sec:transported}
We now show that for any invertible deterministic evolution the transported CPV conserves the MDE of every initial distribution, as Liouville's theorem does for the Gibbs entropy of a Hamiltonian system, and that no other choice of $\Omega_t$ does so. A small cell that moves with the flow contains the same copies at both times, $P_t\,\delta V_t=P_s\,\delta V_s$, and keeps its transported phase-space volume, $\Omega_t\,\delta V_t=\Omega_s\,\delta V_s$. The ratio $\tilde p$, and with it the trajectory MDE, is therefore constant along every trajectory,
\begin{equation}
 \partial_t\tilde p+v\cdot\nabla\tilde p=0,\qquad
 S_{\md}[P_t]=S_{\md}[P_s].
 \label{eq:cc-DS}
\end{equation}
For $\Omega=1$ in canonical coordinates the first is the Liouville equation. For any other choice of $\Omega_t$ the MDE would change by $\int\dd r\,P_t\log(\Omega_t/\Omega^{\rm tr}_t)$. Since we can prepare all the copies within an arbitrarily small cell, conservation for every ensemble requires $\Omega_t=\Omega^{\rm tr}_t$. The qualification {\em every} is essential, because for a single ensemble we could always keep the MDE constant by multiplying $\Omega_t$ by a suitable factor $c(t)$, and even by a further factor $e^{g_t(r)}$ for any $g_t$ with $g_s=0$ and $\int\dd r\,P_tg_t=0$.

If distinct states merge, no counting measure conserves the MDE of every ensemble. Suppose that the evolution maps two non-overlapping ensembles $P_1$ and $P_2$ onto ensembles that overlap. Whatever the counting measure, the term $\langle\log\Omega\rangle$ of the MDE is linear in $P$, and conservation for all ensembles would therefore require the change of the Gibbs entropy to be linear in $P$ as well. For the mixture $P=(P_1+P_2)/2$, however, the entropy of mixing is $\log2$ initially and less than $\log2$ afterwards. Nondegenerate noise thus rules out a conserving CPV, and so does any deterministic map that is not one-to-one on a set of positive measure. For deterministic dynamics a conserving measure therefore exists if and only if distinct states never merge, apart from sets of measure zero, and it is then the transported CPV.

\subsection{Hidden information and autonomy}
\label{sec:closure}
The MDE of the selected variables can increase because we ignore the information carried by the other variables. We now quantify this information, and show when the MDE increases monotonically although the microscopic dynamics, which we take to be invertible, is reversible. The autonomy condition of MDE~I and II~\cite{MDE1,MDE2}, formulated there for the Liouville measure, carries over to any transported CPV.

Let $P_t$ be the marginal of $\rho_t$ for the selected variables. By Eq.~\eqref{eq:flatten} its MDE $S^r_{\md}$ is the fine-grained entropy of the flattened distribution $\bar\rho=\mathcal CP$, where the operator $\mathcal C$ replaces the conditional density $q(\Gamma|r)$ of the actual state by $q^0$. The information that we ignore is therefore $I_{\rm hid}=\KL(\rho\|\bar\rho)$, which obeys
\begin{gather}
 I_{\rm hid}=S^r_{\md}-S^\Gamma=\int\dd r\,P\,\KL(q\|q^0)\ge0,
 \label{eq:chain}\\
 S^r_{\md}(t)-S^r_{\md}(s)=I_{\rm hid}(t)-I_{\rm hid}(s),
 \label{eq:hidden-production}
\end{gather}
the second for any preparation, since $S^\Gamma$ is conserved. If the ensemble is in conditional equilibrium at $s$, then $I_{\rm hid}(s)=0$, and the MDE never falls below its value at $s$. Projection methods describe the growth of $I_{\rm hid}$ as a leakage of information from the relevant to the irrelevant variables~\cite{Balian1999}. In quantum mechanics the corresponding relative entropy is a lower bound on the difference between observational and von Neumann entropy~\cite{Buscemi2023}. If $q^0=\pi_Y$ does not depend on the selected state, then $I_{\rm hid}=I(X{:}Y)+\KL(\rho_Y\|\pi_Y)$, the decomposition of the entropy production in Ref.~\cite{EspositoLindenbergVdB2010}, whose second term can dominate for extended baths~\cite{PtaszynskiEsposito2019}. The hidden information also has a value in work. Consider again a heat bath at temperature $T$ and $r=(X,E)$, as in Sec.~\ref{sec:work}. With full microscopic control, like that of Maxwell's demon~\cite{Maxwell1878}, the maximum mean work extractable from $\rho$ exceeds that from $\bar\rho$, the preparation in conditional equilibrium with the same $P$, by $T\,I_{\rm hid}$ (Sec.~\ref{sec:box-work}).

\textit{Autonomy and the second law.} To see when the hidden information affects the later evolution, let $K^r_{t,s}(r|r')$ be the fraction, per unit final volume $\dd r$, of the microscopic volume compatible with $r'$ at $s$ that reaches $r$ at $t$:
\begin{align}
 K^r_{t,s}(r|r')={}&\frac{1}{\Omega_r(r',s)}
 \int\dd\Gamma_s\,\Omega_\Gamma(\Gamma_s,s)\nonumber\\
 &\times\delta[r'-\mathcal R_s(\Gamma_s)]\,
 \delta[r-\mathcal R_t(\Gamma_t)].
 \label{eq:count-kernel}
\end{align}
By Eq.~\eqref{eq:count-from-trajectories} this kernel transports the CPV between any two times, $\Omega_t=K^r_{t,s}\Omega_s=K^r_{t,u}K^r_{u,s}\Omega_s$ for $s<u<t$. In operator form $K^r_{t,s}=\mathcal R_t\mathcal U_{t,s}\mathcal C_s$, where $\mathcal U_{t,s}$ evolves a microscopic distribution and $\mathcal R_t$ takes its marginal. The kernel therefore also transports a preparation in conditional equilibrium, $\rho_s=\mathcal C_sP_s$. We call the reduced dynamics {\em autonomous}, for a given set of preparations and times, if the distribution of $r$ follows it for the actual preparation as well,
\begin{equation}
 \mathcal R_t\,\mathcal U_{t,s}\,\rho_s=\mathcal R_t\,\mathcal U_{t,s}\,\mathcal C_sP_s,
 \label{eq:closure}
\end{equation}
which does not require $q_s=q_s^0$. The condition says that resampling the unmonitored variables at $s$, uniformly over the microstates compatible with $r$, does not change the later distribution of $r$. Note that $K^r_{t,s}$ and $K^r_{t,u}K^r_{u,s}$ agree on the CPV but need not agree on other distributions, because the second discards at $u$ information that may affect the subsequent motion. Agreement on the CPV thus does not imply the Chapman--Kolmogorov equation.

Under autonomy we can repeat the conditional equilibration at the earlier of two {\em subsequent} times without affecting $P_t$, and by Eqs.~\eqref{eq:chain} and~\eqref{eq:flatten} and the conservation of $S^\Gamma$
\begin{equation}
 S^r_{\md}(t)\ge S^\Gamma\big[\mathcal U_{t,s}\,\mathcal C_sP_s\big]
 =S^\Gamma\big[\mathcal C_sP_s\big]=S^r_{\md}(s),
 \label{eq:second}
\end{equation}
and $K^r_{t,s}$ transports both $P_s$ and $\Omega_s$. For smooth undriven Hamiltonian motion, however, exact autonomy at every time would keep the MDE constant, because its slope would vanish at every $s$, as for an ensemble conditionally equilibrated at $s$ [see Eq.~\eqref{eq:sym-curvature} below]. An autonomous description of a growing MDE, such as a Fokker--Planck equation, therefore holds only above some time resolution, in a singular limit such as the diffusive one, or where the smoothness assumptions fail (Appendices~\ref{app:initial-mde} and~\ref{app:return}). Rapid relaxation of the unmonitored variables at fixed $(X,E)$ may make autonomy a good approximation~\cite{Esposito2012}, but is not necessary. The string of Sec.~\ref{sec:string}, for example, records the whole past of the particle, but the record travels away and does not act back on the particle, whose motion is autonomous. Mixing on an energy shell does not by itself justify an autonomous Fokker--Planck equation, although it may give the correct long-time visiting frequencies. Mixing also gives the correct long-time probabilities if the initial microscopic distribution has a density on the whole shell and not only for $X$.

\textit{The growth of the MDE and the direction of time.} The reversibility and recurrence objections~\cite{Loschmidt1876,Zermelo1896} show that the MDE cannot grow for every preparation and at all times. The selected variables of a reversible system nevertheless relax, and along a single trajectory their visiting frequencies soon follow the equilibrium distribution [Fig.~\ref{fig:box}(b)]. We now relate the growth of the MDE to the loss of a symmetry. Any transformation that preserves the counting measure and moves microstates only among those with the same selected state, such as the reversal of all momenta in the gas, leaves the reduced description unchanged. Averaging over each class of equivalent microstates, $\Pi_t=\mathcal C_t\mathcal R_t$, produces the flattened distribution. If the dynamics carries classes into classes, then $\Pi_t\mathcal U_{t,s}=\mathcal U_{t,s}\Pi_s$, and the MDE is conserved for every preparation. This is trivially the case when we select all the microscopic variables or none of them. In the gas this fails: momentum reversal does not commute with the dynamics, and the centroids of a state and of its momentum-reversed copy in general move apart immediately. For a conditionally equilibrated preparation, $\rho_s=\Pi_s\rho_s$, we have
\begin{equation}
 S^r_{\md}(t)-S^r_{\md}(s)=\KL(\rho_t\|\Pi_t\rho_t).
 \label{eq:prepared-gain}
\end{equation}
The MDE thus grows if and only if the evolved distribution has lost the symmetry, that is, if it matters whether the unmonitored variables are resampled before or after the evolution.

Equation~\eqref{eq:prepared-gain} holds for $t<s$ as well as for $t>s$. The MDE of an ensemble in conditional equilibrium at $s$ is therefore smallest at $s$, and for the gas it grows in both directions of time (Sec.~\ref{sec:box}). What distinguishes the future from the past is the preparation. At the start of an experiment we set the selected variables and have no control over the others. We therefore take the others to carry no further information~\cite{Balian1999}, which is exact if the ensemble has come to equilibrium under a force that acts on the selected variables alone (Sec.~\ref{sec:box}). At the end the unmonitored variables do carry information, as the reversal of all velocities shows, and this is why we observe the growth of the entropy and not its decrease.

To see how the increase begins, consider smooth, undriven Hamiltonian motion at energy $E$ from conditional equilibrium at $s=0$, where $X$ has the density $P_0(X)$. All the microstates at $X$ then have the same probability per unit volume of the shell, $\tilde p_0(X)=P_0(X)/\Omega_{XE}(X,E)$, whereas $P_0(X)$, the probability per unit $\dd X$, also contains the number of microstates at $X$. The motion carries these probabilities along unchanged. The microstates found at $X$ a short time $t$ later have come from different places, and their probabilities, $\tilde p_0(X-\dot X t)\simeq\tilde p_0(X)\,(1-t\,\dot X\cdot\nabla_X\log\tilde p_0)$, are no longer equal. The MDE contains only their average, and by Eq.~\eqref{eq:prepared-gain} it grows by the information hidden in the differences. Since the differences are of first order in $t$, this information is of second order. For smooth positive $\tilde p_0$ the initial slope of the MDE therefore vanishes, and its initial curvature is the variance $\mathrm{Var}_{X,E}$ of the relative change per unit time among the microstates at $X$, averaged over $X$ (Appendix~\ref{app:initial-mde}),
\begin{equation}
 \ddot S_{\md}^{X|E}(0)=\int\dd X\,P_0(X)\,\mathrm{Var}_{X,E}
 \big(\dot X\cdot\nabla_X\log\tilde p_0\big).
 \label{eq:sym-curvature}
\end{equation}
Only the gradient of $\tilde p_0$ matters, not that of $P_0$. In the microcanonical ensemble $\tilde p_0$ is uniform and the curvature vanishes, even if $P_0$ is sharply peaked because most of the microstates lie near the peak, as in Fig.~\ref{fig:box}(b).

A positive initial curvature does not ensure that the MDE keeps growing. Consider a free particle moving round a ring at speed $v$, with either direction equally likely at each position. Any smooth, positive, nonuniform density of position gives a positive curvature, because copies found at the same position have come from either side of it. After half a turn, however, they have all come from the opposite point of the ring, and the MDE returns to its initial value (Appendix~\ref{app:initial-mde}).

When hidden information returns, the MDE can decrease, as in a spin echo~\cite{MDE1}. By Eq.~\eqref{eq:hidden-production} it cannot fall below its value at $s$ by more than $I_{\rm hid}(s)$. To see how much has returned at time $t$, we compare $P_t$ with $\hat P_t=K^r_{t,s}P_s$, the distribution that we would find if the unmonitored variables had been resampled at $s$. The microscopic evolution conserves the relative entropy $I_{\rm hid}(s)$ of the actual preparation with respect to the resampled one, $\mathcal C_sP_s$. The part of it that is visible in the selected variables at $t$ is the information that has returned,
\begin{equation}
 I_{\rm ret}=\KL(P_t\|\hat P_t)\le I_{\rm hid}(s).
 \label{eq:ret-split}
\end{equation}
Under autonomy $I_{\rm ret}$ vanishes, and the MDE cannot decrease. Without autonomy it can decrease by more than $I_{\rm ret}$, because $I_{\rm ret}$ is of second order in the total variation distance $\delta$ between $P_t$ and $\hat P_t$, whereas the decrease can be of first order (Appendix~\ref{app:return}). Such a decrease is the classical counterpart of the information backflow that signals non-Markovian open quantum dynamics~\cite{BreuerLainePiilo2009,StrasbergEsposito2019}.

\subsection{Stochastic dynamics and the second law}
\label{sec:stochastic}
MDE~I and II started from the Hamiltonian dynamics of the complete system, and did not assume that the actual dynamics of the selected variables is stochastic, although a stochastic equation can approximate their motion closely. In practice we may know only a Langevin equation. We then let its transition kernel $K_{t,s}(r|r')$ transport the CPV as well as the probability distribution,
\begin{equation}
 P_t=K_{t,s}P_s,\qquad \Omega_t=K_{t,s}\Omega_s.
 \label{eq:channel-transport}
\end{equation}
With noise, several initial cells can contribute to the same final cell, and $\tilde p_t(r)$ is a weighted average of the initial values,
\begin{equation}
 \tilde p_t(r)=\int\dd r'\,\frac{K_{t,s}(r|r')\,\Omega_s(r')}{\Omega_t(r)}\,\tilde p_s(r'),
 \label{eq:count-conditional-propagation}
\end{equation}
each weighted by the fraction of the phase-space volume arriving at $r$ that came from $\dd r'$. Since $-x\log x$ is concave, averaging cannot decrease $-\tilde p\log\tilde p$, and integrating over the CPV we obtain the second law,
\begin{equation}
 S_{\md}[P_t|\Omega_t]\ge S_{\md}[P_s|\Omega_s].
 \label{eq:channel-second}
\end{equation}
For finite total phase-space volume $Z$ this is the contraction of relative entropy~\cite{Cover1994} with respect to $\Omega_t/Z$, but the argument also applies for infinite $Z$ provided both MDEs are finite. It makes no assumption about the intervening dynamics, and the MDE may decrease during part of the interval. If Eq.~\eqref{eq:channel-transport} holds for every pair of times, the MDE never decreases. Neither conclusion requires detailed balance.

An equation of motion with memory fits into this scheme if we specify when the system is prepared, because its kernel depends on the state at $s$ of the variables that carry the memory. We can then compare the MDE at any later time with its value at preparation, whereas to compare two later times we have to select these variables as well. Even when autonomy fails, a kernel other than~\eqref{eq:count-kernel} may transport $P_s$ to $P_t$ while having the same action on $\Omega_s$, and the MDE then still does not decrease (Appendix~\ref{app:return} gives a Gaussian example). The existence of such kernels between any two later times, common to all ensembles initially in conditional equilibrium, is related to the divisibility used to define Markovian open quantum dynamics~\cite{RivasHuelgaPlenio2010} and its classical counterpart~\cite{Vacchini2011}.

If only the stochastic dynamics is given, a stationary distribution at the initial control provides a normalized initial CPV whenever it is positive on the states of interest. It may be that of a reference process in which an agent is switched off (Sec.~\ref{sec:pumped}), or that of the actual process at fixed control, in which case the MDE is minus the relative entropy with respect to it, even in a nonequilibrium steady state. It does not always settle the choice, however, because it leaves the relative weights of the shells open when the energy is conserved, and a singular one may exclude states that we wish to count, as for the damped particle. If we can calculate the CPV independently from a microscopic model, any stochastic approximation to the kernel~\eqref{eq:count-kernel} must transport it to the same accuracy; for an undriven Hamiltonian system it must leave the equilibrium distribution~\eqref{eq:microcanonical-reference} stationary.

\subsection{Entropy production for diffusive dynamics}
\label{sec:langevin}
Consider a Markov diffusion with It\^o drift $b_i(r,t)$ and covariance $2D_{ij}(r,t)$ per unit time. If Eq.~\eqref{eq:channel-transport} holds for every time interval, $f=P$ and $f=\Omega$ obey the same Fokker--Planck equation, $\partial_t f=-\partial_i(b_i f)+\partial_i\partial_j(D_{ij}f)$. For given $D$ the most general drift that transports a prescribed positive CPV is therefore
\begin{equation}
 b=u+D\nabla\log\Omega+\nabla\!\cdot D,
 \label{eq:generator}
\end{equation}
where $u$ satisfies $\partial_t\Omega+\nabla\!\cdot(\Omega u)=0$ and the boundary conditions. For a static CPV, $\Omega u$ may be nonzero but must be divergence-free. The probability current is then $J[P]=\Omega(\tilde p\,u-D\nabla\tilde p)$, and with periodic or no-flux boundary conditions the continuity equations for $P$ and $\Omega$ give
\begin{align}
 &\partial_t\tilde p+u\cdot\nabla\tilde p=\Omega^{-1}\nabla\!\cdot(\Omega D\nabla\tilde p),\nonumber\\
 &\dot S_{\md}=\int\dd\mu_t\,\tilde p\,(\nabla\log\tilde p)^{\mathsf T}D\,\nabla\log\tilde p\ge0.
 \label{eq:diff-rate}
\end{align}
The flow with velocity $u$ advects $\tilde p$ without changing the MDE, while diffusion smooths out differences in $\tilde p$. This is the H theorem for two solutions of the same Fokker--Planck equation~\cite{Risken1996}, with the CPV as the second solution. It requires neither a stationary distribution nor an energy function, and both conservative and nonconservative forces can contribute to $u$. For the damped particle of Eq.~\eqref{eq:damped}, for example, $D=0$, and the MDE is conserved.

\textit{Volume and distance.} Equation~\eqref{eq:diff-rate} combines two independent pieces of information: the CPV tells us how many microstates a region contains, and the diffusion tensor how easily the system moves across it. In the covariant theory of It\^o--Langevin dynamics~\cite{DingXing2022} the volume measure is also independent of the diffusion tensor, but there it has to be given, whereas here the counting of microstates supplies it. For a single variable we can choose coordinates in which the CPV is uniform (Sec.~\ref{sec:lift}), or others in which the diffusion coefficient is uniform, but in general we cannot make both uniform at once. The reason is that $\Omega\sqrt{\det D}$, proportional to the number of microstates that the system explores by diffusion in a given short time, does not depend on the choice of coordinates. Where $D$ is invertible, its inverse defines a distance~\cite{Graham1977}, by which two states are close if diffusion connects them quickly. With the gradients in Eq.~\eqref{eq:diff-rate} measured by this distance, $\dot S_{\md}$ is the Fisher information of $P$ relative to $\Omega$. For $u=0$ and constant $D$ the Fokker--Planck equation is the steepest ascent of the MDE, if the distance between two distributions is measured by how far the probability has to be moved~\cite{JordanKinderlehrerOtto1998}.

Hamiltonian relaxation begins in the same way. Let $\Xi$ be the covariance of the displacement of the selected variables in a short time $t$ from given initial values, $\Xi^{ij}=\mathrm{Cov}_{X,E}(\dot X^i,\dot X^j)\,t^2$ for Hamiltonian motion from conditional equilibrium and $\Xi=2Dt$ for diffusion. In both cases, by Eqs.~\eqref{eq:sym-curvature} and~\eqref{eq:diff-rate}, the MDE grows to leading order in $t$ by
\begin{equation}
 \Delta S_{\md}\simeq\frac12\int\dd\mu\,\tilde p\,
 (\nabla\log\tilde p)^{\mathsf T}\,\Xi\,\nabla\log\tilde p ,
 \label{eq:displacement-entropy}
\end{equation}
half the mean-square variation of $\log\tilde p$ over the random part of the displacement, as follows from the averaging in Eq.~\eqref{eq:count-conditional-propagation} at short times. In both cases the CPV supplies the volume and the fluctuations of the motion, which come from the unmonitored variables or from the noise, supply the distance. Entropy is produced when these fluctuations carry probability between regions with different probabilities per microstate.

\textit{Excess and housekeeping entropy.} Consider a Langevin system at fixed control and take its stationary probability density $P_{\rm SS}$ as the CPV, so that $S_{\md}=-\KL(P\|P_{\rm SS})$. For conservative dynamics in a single heat bath at inverse temperature $\beta$ the MDE equals $-\beta F[P]$ up to a constant, where $F[P]$ is the nonequilibrium free energy, and grows at the total entropy production rate. For nonconservative dynamics we follow Ref.~\cite{DingLiuXing2022} and split the thermodynamic force into a conservative part, which in the Gibbs gauge derives from the dimensionless potential $U_G=-\log P_{\rm SS}$, and a remainder. The current relative to the flow of the CPV is then $J[P]-Pu=-D(\nabla P+P\nabla U_G)$, in this gauge $\KL(P\|P_{\rm SS})=\beta(F[P]-F[P_{\rm SS}])$, and we recover the excess entropy production rate~\cite{HatanoSasa2001}, $\dot S_{\md}=\dot S_{\rm ex}\ge0$. At $P=P_{\rm SS}$ the MDE is constant, although the housekeeping entropy production can remain positive. Under driving, the stationary density at the current control obeys the transport law only if $\partial_t P_{\rm SS}=0$, and using it at each instant in place of the transported density would change the entropy balance. For Hamiltonian motion with $r=(X,E)$, by contrast, the CPV at the current control does obey the transport law, because the drift of $E$ due to work accounts for the entire change of $\Omega_{XE}$.

\textit{A driven example.} Consider an overdamped particle in a fluid at temperature $T$, dragged by a harmonic trap $U(x,t)=T(x-vt)^2/(2D\tau)$ that is at rest until $t=0$ and then moves at constant speed $v$~\cite{vanZonCohen2003}. Its position obeys $\dot x=-(x-vt)/\tau+\sqrt{2D}\,\xi(t)$, where $\tau$ is the relaxation time in the trap, $D$ the diffusion coefficient and $\xi$ Gaussian white noise of unit strength. If we start in equilibrium and take the equilibrium density as the initial CPV, $P$ and $\Omega$ remain equal, and the MDE of $x$ does not change at all. At long times, however, the particle lags behind the trap by $v\tau$ and gives heat to the fluid at the mean rate $v^2T/D$. If we take instead the equilibrium density at the current position of the trap, the MDE even falls, by $v^2\tau/(2D)$ at long times; this relative entropy measures the lag and gives only a lower bound on the dissipated work~\cite{VaikuntanathanJarzynski2009}. The position alone does not tell us how much work has been done, and we have to select the energy $E$ of particle and fluid as well. For a large bath the CPV of $(x,E)$ is proportional to $e^{\beta[E-U(x,t)]}$. Since $\dot E=\partial_tU$, the motion transports this CPV, which is also that of a system prepared at the current position of the trap. The MDE now changes by $\Delta S^{xE}_{\md}=\beta\langle Q_{\rm f}\rangle+\Delta S^G_{xE}$, where $Q_{\rm f}$ is the heat given to the fluid and the Gibbs entropy $S^G_{xE}$ of the joint distribution grows only logarithmically in time, as the distribution of $E$ broadens. At long times the MDE therefore grows at the rate $v^2/D$, the entropy production rate of stochastic thermodynamics~\cite{VandenBroeckEsposito2010}.

\textit{Slow variables.} The stochastic dynamics of the selected variables determines their MDE, but it need not determine the entropy production in the unmonitored variables. A particle coupled to two reservoirs at different temperatures, for example, can have exactly the same trajectory statistics as a particle in equilibrium with a single reservoir (Sec.~\ref{sec:two-reservoirs}). Its MDE is constant in both steady states, yet heat continues to flow between the two reservoirs, increasing their total entropy. The missing entropy belongs to the division of energy between the reservoirs, an ultra-slow variable that changes on a time scale growing with their heat capacities and that the Langevin equation treats as fixed. The kernel~\eqref{eq:count-kernel}, by contrast, averages over all divisions with their conditional equilibrium weights, which for large but finite reservoirs are concentrated near that of equal temperatures. Once we select the division as well, the MDE grows at long times at the rate of the housekeeping entropy production (Appendix~\ref{app:division}). With a single bath and a nonconservative force that depends only on position, the ultra-slow variable is the total energy $E$ of system and bath, which rises on average as the force does work. A housekeeping entropy production thus signals an ultra-slow variable, whose contribution to the MDE is the housekeeping entropy.

\subsection{Fluctuation relations}
\label{sec:ft}
In a single realization of a finite system the entropy can also decrease, with a probability governed by fluctuation relations, which here follow from counting the same microstates in a process and in its reverse. The derivation uses invertibility and the transport of the counting measure, but neither canonical coordinates nor odd variables. We assume a time-reversal operation $\Theta$, with $\Theta^2=1$, and a reverse protocol with $\Phi^R_{\tau,0}=\Theta\,(\Phi^F_{\tau,0})^{-1}\,\Theta^{-1}$ for the microscopic flow $\Phi_{\tau,0}$ from time $0$ to $\tau$. We also assume that $\Theta$ maps the forward final counting measure onto the reverse initial one, and that the selected variables reverse compatibly at both endpoints, $\mathcal R^R_t(\Theta\Gamma)=[\mathcal R^F_{\tau-t}(\Gamma)]^*$ for $t=0$ and $t=\tau$, where the time reversal $r\mapsto r^*$ maps the chosen volume elements into one another.

Following MDE~II, we prepare the forward process in $P_0(r_0)\,q^0_0(\Gamma|r_0)$, with an arbitrary selected state and conditionally equilibrated unmonitored variables. The forward transition probability $K_F(r_1|r_0)$ is then the kernel~\eqref{eq:count-kernel}. We prepare the reverse process in the reversed final distribution of the forward process, $P_1^*$, again with the conditional equilibrium distribution, which defines $K_R$. The microstates that start in a small cell $\dd r_0$ about $r_0$ and end in a cell $\dd r_1$ about $r_1$ have the phase-space volume $\Omega^r_0(r_0)K_F(r_1|r_0)\,\dd r_0\,\dd r_1$. The map $\Theta\Phi^F_{\tau,0}$ preserves this volume and takes them onto the microstates that, under the reverse dynamics, start in the reversed final cell and end in the reversed initial cell. Hence
\begin{equation}
 \Omega^r_0(r_0)\,K_F(r_1|r_0)=\Omega^r_\tau(r_1)\,K_R(r_0^*|r_1^*),
 \label{eq:weights}
\end{equation}
which also holds for the singular transition probabilities of deterministic dynamics. Summed over cells with $K_R\le1$, it gives the familiar bound for an individual system~\cite{Lebowitz1993,GoldsteinLebowitz2004}: a microstate sampled uniformly in a cell $A$ is found in a cell $B$ at time $\tau$ with probability at most $\int_B\dd r\,\Omega^r_\tau/\int_A\dd r\,\Omega^r_0$. For macrostates of a large system the same counting identifies entropy production with the change of Boltzmann entropy~\cite{MaesNetocny2003}.

For the endpoint distributions $\mathcal P_F=P_0K_F$ and $\mathcal P_R^\dagger=P_1K_R$, written in forward variables, Eq.~\eqref{eq:weights} gives
\begin{equation}
 \Sigma=\log\frac{\mathcal P_F}{\mathcal P_R^\dagger}
 =\log\frac{P_0/\Omega^r_0}{P_1/\Omega^r_\tau}=\Delta s_{\md}.
 \label{eq:ft-ratio}
\end{equation}
The log-likelihood ratio is thus the change of the trajectory MDE. It needs only the endpoint values of $\tilde p$ and, unlike the medium entropy of stochastic thermodynamics~\cite{Seifert2005}, no integral of heat along the path. When the two distributions vanish on the same endpoint pairs,
\begin{equation}
 \langle e^{-\Delta s_{\md}}\rangle_F=1,\qquad
 \frac{\mathcal P_F(\Sigma=a)}{\mathcal P_R(\Sigma_R=-a)}=e^a,
 \label{eq:ft}
\end{equation}
where $\Sigma_R=-\Sigma$ on reversed pairs is computed with the forward initial density, and is therefore not the change of the MDE of the reverse ensemble. If the reverse process ends with probability $\lambda_{\rm abs}$ where the forward initial density vanishes, the integral relation becomes $\langle e^{-\Sigma}\rangle_F=1-\lambda_{\rm abs}$, the fluctuation relation with absolute irreversibility~\cite{Murashita2014}.

As in MDE~II, the unmonitored variables need to be conditionally equilibrated only at the start of the forward and reverse protocols, and may depart arbitrarily far from conditional equilibrium during either. Without this initial condition, however, $K_F$ and $K_R$ need not give the observed endpoint statistics. The endpoint relations hold for any duration $\tau$, without autonomy or a large bath, whereas iterating them along a trajectory would require a Markov assumption. By Jensen's inequality $\langle\Delta s_{\md}\rangle_F=S_{\md}[P_1]-S_{\md}[P_0]\ge0$, which compares the final state with the initial preparation.

\section{Energy, heat and temperature}
\label{sec:thermo}
We now define heat, work and temperature for a finite system, which may be strongly coupled to its bath and subject to nonconservative forces. As the dragged particle of Sec.~\ref{sec:langevin} shows, the selected variables of a driven process must retain some information about the effect of the driving, because even under the same protocol the work done can vary from one realization to another. In a Hamiltonian system this information is encoded in the total energy $E=\mathcal H_\lambda(\Gamma)$ of system and bath, whose change is the work done. We therefore select $r=(X,E)$, as in MDE~II~\cite{MDE2}, and heat, work and temperature then follow from the CPV.

For general dynamics we need a function $\mathcal H_\lambda(\Gamma)$ with the same property: its change must be the work done on system and bath. The equations of motion alone do not determine such a function. Like the counting measure at preparation, it is an input, and to find it we must know which forces come from an agent. We write the motion as $F=F_{\rm ref}+F_{\rm ag}$, as in Sec.~\ref{sec:pumped}, where $F_{\rm ref}$ is the motion with the agent switched off. At fixed $\lambda$ no work is then done, and the reference motion must conserve the energy, $F_{\rm ref}\cdot\nabla_\Gamma\mathcal H_\lambda=0$. For the damped particle of Eq.~\eqref{eq:damped}, for example, $\mathcal H=p^2/2m+V(q)$ if the damping force comes from an agent, whereas without an agent the same motion follows from the Caldirola--Kanai Hamiltonian (Sec.~\ref{sec:pumped}). If no such function is available, as for the phase oscillators of Sec.~\ref{sec:kuramoto}, the CPV and the MDE are still defined, but heat and temperature are not.

We require in addition that the reference motion preserves a counting measure $w_\lambda\,\dd\Gamma$ at fixed $\lambda$, and then call it conservative. For a Hamiltonian system the energy and the measure are the Hamiltonian and the Liouville measure, and Appendix~\ref{sec:even-example} gives a conservative motion that is not Hamiltonian. We call the remainder $F_{\rm ag}$ nonconservative. The work that it does, at the rate $F_{\rm ag}\cdot\nabla_\Gamma\mathcal H_\lambda$, changes $E$ just as the work done by varying $\lambda$ does. The total energy thus still records the work, and we keep $r=(X,E)$.

A nonconservative force, however, can also pump entropy, which the energy does not record. The damping force in Eq.~\eqref{eq:damped}, for example, supplies power $-\gamma p^2/m$ and also multiplies the transported CPV by $e^{\gamma t}$, even for a particle decoupled from the bath. If we obtained the bath energy from the transported CPV, this pumped entropy would be counted as heat. We therefore assign the bath energy with the {\em instantaneous CPV}, that of a system prepared at the current control without the agent, which depends only on $(X,E;\lambda)$, and use the transported CPV for the MDE. Heat and temperature then follow from the bath energy. For Hamiltonian motion the two CPVs agree, and MDE~II needed only one.

The instantaneous CPV is Eq.~\eqref{eq:energy-count} with the counting density $w_\lambda$. In the rest of this Section we write it without a superscript,
\begin{align}
 \Omega_{XE}\equiv\Omega^{\rm inst}_{XE}
 &=\int\dd\Gamma\,w_\lambda\,\delta[X-\mathcal X(\Gamma)]\,\delta[E-\mathcal H_\lambda(\Gamma)]\nonumber\\
 &=Z(E,\lambda)\,\rho^{\rm inst}_\lambda(X|E),
 \label{eq:inst}
\end{align}
where $\rho^{\rm inst}_\lambda(X|E)$ is the stationary distribution of $X$ on the energy shell. The reference motion does not fix the weights $Z(E,\lambda)$ of the shells, because $w_\lambda$ stays stationary when it is multiplied by a function of $\mathcal H_\lambda$. In Hamiltonian mechanics the Liouville measure fixes them, with $w_\lambda=1$ in canonical coordinates. The transported CPV starts from the same measure, $w_{\lambda_0}\,\dd\Gamma$, so that the two CPVs agree initially. We measure their later difference by
\begin{equation}
 \sigma_\Omega(X,E,t)=
 \log\frac{\Omega^{\rm tr}_{XE}(X,E,t)}
{\Omega^{\rm inst}_{XE}(X,E;\lambda_t)} ,
 \label{eq:energy-split}
\end{equation}
which vanishes for Hamiltonian motion and equals $\gamma t$ for the damped particle. If the reference motion preserves no such measure, the transport construction still applies, and an independently specified instantaneous measure suffices for the matching and balance identities below, but an equilibrium interpretation then requires a preparation that samples this measure.

\subsection{Energy assignment through CPV matching}
\label{sec:energy}
To separate heat from work we must divide the total energy between $X$ and the bath. At strong coupling the bare energies do not settle this division. It is a matter of convention, which affects the heat but not the work or the MDE. Following MDE~II, we choose the convention that gives the Clausius relation its simplest form [Eq.~\eqref{eq:clausius}], and assign to the bath the energy $E_Y$ at which a reference bath with density of states $\Omega^0_{XE}(\epsilon)$ has the same density of states as $Y$ at given $X,E$, and hence the same Boltzmann entropy,
\begin{equation}
 \log\Omega^0_{XE}(E_Y)=\log\Omega_{XE}(X,E;\lambda),\;\; E_X=E-E_Y.
 \label{eq:matching}
\end{equation}
The reference can be, for example, the uncoupled bath or the CPV at fixed $X_{\rm ref},\lambda_{\rm ref}$. Both densities must use the same unit of energy and the same volume element for $X$, for which we take the $X$ factor of the microscopic measure when it factorizes. We also fix the relative normalization, and a branch of $\log\Omega^0_{XE}$ with nonzero slope covering the required range. The assigned energies then depend only on $(X,E;\lambda)$, but they require the weights of the shells, since $\rho^{\rm inst}_\lambda$ alone leaves the term $\log Z$ in Eq.~\eqref{eq:matching} undetermined. A linearized form of the matching is used in Ref.~\cite{Xing2025}.

If $X$ merely shifts the energy available to the bath, $\Omega_{XE}=\Omega^0_{XE}(E-h_X(X;\lambda))$, we recover $E_X=h_X$ for a bath of any size. The coupling can, however, also change the density of states of the bath. Suppose, for example, that the Hamiltonian is $h_X(X)+\frac12a(X)\sum_{i=1}^ny_i^2$, in which the stiffness $a$ of the $n>2$ bath modes $y_i$ depends on $X$. At given $E-h_X$, stiffer modes are confined to a smaller volume, and integrating over the $y_i$ gives $\Omega_{XE}\propto a^{-n/2}(E-h_X)^{n/2-1}$. Relative to a reference bath with constant stiffness $a_0$ this is
\begin{equation}
 \Omega_{XE}(X,E)=e^{\sigma_X(X)}\,\Omega^0_{XE}\big(E-h_X(X)\big),
 \label{eq:product-count}
\end{equation}
where $h_X$ is the minimum energy compatible with $X$, and $\sigma_X=\frac n2\log(a_0/a)$ is the difference in Boltzmann entropy between the two baths at the same energy. The factor $e^{\sigma_X}$ does not depend on the energy, but it changes the energy at which the densities match. If the modes are stiffer than those of the reference ($\sigma_X<0$), the reference has the same density of states at a lower energy, $E_Y=e^{\sigma_X/k}(E-h_X)$ with $k=n/2-1$, and the rest of $E-h_X$ is assigned to $X$. Thus $E_X$ differs from $h_X$ and depends on $E$ (Appendix~\ref{sec:even-example}). For the centroid of a gas, which has no term of its own in the Hamiltonian, $h_X=0$ and the assignment is entirely entropic (Sec.~\ref{sec:box}).

The relative normalization in Eq.~\eqref{eq:matching} must be fixed because $\Omega_{XE}$ is a density in $X$. Under a change of coordinates from $X$ to $u(X)$, with absolute Jacobian $j(X)$, matching $\Omega_{uE}$ to the unchanged reference would give $E'_Y=j^{-1/k}E_Y$ for $\Omega^0_{XE}(\epsilon)\propto\epsilon^k$, and for a large bath $E_X$ would shift by $T\log j$. We must therefore match $j\Omega_{uE}=\Omega_{XE}$ instead. The assignment also depends on the reference, as do effective Hamiltonians at strong coupling~\cite{TalknerHanggi2020}. Changing the reference bath, at fixed counting measure and selected variables, changes only the division of energy and the definition of heat, and not the visiting frequencies, the entropy of a given cell, the MDE or the endpoint weights in Eq.~\eqref{eq:weights}. A change of the initial measure itself has different consequences (Appendix~\ref{app:projected-count}).

\subsection{Temperature, heat and work}
\label{sec:heat}
As in MDE~II, we define the inverse temperature of the bath as $\beta_0(E_Y)=\dd\log\Omega^0_{XE}(E_Y)/\dd E_Y$, which can be negative and depends on $(X,E;\lambda)$ only through $E_Y$. We call $T_0=\beta_0^{-1}$ the Clausius temperature, because it enters the Clausius relation~\eqref{eq:clausius} below. We take the system and bath together to exchange energy with their surroundings only through work. With this physical assumption and the heat convention of MDE~II, the first law along a smooth trajectory with velocity $F$ reads
\begin{align}
 \delta W&=\dd E=\partial_\lambda\mathcal H_\lambda\,\dd\lambda
       +F\cdot\nabla_\Gamma\mathcal H_\lambda\,\dd t,\nonumber\\
 \delta Q&=-\dd E_Y,\qquad \dd E_X=\delta W+\delta Q.
 \label{eq:first}
\end{align}
The first term of $\delta W$ is the work done by varying $\lambda$, and the second, equal to $F_{\rm ag}\cdot\nabla_\Gamma\mathcal H_\lambda\,\dd t$, is the work done by the agent. The endpoints $(X,E;\lambda)$ determine the total work and heat, although the two contributions to the work can separately depend on the path. If the control also acts directly on the bath, identifying $\delta Q$ with calorimetric heat requires specifying how the work is divided.

The division between energy and work is partly a convention, which does not affect the heat. At fixed motion and microscopic counting measures, $E'=E+U(X,t)$ translates the energy axis at given $X$ and leaves both CPVs unchanged at corresponding points. With the same reference bath and branch in Eq.~\eqref{eq:matching}, $E'_Y=E_Y$, $E'_X=E_X+U$, $\delta Q'=\delta Q$ and $\delta W'=\delta W+\dd U$, and both $\beta_0$ and $\sigma_\Omega$ are unchanged. For a force $f=-\nabla_q U(q,t)+g(q,p,t)$ on the particle of Sec.~\ref{sec:pumped}, for example, with $q$ among the selected variables, the potential force contributes $-\nabla_q U\cdot\dd q$ to the work if we leave $U$ out of the energy, and $\partial_t U\,\dd t$ if we include it. The contribution $g\cdot\dd q$ and the pumping rate $-\nabla_p\!\cdot g$ are common to both conventions. The familiar freedom to add a function of the control to the Hamiltonian~\cite{CampisiHanggiTalkner2011} is the special case $U=c(\lambda_t)$. Measuring the energy lost by the agent can fix the convention.

For a time-independent reference density of states, differentiating Eq.~\eqref{eq:matching} gives the exact Clausius relation
\begin{equation}
 \dd\log\Omega_{XE}=\beta_0(E_Y)\,\dd E_Y=-\beta_0(E_Y)\,\delta Q
 \label{eq:clausius}
\end{equation}
along each trajectory. It requires neither conditional equilibrium of $Y$ nor the second law. With the reference bath and the normalization fixed, any other division of the energy would add a further term. Equation~\eqref{eq:matching} also gives $\partial_\lambda E_X|_{X,E}=-\beta_0(E_Y)^{-1}\,\partial_\lambda\log\Omega_{XE}|_{X,E}$, a derivative at fixed $E$, whereas the work in Eq.~\eqref{eq:first} involves $\partial_\lambda\mathcal H_\lambda$ at fixed $\Gamma$.

The Clausius temperature is in general not the temperature read by a thermometer coupled to $Y$. Differentiating Eq.~\eqref{eq:matching} at fixed $X$ and $\lambda$ gives
\begin{equation}
 \beta_Y\equiv\partial_E\log\Omega_{XE}=\beta_0(E_Y)\,(1-\partial_EE_X),
 \label{eq:beta-distinct}
\end{equation}
where $\beta_Y$ is the surface inverse temperature. A thermometer reads $\beta_Y$ when it exchanges only small amounts of energy, and therefore measures $T_0$ only where $\partial_EE_X=0$. To show this, we hold $X$ and $\lambda$ fixed, switch off the external drive, and let $Y$ exchange energy at fixed total energy $E$ with a classical probe of known density of states $g(u)$, which starts at its minimum energy $u=0$. We neglect the coupling energy and assume equilibration with the product measure restricted to the joint shell, which requires stationarity under contact and does not follow from separate stationarity. Then
\begin{equation}
 p(u|X,E)=
 \frac{g(u)\,\Omega_{XE}(X,E-u;\lambda)}
      {\int\dd v\,g(v)\,\Omega_{XE}(X,E-v;\lambda)} ,
 \label{eq:probe}
\end{equation}
with a sum over degeneracies for discrete levels. For two nondegenerate levels $0,\epsilon$ the negative logarithm of the population ratio, divided by $\epsilon$, tends to $\beta_Y$ as $\epsilon\to0$, and for a continuous probe $\beta_Y$ is the negative slope of $\log[p(u|X,E)/g(u)]$ at $u=0^+$. Both limits require a smooth positive CPV and access to small energy exchanges.

One oscillator can measure two temperatures. For a one-dimensional harmonic oscillator $g$ is constant, and with $\Phi(E)=\int_{E_{\min}}^E\dd e\,\Omega_{XE}(X,e;\lambda)$ the density at zero, $p(0^+|X,E)=\partial_E\log\Phi(E)$, is the Gibbs, or volume, inverse temperature~\cite{DunkelHilbert2014}, whereas the negative logarithmic slope of the distribution gives the surface, or Boltzmann, inverse temperature. With the oscillator at $u=0$ we count the shell of the body at $E$, whereas if $u$ is not selected we count the volume $\Phi(E)$ below this shell. By equipartition on the energy shell the volume temperature is also the kinetic temperature, the mean of $p^2/m$ for each momentum component $p$ of the body. For $\Omega_{XE}\propto E^{n-1}$, $E_{\min}=0$ and $n>1$, the surface and volume temperatures are $T_Y=E/(n-1)$ and $T_{\rm G}=E/n$, and an oscillator calibrated by its canonical mean energy would read $\langle u\rangle=E/(n+1)$, because even a weakly coupled probe can take a finite share of the energy. Below we therefore measure surface temperature by the local slope or small-gap limit.

The surface and Clausius temperatures agree if $\Omega_{XE}=\Omega^0_{XE}(E-h_X)$, for which $\partial_E E_X=0$, and for a large bath, for which $\partial_E E_X=O(1/N_B)$ if the derivative of $E_X$ with respect to the energy per bath particle $E/N_B$ stays bounded at fixed $X$ and $\lambda$. The microcanonical temperature at finite coupling is studied in Ref.~\cite{MorenoUrbina2019}. Note that the motion on a single shell does not determine $\beta_Y$. In analogy with the generalized potential of Ref.~\cite{XingDing2024}, put $\mathcal U=-\log\rho^{\rm inst}_\lambda(X|E)$ in fixed units, so that $\beta_Y=\partial_E\log Z-\partial_E\mathcal U$. The distribution on each shell, which one ergodic trajectory can supply, fixes only the second term. Multiplying $Z$ by $e^{C(E,\lambda)}$ shifts $\beta_Y$ by $\partial_E C$ and can change contact predictions (Appendix~\ref{app:normalization}), whereas moving the energy origin by $c(\lambda)$ preserves the slope at corresponding points. If the temperature in the Clausius relation is to be the one that a thermometer reads, we must in general divide the entropy between $X$ and the bath as well (Appendix~\ref{sec:thermometry}). We keep the CPV matching of MDE~II throughout.

\subsection{Large-bath limit}\label{sec:hmf}
For a large bath CPV matching gives the Hamiltonian of mean force, as in MDE~II. Put $\beta=\beta_0(E)=1/T$, $S_0=\log\Omega^0_{XE}$ and $R(E)=\Omega_{XE}(X,E;\lambda)/\Omega^0_{XE}(E)$, so that by Eq.~\eqref{eq:matching} $\log R(E)=S_0(E-E_X)-S_0(E)$. Since $S_0''(E)=-1/(C_0T^2)$, where $C_0$ is the reference heat capacity, $E_X\simeq-T\log R(E)$ to leading order in $|E_X|/(C_0T)$. Consider a subsystem of fixed size and a bath whose $C_0$ is positive and extensive at fixed $T>0$, and suppose that the reference canonical weight has a single dominant saddle at $E$ of width $T\sqrt{C_0}$, a range of order $N_B^{-1/2}$ in the energy per bath particle. If $R$ is of order unity and has bounded derivative with respect to $E/N_B$, it varies negligibly over this range, and replacing it by its canonical average over the reference bath gives
\begin{equation}
 E_X\simeq-\frac1\beta\log
 \frac{\int\dd E\,\Omega_{XE}(X,E;\lambda)\,e^{-\beta E}}
 {\int\dd\epsilon\,\Omega^0_{XE}(\epsilon)\,e^{-\beta\epsilon}},
 \label{eq:hmf}
\end{equation}
the mean-force energy relative to the reference~\cite{Kirkwood1935,Jarzynski2004,Seifert2016,Jarzynski2017,TalknerHanggi2020,DingTuXing2022}, in canonical product coordinates the Hamiltonian of mean force $H^*$. For the product form~\eqref{eq:product-count} it is $H^*=h_X-T\sigma_X$. Expanding $S_0(E-h_X)$ to second order shows that the canonical weight ratio of two states $a$ and $b$ equals their CPV ratio at energy $E$ times $\exp[(h_a^2-h_b^2)/(2C_0T^2)+\cdots]$, where $h_a$ and $h_b$ are the values of $h_X$. The finite-size correction thus comes entirely from the energy shifts and not from $e^{\sigma_X}$. Canonical strong-coupling thermodynamics assigns $u^*=\partial_\beta(\beta H^*)$ and $s^*=\beta^2\partial_\beta H^*$ to $X$~\cite{Seifert2016}, here $u^*=h_X$ and $s^*=\sigma_X$, as in temperature matching (Appendix~\ref{sec:thermometry}), whereas CPV matching assigns $H^*=u^*-Ts^*$ to $X$ and $E-h_X+Ts^*$ to the bath. Both assignments give the same weight $e^{-\beta H^*}$ and total entropy change.

\subsection{Entropy balances and local detailed balance}
\label{sec:balances}
The MDE contains the transported CPV, whereas the heat follows from the instantaneous one, and their ratio therefore enters the entropy balance. Combining Eqs.~\eqref{eq:trajectory-entropy}, \eqref{eq:energy-split} and~\eqref{eq:clausius} gives, along each trajectory,
\begin{equation}
 \Delta s_{\md}=-\Delta\log P-\int\beta_0(E_Y)\,\delta Q
                    +\Delta\sigma_\Omega ,
 \label{eq:path-balance}
\end{equation}
where $P$ is the density per unit $\dd X\,\dd E$. The work done by a nonconservative force enters through $E$ and the pumping through $\sigma_\Omega$, and the two are separate effects. For a particle that moves in a plane, is coupled through a potential to a Hamiltonian bath and is subject to the additional force $f=\kappa(t)(-q_2,q_1)-\gamma(t)p$, for example, this force supplies power $\kappa(t)(q_1p_2-q_2p_1)/m-\gamma(t)|p|^2/m$, and its divergence in momentum space is $-2\gamma(t)$. With $w_\lambda=1$ in canonical coordinates every volume element changes by the same factor, and for an invertible flow onto the full phase space $\sigma_\Omega=2\int_0^t\gamma(s)\,\dd s$. The rotational force can thus do work even when $\gamma=0$ and $\sigma_\Omega=0$. Conversely, a force perpendicular to $p$ can have nonzero divergence and do no work, as $f=\alpha(p_2^2,-p_1p_2)$ with $\nabla_p\!\cdot f=-\alpha p_1$ shows. In the first example $\sigma_\Omega$ is the entropy $a_t$ pumped out by the agent, but in general it is not. The counting measure $w_\lambda$ can itself change with the control, and after projection onto $(X,E)$ only an average of $e^{a_t}$ over the unmonitored variables survives. If the reference motion carries $w_{\lambda_0}$ into $w_{\lambda_t}$, the two agree precisely when $(X,E,t)$ determines $a_t$ (Appendix~\ref{app:projected-count}). If it does not, we can select $a$ as a further variable, the record of the pumping (Appendix~\ref{app:record}).

Averaging Eq.~\eqref{eq:path-balance}, with the Gibbs entropies $S_X^G$ and $S_E^G$ of the marginals and the mutual information $I(X{:}E)$, gives
\begin{align}
 \Delta S^{XE}_{\md}
 &=\Delta S_X^G+\Delta S_E^G-\Delta I(X{:}E)\nonumber\\
 &\quad-\Big\langle\int\beta_0(E_Y)\,\delta Q\Big\rangle
       +\Delta\langle\sigma_\Omega\rangle .
 \label{eq:ensemble-balance}
\end{align}
For a finite bath $\beta_0(E_Y)$ generally fluctuates and must stay inside the average. This identity holds for any preparation, and neither $\sigma_\Omega$ nor its change has a prescribed sign. The inequality $\Delta S^{XE}_{\md}\ge0$ follows when a common kernel transports $P$ and $\Omega^{\rm tr}_{XE}$ as in Eq.~\eqref{eq:channel-transport}. The kernel~\eqref{eq:count-kernel} does so from an initial preparation in conditional equilibrium and, under autonomy, between any two successive times.

Under the reversal conditions of Sec.~\ref{sec:ft}, Eq.~\eqref{eq:weights} gives for transition densities per unit $\dd X\,\dd E$
\begin{equation}
 \log\frac{K_F}{K_R}
 =\Delta\log\Omega^{\rm tr}_{XE}
 =-\int\beta_0(E_Y)\,\delta Q+\Delta\sigma_\Omega .
 \label{eq:thermal-weights}
\end{equation}
The reverse kernel uses the time reversal of the final microscopic counting measure, and resetting this measure to $w_{\lambda_t}\,\dd\Gamma$ before reversal can change $K_R$, even when the projected CPVs agree (Appendix~\ref{app:projected-count}). The reverse dynamics must be specified even when all the selected variables are even, $r^*=r$. For $\sigma_\Omega=0$ we recover local detailed balance as in MDE~II, which also tests Eq.~\eqref{eq:ft} with six particles (Sec.~\ref{sec:box}). Related microcanonical results are known~\cite{Jarzynski2000,Cleuren2006,TalknerHanggiMorillo2008}. Suppose that the instantaneous family uses a common $w$, that the motion and time reversal both preserve $w\,\dd\Gamma$, and that the energy transforms compatibly. Starting each protocol in the canonical state at its own initial control and common inverse temperature $\beta$ then gives the Crooks relation and Jarzynski equality for $W=E_1-E_0$~\cite{Crooks1999,Jarzynski1997}.

For a system in contact with a large heat bath the balance also extends the maximum work of Sec.~\ref{sec:work} to a process between any two distributions. If the bath receives the mean heat $Q_B$, its mean entropy change is $\beta Q_B$ by Eq.~\eqref{eq:clausius}, and the second law for system and bath, $\Delta S_{\md}+\beta Q_B\ge0$, bounds the mean work done on the system, $\overline W=\Delta\langle E\rangle+Q_B\ge\Delta(\langle E\rangle-TS_{\md})$. For fixed $w$ the equilibrium free energy of Eq.~\eqref{eq:free} obeys $\partial_\lambda F=\langle\partial_\lambda\mathcal H_\lambda\rangle_\beta$, and if $w_\lambda$ varies with the control, this derivative acquires the additional term $-T\langle\partial_\lambda\log w_\lambda\rangle_\beta$.

\section{Temperature and heat exchange between finite systems}
\label{sec:small-T}
\begin{figure*}[t]
\centering
\includegraphics[width=\textwidth]{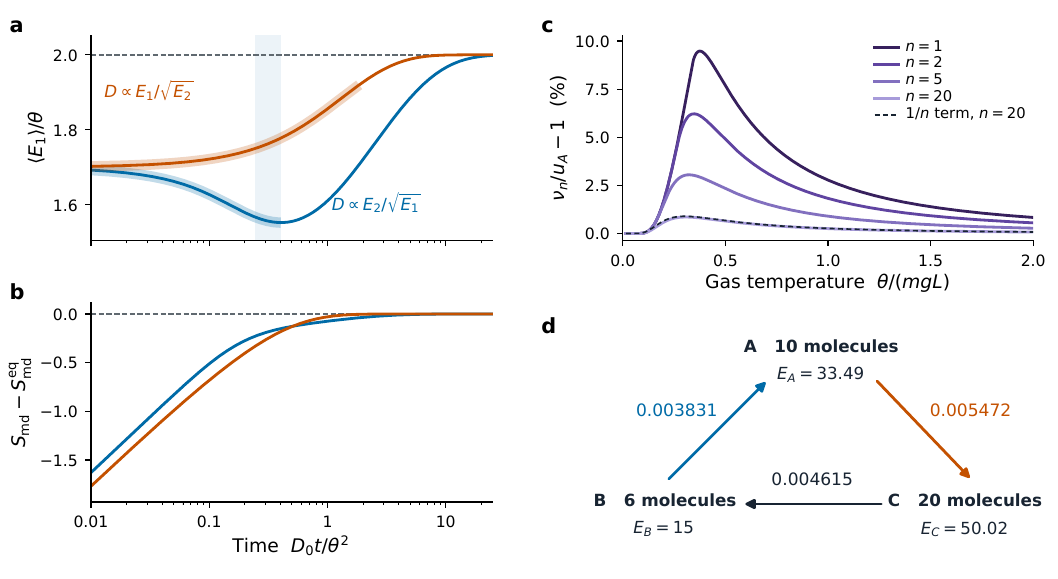}
\caption{Heat exchange between finite bodies. (a)~Mean energy of a gas of two hard disks, initially at energy $1.7\,\theta$, in contact with a gas of twenty disks initially at $20.3\,\theta$. Both diffusion coefficients equal $D_0$ when the smaller gas has the energy $2\,\theta$. The thick part of the blue (orange) curve shows heat flow from cold to hot according to the kinetic (small-gap probe) temperatures. In the shaded interval both thermometers give the lower reading for the gas losing energy. (b)~MDE of the energy distribution relative to its equilibrium value for the same two couplings. (c)~Percentage departure from the canonical mean $u_A$ of the initial energy $\nu_n$ at which a particle in a uniform gravitational field exchanges zero mean heat with a gas of $n$ disks at kinetic temperature $\theta$. For $n=20$ the dashed line gives the leading $1/n$ correction. (d)~Mean net heat transfers in three separate pairwise contacts between samples of the same gas of rigid polar molecules. Only A is in a uniform electric field $\mathcal E$. Energies and mean transfers are in units of $\theta_0=2\mu\mathcal E/3$, where $\mu$ is the molecular dipole moment. Each pair is prepared afresh. Appendix~\ref{app:temperature-numerics} gives the calculations.}
\label{fig:temperature}
\end{figure*}

For large bodies, temperature tells us which way heat will flow. For small ones it need not. Figure~\ref{fig:temperature}(a) shows the mean energy of a gas of two hard disks in thermal contact with a gas of twenty. We vary only the coupling. The two curves start from the same energy and approach the same equilibrium mean, yet one initially rises and the other falls.

Comparing the two initial temperatures cannot tell us which way heat first flows. Can it at least tell us which body gains heat on average by the time the two equilibrate? The two densities of states suffice to calculate the net transfer. Yet three samples of the same gas can give heat to one another in cyclic order in separate pairwise contacts. No temperature assigned to each body separately can predict all three directions.

With gases of different sizes, such a cycle is possible for any body whose heat capacity varies with temperature. The interval of energies in which it occurs shrinks in inverse proportion to the gas size, yet a cycle remains possible for arbitrarily large finite gases. None of this violates the second law, because the net heat measures only the change of the mean energy, whereas the entropy depends on the whole distribution of the energy.

\subsection{The direction of the heat current}
\label{sec:contact-current}
We prepare two Hamiltonian systems independently, each in the microcanonical ensemble at energy $E_i$, and bring them into weak contact at $t=0$. We neglect the contact work and the interaction energy, so the total energy $E=E_1+E_2$ is fixed. We assume that the motion preserves the product measure restricted to the joint shell and that no other conserved quantity constrains the exchange. We select the energy $e$ of body~1. Its CPV is $\Omega_{12}(e)=\Omega_1(e)\Omega_2(E-e)$, where $\Omega_i$ is the density of states $Z_i$ of Sec.~\ref{sec:equilibrium}.

The CPV counts the microstates at each division of the energy. The heat current $J_1=\dd\langle e\rangle/\dd t$ into body~1 also depends on how rapidly the bodies exchange energy at each division. For two chaotic systems with sufficiently short correlation times and interaction $\varepsilon V$, we use the diffusion approximation of Ref.~\cite{Tikhonenkov2013} on time scales of order $\varepsilon^{-2}$. Such a limit has been proved for weakly coupled geodesic flows on manifolds of negative curvature~\cite{DolgopyatLiverani2011}. Let $D(e)$ be the diffusion coefficient of $e$, with $D\Omega_{12}$ vanishing at both ends of the energy range. Since the equilibrium density is proportional to $\Omega_{12}$ and the equilibrium probability current vanishes, Eq.~\eqref{eq:generator} with $u=0$ gives
\begin{equation}
 J_1=\big\langle D\,(\beta_1-\beta_2)\big\rangle
       +\big\langle\partial_e D\big\rangle,
 \label{eq:two-body-current}
\end{equation}
where $\beta_i=\dd\log\Omega_i/\dd E_i$ is evaluated at $E_1=e$ and $E_2=E-e$, and $D$ is differentiated at fixed $E$. At a given energy division the first term favours heat flow towards the body with the larger $\beta_i$. For positive surface temperatures $1/\beta_i$ this is the colder body. The second term describes a drift towards larger $D$ which can reverse the current in small systems.

To see how the coupling affects $D$, let $V=A(q_1)B(q_2)$ depend only on the positions, with $A$ and $B$ of zero microcanonical mean. Then $\dot e=-\varepsilon\dot A B$ and
\begin{align}
 D&=\varepsilon^2\!\int_0^\infty\!\dd\tau\,\langle\dot A(0)\dot A(\tau)\rangle_{E_1}\langle B(0)B(\tau)\rangle_{E_2}\nonumber\\
 &=\varepsilon^2\!\int_0^\infty\!\dd\tau\,\langle A(0)A(\tau)\rangle_{E_1}\langle\dot B(0)\dot B(\tau)\rangle_{E_2},
 \label{eq:kubo-D}
\end{align}
where the averages are microcanonical for the uncoupled bodies. The second line follows by two integrations by parts. The first derivatives of the autocorrelations vanish at zero lag by stationarity and are assumed to decay to zero at long times.

If $B$ decorrelates much faster than $A$, we may replace $\langle\dot A(0)\dot A(\tau)\rangle$ in the first line by $\langle\dot A^2\rangle$. For a hard-disk gas, changing the energy simply rescales the velocities, so $\langle\dot A^2\rangle\propto E_1$ and the integral of the autocorrelation of $B$ scales as $E_2^{-1/2}$. Thus $D\propto E_1/\sqrt{E_2}$. If $A$ decorrelates faster, the second line gives $D\propto E_2/\sqrt{E_1}$. Which observable decorrelates faster depends in part on the spatial scales over which $A$ and $B$ vary.

For the two gases in Fig.~\ref{fig:temperature}(a), $N_1=2$, $N_2=20$ and $\Omega_i\propto E_i^{N_i-1}$. We take $E=22\,\theta$, where $\theta$ is the mean energy per disk at equilibrium, and initially $E_1=1.7\,\theta$. For illustration we use each limiting form of $D$ over the whole energy range, with $D=D_0$ at $e=2\,\theta$. For $D\propto E_1/\sqrt{E_2}$ the smaller gas gains energy from the outset. For $D\propto E_2/\sqrt{E_1}$ it loses energy until $D_0t/\theta^2\simeq0.405$. Its mean energy finally reaches $2\,\theta$ in both cases.

Initially the smaller gas is colder by the kinetic, or volume, temperature $E_i/N_i$ ($0.85\,\theta$ against $1.015\,\theta$), and hotter by the surface temperature $1/\beta_i$ ($1.70\,\theta$ against $1.07\,\theta$). During the exchange the kinetic temperature is $\langle E_i\rangle_t/N_i$. To obtain the other reading we stop the exchange at time $t$ in independent copies of the pair and let a weakly coupled two-level probe equilibrate with gas~$i$ in each copy. In the small-gap limit the mean excitation probability gives the reading $1/\langle\beta_i\rangle_t$ (Sec.~\ref{sec:heat}). A probe left in contact would also have to respond faster than the exchange.

On the orange curve the smaller gas gains heat even though its probe reading stays higher until $D_0t/\theta^2\simeq1.9$. On the blue curve, from $D_0t/\theta^2\simeq0.24$ until the minimum, {\em both} thermometers give the lower reading for the gas losing heat. Throughout both processes the MDE increases, as Fig.~\ref{fig:temperature}(b) shows.

These initial currents refer to the diffusion time scale. At the instant of preparation $-\varepsilon\langle\dot A B\rangle=0$ by velocity reversal symmetry for the smooth coupling above. With an elastic contact we can test the dependence on the coupling directly at $t=0^+$. A small fixed surface of negligible thickness in the joint configuration space reflects on both sides, does no work and excludes no volume. In mass-weighted coordinates its normal has components $(a,-b)$ along one coordinate of each gas, with $a,b>0$ and $a^2+b^2=1$. The orientation of the surface determines the relative impulses on the gases.

At the energies in Fig.~\ref{fig:temperature}(a) the smaller gas initially gains energy for every orientation, as it does for ordinary elastic collisions at any positive mass ratio. At $E_1=1.98\,\theta$ and $E_2=20.02\,\theta$, however, it initially loses energy for small $a/b$ and gains energy for large $a/b$ (Appendix~\ref{app:elastic-contact}). In either case its mean gain on equilibration is $0.02\,\theta$.

\subsection{The zeroth law and net heat transfer}
\label{sec:cyclic-heat}
The two curves in Fig.~\ref{fig:temperature}(a) end at the same mean energy because both couplings lead to the same equilibrium distribution, $P_{12}(e|E)=\Omega_{12}(e)/\int\dd v\,\Omega_{12}(v)$. Whenever $\langle e\rangle_t$ relaxes to the mean of this distribution, the net heat received by body~1 is
\begin{equation}
 Q_{1\leftarrow2}=\int_0^\infty\!\dd t\,J_1(t)
 =\frac{\int\dd e\,e\,\Omega_{12}(e)}{\int\dd e\,\Omega_{12}(e)}-E_1 .
 \label{eq:net-heat}
\end{equation}
This is $-Q_{A\to B}$ in Eq.~(30) of Ref.~\cite{HilbertHanggiDunkel2014} for $A=1$, $B=2$. We take the long-time limit before that of vanishing coupling. If the motion is ergodic but the ensemble mean does not relax, the ratio of integrals still gives the time average of $e$ along a typical trajectory.

To calculate this mean we need the relative numbers of microstates at different energies of each body. The separate microcanonical distributions, each normalized to unity on its own shell, leave these ratios undetermined (Appendix~\ref{app:normalization}).

We distinguish two tests. In each we prepare every pair afresh. The operational zeroth law requires zero mean heat exchange on equilibration to be transitive~\cite{SwendsenWang2016}. If A exchanges no heat on average with B, and B none with C, the same must hold for A and C. Independently, we ask whether a temperature orders the transfers of nonzero mean~\cite{HilbertHanggiDunkel2014}. We require $T_i(E_i)>T_j(E_j)$ whenever $Q_{j\leftarrow i}>0$ and impose no condition when $Q_{j\leftarrow i}=0$. Each body may have its own temperature function, but its reading must be independent of its partner.

For densities of states $\Omega_i(e)\propto e^{c_i-1}$ with $c_i>0$, the volume temperature passes both tests~\cite{HilbertHanggiDunkel2014}. The equilibrium distribution of $e/E$ is a beta distribution with parameters $c_1,c_2$, so that
\begin{equation}
 Q_{1\leftarrow2}=\frac{c_1c_2}{c_1+c_2}
 \left(\frac{E_2}{c_2}-\frac{E_1}{c_1}\right).
 \label{eq:power-transfer}
\end{equation}
Here $E_i/c_i=\int_0^{E_i}\dd e\,\Omega_i(e)/\Omega_i(E_i)$ is the volume temperature. For a gas $G_n$ of $n$ hard disks in two dimensions it is the kinetic energy per disk, since $c_i=n$.

Even here the mean differs appreciably from the most probable energy. In Fig.~\ref{fig:temperature}(a) the smaller gas gains $0.3\,\theta$ on average, yet with probability $0.49$ it ends with less energy than it started with. Its most probable final energy is $1.1\,\theta$, well below the mean $2\,\theta$. The two surface temperatures are equal at the most probable energy and not at the mean, since $\partial_e\log\Omega_{12}=\beta_1-\beta_2$ vanishes at a smooth interior maximum.

Even when the means stay fixed, contact can broaden both energy distributions~\cite{Corti2023}. Nor does agreement of probe readings {\em after} equilibration~\cite{HilbertHanggiDunkel2014} tell us whether heat was exchanged on average. Whenever $\Omega_{12}$ vanishes at both endpoints, integration of $\partial_e\Omega_{12}$ gives $\langle\beta_1\rangle=\langle\beta_2\rangle$ in joint equilibrium, whatever the initial division.

For more general densities of states, equality of volume or surface temperatures need not imply zero mean transfer~\cite{HilbertHanggiDunkel2014,Wang2015}. Indeed, we can reverse the transfer by moving a wall inaccessible before contact. Consider a particle of mass $m$ in a two-dimensional box of height $L$ in a uniform gravitational field. Its accessible height at energy $e$ is $\min(e/mg,L)$, so its density of states is proportional to $\min(e,mgL)$. We prepare the particle at $0.95\,mgL$ and a gas $G_2$ at $1.05\,mgL$. The particle is colder by both measures. In units of $mgL$ the kinetic temperatures are $0.475$ and $0.525$, since half the particle energy is potential on average, and the surface temperatures are $0.95$ and $1.05$.

With $\Omega_{12}(e)\propto\min(e,mgL)(2mgL-e)$, Eq.~\eqref{eq:net-heat} gives the particle a mean final energy $13\,mgL/14$, a loss of $3\,mgL/140$. Doubling the height of the box changes neither the initial microstates nor the isolated motion of the particle, and leaves both temperature readings unchanged. Yet now $\Omega_{12}(e)\propto e(2mgL-e)$ and the particle gains $mgL/20$ on average. The reason is that the integral in Eq.~\eqref{eq:net-heat} covers every possible division of the energy, including those at which the particle can reach the lower ceiling.

The failure of two particular temperature scales does not rule out others. We can test transitivity without choosing a scale at all. Prepare gases $G_n$ of different sizes at the same energy per disk $\theta$. Any two of them exchange zero mean heat by Eq.~\eqref{eq:power-transfer}. Let $\nu_n(\theta)$ be an initial energy at which a third body A exchanges zero mean heat with $G_n$. Transitivity requires the same preparation of A to give zero mean transfer for every gas size. We can use any body with density of states proportional to $e^{n-1}$ in place of $G_n$.

Consider three samples A, B and C of the same ideal gas of rigid polar diatomic molecules in three dimensions, with $10$, $6$ and $20$ molecules respectively. Only A is in a uniform electric field $\mathcal E$. In B and C the three translational and two rotational momenta per molecule give a density of states proportional to $e^{5N/2-1}$, so B and C play the roles of $G_{15}$ and $G_{50}$. In A each dipole $\mu$ at angle $\alpha$ to the field has the additional energy $\mu\mathcal E(1-\cos\alpha)$.

The field and all three volumes are fixed. Since the field acts only on the orientations, the centres of mass are uniformly distributed in each vessel both before contact and after equilibration. Each gas obeys $pV=NT^{\rm kin}$, where $\tfrac32NT^{\rm kin}$ is the mean translational kinetic energy. We allow weak collisions to exchange energy between translation and rotation, taking the ideal gas limit after equilibration.

Take $\theta_0=2\mu\mathcal E/3$ as the unit of energy and prepare B and C at $15\,\theta_0$ and $50\,\theta_0$, respectively. B and C then exchange zero mean heat. For A, Eq.~\eqref{eq:net-heat} gives two different energies for zero mean exchange (Appendix~\ref{app:polar-gases}),
\begin{equation}
 \frac{\nu_{15}(\theta_0)}{\theta_0}\simeq 33.501517,\qquad
 \frac{\nu_{50}(\theta_0)}{\theta_0}\simeq 33.469213 .
 \label{eq:neutral-polar}
\end{equation}
At $E_A=\nu_{15}(\theta_0)$, A exchanges zero mean heat with B, as does C, yet A gives $0.020174\,\theta_0$ on average to C. Thus zero mean heat exchange is not transitive.

So far only one transfer is nonzero, giving just one inequality for the temperatures. To obtain three strict inequalities we prepare A between the two zeros, at $E_A=33.49\,\theta_0$. It now gains energy from B and loses energy to C on average. Raising $E_C$ alone to $50.02\,\theta_0$ makes C give heat to B without changing either of the other directions. We obtain the cycle in Fig.~\ref{fig:temperature}(d),
\begin{align}
 &(Q_{A\leftarrow B},\,Q_{C\leftarrow A},\,Q_{B\leftarrow C})\nonumber\\
 &\quad\simeq(0.003831,\,0.005472,\,0.004615)\,\theta_0 .
 \label{eq:heat-triangle}
\end{align}
Each gas starts at the same energy in the two experiments involving it. A temperature predicting all three transfers would therefore require $T_B(E_B)>T_A(E_A)>T_C(E_C)>T_B(E_B)$. No choice of shell weights or of a relation between temperature and entropy can give such an ordering. Passing a thermometer successively between gases~\cite{Bauer2022} would be a different experiment, since its energy would fluctuate at the second contact.

The initial kinetic temperatures of A, B and C are $0.998386$, $1$ and $1.0004$ in units of $\theta_0$. The coldest gas, A, gives heat to the hottest, C. For any strictly increasing thermometer scales we can avoid ties by small changes of the initial energies, since the signs in Eq.~\eqref{eq:heat-triangle} persist. At least one transfer must then go from cold to hot.

Appendix~\ref{app:box-cycles} gives a cycle with three smooth, strictly increasing and strictly log-concave densities of states at positive energies. Another uses the densities of states of Fig.~7 of Ref.~\cite{HilbertHanggiDunkel2014} and samples only their increasing branches (Appendix~\ref{app:hhd-cycle}).

\subsection{Existence of a common temperature scale}
\label{sec:gas-criterion}
The molecular cycle was possible because $\nu_n(\theta)$ depends on the size of the gas at fixed $\theta$. We now calculate this dependence for a general body A. As $n\to\infty$, $G_n$ becomes a canonical bath and $\nu_n(\theta)$ tends to the canonical mean energy $u_A(\theta)$. At finite $n$ the condition of zero mean transfer is the self-consistency equation of Campisi, Talkner and H\"anggi, Eq.~(5) of Ref.~\cite{CampisiTalknerHanggi2009}, with bath heat capacity $n$, temperature $\theta$ and subsystem mean energy $\nu_n$.

Let $C_A(\theta)=\dd u_A/\dd\theta$ be the canonical heat capacity. The first finite-size correction to the canonical average~\cite{LebowitzPercusVerlet1967,CancriniOlla2017} gives the zero near $u_A$ (Appendix~\ref{app:gas-criterion}),
\begin{equation}
 \nu_n(\theta)=u_A(\theta)
 -\frac{\theta^2}{2n}\frac{\dd C_A}{\dd\theta}
 +O(n^{-2}).
 \label{eq:neutral-shift}
\end{equation}

The terms proportional to $C_A$ itself cancel, leaving the leading shift proportional to its temperature derivative. For the polar gas the field energy per molecule is bounded by $3\theta_0$. As the orientations become more nearly uniform with increasing temperature, their contribution to $C_A$ falls, consistently with $\nu_{15}>\nu_{50}$ in Eq.~\eqref{eq:neutral-polar}. Figure~\ref{fig:temperature}(c) shows the same effect for the particle in the gravitational field, whose heat capacity falls as the ceiling becomes accessible. At $\theta=mgL/2$ we find $\nu_n/(mgL)=0.843482\ldots+0.113328\ldots/n+O(n^{-2})$, giving $0.849149$ for $n=20$. Direct integration gives $\nu_{20}/(mgL)=0.848942\ldots$ and $\nu_2/(mgL)=0.884646\ldots$.

Whenever $C_A'(\theta)\ne0$, the two gases $G_n$ and $G_{2n}$ give zeros separated to leading order by $\theta^2|C_A'(\theta)|/(4n)$. Near each zero the slope of the mean heat received by A as a function of its initial energy is $-1+O(n^{-1})$. Thus for sufficiently large $n$ a preparation between the zeros gains heat from one gas and loses heat to the other. A small change in the gas temperatures completes the cycle, just as for the polar molecules (Appendix~\ref{app:gas-criterion}). Thus the interval of initial energies of A between these zeros shrinks as $1/n$, yet a cycle remains possible for arbitrarily large finite gases.

Consider now A together with the gases $G_n$ of all positive integer sizes. Suppose that $\Omega_A$ is positive almost everywhere on an interval with finite lower endpoint $E_0$, vanishes outside it and gives a finite canonical partition function on an open interval of positive temperatures. Under the assumptions of Eq.~\eqref{eq:net-heat}, a common temperature scale orders every nonzero mean transfer for every pair and all initial energies in this family if and only if, up to sets of measure zero,
\begin{equation}
 \Omega_A(e)=K(e-E_0)^{c-1}\quad(e>E_0),\qquad c,K>0.
 \label{eq:power-criterion}
\end{equation}
Indeed, the absence of cycles requires $C_A=c$ throughout the temperature interval. Then $u_A$ is affine in $\theta$, and inversion of the Laplace transform of the partition function gives the power law on the entire half-line above $E_0$ (Appendix~\ref{app:gas-criterion}). Conversely, Eq.~\eqref{eq:power-transfer} supplies the temperature scale once the energy of A is measured from $E_0$.

The family of gases is essential here. Two copies of the same body share their energy equally on average by symmetry, so their initial energies alone order all transfers, whatever the density of states.

\subsection{Heat transfer and the entropy inequality}
\label{sec:pair-entropy}
At the minimum of the blue curve in Fig.~\ref{fig:temperature}(a) the heat current vanishes and changes sign, while the MDE in panel~(b) continues to grow. To see why, let $P(e,t)$ be the density of the energy of body~1 and $j=-D\Omega_{12}\partial_e(P/\Omega_{12})$ its probability current in the diffusion approximation. With no flux through the endpoints, $\partial_tP=-\partial_e j$ and Eq.~\eqref{eq:diff-rate} give, for $t>0$,
\[
 J_1=\int\dd e\,j,\qquad
 \dot S_{\md}=\int\dd e\,\frac{j^2}{DP}\ge0 .
\]
The heat current is linear in $j$ and the entropy production quadratic. At the minimum the mean energy is still below $2\,\theta$, so $j$ cannot vanish everywhere. Probability currents at different energies cancel in the first integral but add to the entropy production in the second. The Cauchy--Schwarz inequality gives $J_1^2\le\langle D\rangle\,\dot S_{\md}$, a bound of the kind known for heat engines~\cite{ShiraishiSaitoTasaki2016}. The entropy production thus limits the size of the heat current, but not its direction.

More generally, the net heat measures a change of the mean energy, whereas the MDE depends on the whole distribution of the energy division. Divide the allowed range of $e$ into small intervals and let $\pi_k=\int_k\dd e\,P_{12}(e|E)$. We sample the joint shell uniformly within the initial interval $k_0$, recovering the separate microcanonical preparations as its width tends to zero. This is a preparation in conditional equilibrium, so by Eq.~\eqref{eq:hidden-production} the MDE cannot fall below its initial value.

Explicitly, let $p_k(t)$ be the probability of finding $e$ in interval $k$ at time $t$. The microstates that start in $k_0$ and arrive in $k$ occupy a fraction $\pi_{k_0}p_k(t)$ of the shell by conservation of phase volume. This fraction cannot exceed $\pi_k$, and hence
\begin{equation}
 S_{\md}(t)-S_{\md}(0)
 =\sum_{k:p_k(t)>0}p_k(t)\log\frac{\pi_k}{\pi_{k_0}p_k(t)}
 \ge0 .
 \label{eq:pair-entropy}
\end{equation}
This bound holds at every time, even without equilibration. In the diffusion approximation the MDE also increases monotonically. At equilibrium $p_k=\pi_k$ and the increase is $-\log\pi_{k_0}$, even if the mean energy has stayed fixed.

The preparation also explains why the exchange fluctuation theorem of Jarzynski and W\'ojcik~\cite{JarzynskiWojcik2004} does not exclude the cycle. For two independent canonical preparations at inverse temperatures $\beta_1$ and $\beta_2$, conservation of phase volume gives $(\beta_1-\beta_2)\langle q\rangle\ge0$ for the heat $q$ received by body~1. Thus on average heat flows from hot to cold, whatever the sizes of the bodies. With prescribed initial energies, Eq.~\eqref{eq:weights} relates a transfer $q$ starting at $(E_1,E_2)$ to a transfer $-q$ starting at $(E_1+q,E_2-q)$. For $q\ne0$ these are different preparations. The relation therefore does not compare the probabilities of gaining and losing the same amount of energy from the same initial division.

Heat transfer from cold to hot has been discussed in connection with phase separation~\cite{GrossKenney2005} and long-range interactions~\cite{Hou2019}. Failures of the zeroth law have been found for systems with negative specific heat~\cite{RamirezHernandez2008} and for a nonergodic interaction~\cite{GaveauSchulman2011}. Initial correlations can also reverse heat transfer~\cite{Partovi2008,JenningsRudolph2010,Micadei2019}. In the molecular cycle and the cycles of Appendix~\ref{app:box-cycles}, all three bodies have positive heat capacities, the preparations are independent and each pair is assumed to equilibrate on its joint shell. Even under these conditions the entropy inequality does not imply the Clausius statement formulated in terms of the direction of mean heat transfer.

\section{Examples}
\label{sec:examples}
We treat all the examples in the same way: we select the variables, count the microstates compatible with them at preparation, let the motion transport the resulting CPV, and compare the probability distribution with it. For a bath we count all the states at its energy, for an agent only the state in which it was prepared. The examples show that the motion of the selected variables does not determine the entropy production, because the same motion can belong to different CPVs. The string of Sec.~\ref{sec:string} also shows what the transported CPV measures.

\subsection{The box diffusion problem}
\label{sec:box}
We return to the gas of the Introduction, the box diffusion problem of MDE~I and II~\cite{MDE1,MDE2}, in which the variable of interest is the position of the centroid. We consider $N$ hard disks of mass $m$ and radius $a$ in an isolated square box $[0,L]^2$, with
\begin{equation}
 H=\sum_{i=1}^N\frac{|\bm p_i|^2}{2m}+\sum_{i<j}U(|\bm r_i-\bm r_j|)+\sum_iV_{\rm wall}(\bm r_i),
 \label{eq:box-H}
\end{equation}
where $U$ and $V_{\rm wall}$ are the hard-core and wall potentials. The selected variables are the centroid $\bm R=N^{-1}\sum_i\bm r_i$ and the total energy $E$. The unmonitored variables are the relative positions and all the momenta, including the total momentum $\bm P$. Since the potential energy of any allowed configuration is zero, the position and momentum integrals in Eq.~\eqref{eq:energy-count} factorize, giving, per unit $\dd^2R\,\dd E$,
\begin{equation}
 \Omega_{\bm R E}(\bm R,E)=C_NE^{N-1}\,V^{\rm conf}(\bm R),
 \label{eq:box-cpv}
\end{equation}
with $C_N=(2\pi m)^N/\Gamma(N)$, to be multiplied by $1/N!$ if the particle labels are not selected~\cite{Jaynes1992,Frenkel2014}. Here $V^{\rm conf}(\bm R)$ is the configurational volume of non-overlapping disks within the box at given centroid, which is largest at the centre of the box. In Fig.~\ref{fig:box}(b) the symbols give the resulting equilibrium density~\eqref{eq:microcanonical-reference}, integrated over $R_y$, from Monte Carlo integration, and the lines are density estimates from the time spent at different $R_x$ along a single molecular dynamics trajectory, for $N=10$ and $15$. The two agree. For so few particles, cells whose Boltzmann entropies are lower by an amount of order unity are visited quite often.

In the simulations of MDE~I, all disks were initially in the left half of the box and the total momentum was zero. The estimated MDE rises rapidly and then fluctuates about an almost constant value [Fig.~\ref{fig:box}(c)]. The small variations of the estimated entropy at late times do not by themselves establish a decrease of the ensemble MDE. A decrease does follow if we reverse all velocities, which later restores the initial distribution, but the ensemble prepared by this reversal is far from conditional equilibrium. During the expansion the MDE grows, although the evolution of the centroid is not autonomous. For ten disks the mean centroid passes the centre and moves back towards the left; at $tv/L\simeq1.08$ it has recovered about $4\%$ of its initial displacement (inset). When it first passes the centre, its velocity is positive. Resampling the disks at fixed centroid and energy would set this velocity to zero by symmetry. The distributions with and without resampling thus immediately begin to differ, in violation of Eq.~\eqref{eq:closure}.

To estimate the bound of Eq.~\eqref{eq:hidden-production} on any decrease of the MDE, consider a slightly different preparation in which the gas is equilibrated in the left half ($a\le x_i\le L/2-a$), with momenta uniformly distributed on the energy shell. If $f(\bm R)$ is the fraction of all configurations at fixed $\bm R$ for which every disk is in the left half, then $I_{\rm hid}(0)=-\langle\log f(\bm R)\rangle_0$. Of the total entropy deficit of $10.3$ for $N=10$, Monte Carlo integration gives $3.1$ for $I_{\rm hid}(0)$ and the remaining $7.2$ for $\log Z-S_{\md}(0)$. Hence $S_{\md}(t)\ge S_{\md}(0)-3.1$. In Fig.~\ref{fig:box}(c), by contrast, the additional condition of zero initial total momentum makes the microscopic distribution singular on the energy shell, with $S^\Gamma=-\infty$ and $I_{\rm hid}=\infty$; a finite bound for that preparation would require smoothing in the total momentum.

\begin{figure}[!tbp]
\centering
\includegraphics[width=\columnwidth]{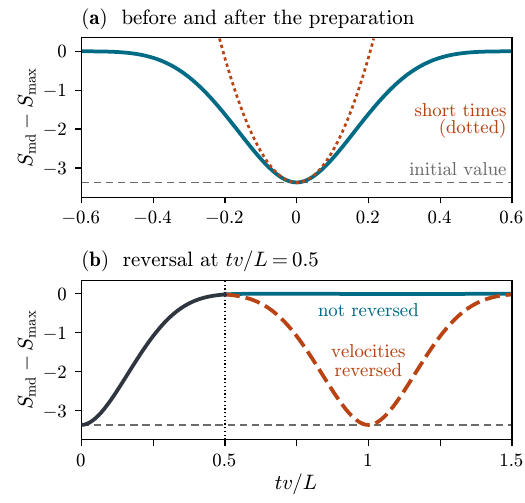}
\caption{Relaxation of ten hard disks from conditional equilibrium. The gas is prepared in equilibrium in a uniform field that pulls every disk to the left with the force $4T/L$, and the field is switched off at $t=0$. (a)~MDE of the horizontal centroid coordinate $R_x$ on the energy shell $E=10\,T$, measured from its maximum, after the preparation ($t>0$) and followed backwards in time from it ($t<0$). The dotted curve is the short-time law from Eq.~\eqref{eq:sym-curvature}, without a fitted parameter. (b)~The same after reversal of all velocities at $tv/L=0.5$ (dashed) and without reversal (solid). The horizontal lines mark the initial value. Time is in units of $L/v$ with $v=(E/Nm)^{1/2}$, as in Fig.~\ref{fig:box}. Averages over $10^6$ trajectories (Appendix~\ref{app:simulation}).}
\label{fig:relaxation}
\end{figure}

\textit{Relaxation from conditional equilibrium.} We also prepare the gas so that no information is hidden at the start. We let the ten disks come to equilibrium in a uniform field that pulls every disk to the left with the force $4T/L$, and switch the field off at $t=0$. The potential of the field depends on the configuration only through $R_x$. At given $R_x$ and $E$ all the compatible microstates are therefore equally likely, and the ensemble is in conditional equilibrium. The MDE of $R_x$ on the energy shell $E=10\,T$ starts $3.37$ below its maximum [Fig.~\ref{fig:relaxation}(a)]. At first it grows as $80\,(tv/L)^2$, as Eq.~\eqref{eq:sym-curvature} predicts, and at $tv/L=0.5$ it lies within $0.02$ of its maximum. It never falls below its initial value, as Eq.~\eqref{eq:hidden-production} requires. If we follow the same ensemble backwards in time from the preparation, the MDE grows in the same way. The preparation is thus the state of lowest MDE in both directions of time (Sec.~\ref{sec:closure}). In Fig.~\ref{fig:relaxation}(b) we reverse the velocities of all the disks at $tv/L=0.5$. The distribution of the centroid is then almost that of equilibrium, but the unmonitored variables hold the information that the centroid has lost, $I_{\rm hid}=3.35$. This information now returns, and the MDE falls back to its initial value at $tv/L=1$ before it grows again.

We can also assign an energy to the centroid (Sec.~\ref{sec:energy}). The centroid is built from positions alone. No term of Eq.~\eqref{eq:box-H} belongs to it, and no bare environment can be obtained by switching off an interaction. As in MDE~II, we therefore use the CPV at the centre $\bm R_{\rm ref}$ of the box as the reference, and Eq.~\eqref{eq:matching} gives~\cite{MDE2}
\begin{equation}
 E_X(\bm R,E)=E\left[1-\left(\frac{V^{\rm conf}(\bm R)}{V^{\rm conf}(\bm R_{\rm ref})}\right)^{1/(N-1)}\right],
 \label{eq:box-energy}
\end{equation}
with $\beta_0(E_Y)=(N-1)/(E-E_X)$. This energy vanishes at the centre and grows as the centroid approaches a wall. It is entropic in origin, because it measures the configurational volume that the rest of the gas loses when the centroid is held away from the centre, and the CPV has the product form~\eqref{eq:product-count} with $h_X=0$ and $e^{\sigma_X}\propto V^{\rm conf}(\bm R)$. The heat and work of Sec.~\ref{sec:heat} are thus defined for an isolated gas of a few particles. Finally, MDE~II tests the fluctuation relation~\eqref{eq:ft} on a driven gas of $N=6$ point particles, for which the endpoint CPV of the centroid is a product of Irwin--Hall densities. The predicted slope of the logarithm of the probability ratio against entropy production is unity, and with $4.5\times10^4$ trajectories in each direction MDE~II found $0.986\pm0.007$~\cite{MDE2}.

\subsection{Work extraction from the gas}
\label{sec:box-work}
How much work the gas can do depends on the variable we act on. Suppose first that the partition confining the gas to the left half of the box is a piston, and let the gas, initially at kinetic energy $E_0$, push the piston slowly from $x=L/2$ to $x=L$, lifting a load. For ergodic motion the adiabatic invariant is the phase volume below the energy~\cite{Hertz1910,Ott1979}, which is proportional to $\mathcal Q E^N$, where $\mathcal Q$ is the allowed configurational volume. The final energy is therefore $E_0(\mathcal Q_{\rm left}/\mathcal Q_{\rm box})^{1/N}$, and the work done on the load, minus the work of Sec.~\ref{sec:heat}, is
\begin{equation}
 W=E_0\Big[1-\Big(\frac{\mathcal Q_{\rm left}}{\mathcal Q_{\rm box}}\Big)^{1/N}\Big].
 \label{eq:piston-work}
\end{equation}
For the ten disks $\log(\mathcal Q_{\rm box}/\mathcal Q_{\rm left})=10.3$, which gives $W=0.643\,E_0$, compared with $E_0/2$ for point particles.

For a gas prepared in canonical equilibrium in the left half, no other process can extract more from the isolated gas. The piston acts on every disk and not on the centroid, and what matters for it is that all the disks are in the left half. We therefore select this property together with the energy, and for these variables the gas is in conditional equilibrium. The slow piston multiplies every energy by the same factor. The gas therefore ends in canonical equilibrium in the whole box with its MDE unchanged, and the bound~\eqref{eq:isolated-work} is attained. At temperature $T$ the ten disks have the mean energy $10\,T$ and deliver $6.4\,T$. If they stay in contact with a bath at $T$, they can deliver more, $T\log(\mathcal Q_{\rm box}/\mathcal Q_{\rm left})=10.3\,T$ by Eq.~\eqref{eq:single-shot}, because the bath supplies heat. Suppose instead that for the same gas we know only the distribution of the centroid and the energy. Of the entropy deficit of $10.3$ the part $I_{\rm hid}=3.1$ is then hidden (Sec.~\ref{sec:box}). Only the remaining $7.2$ enters the bounds~\eqref{eq:min-work} and~\eqref{eq:isolated-work}, which allow at most $7.2\,T$ with the bath and $5.1\,T$ without it. The knowledge that all the disks are in the left half is thus worth $3.1\,T$ of work with the bath and $1.3\,T$ without it.

Now replace the piston by a constraint $R_x\le\lambda$ on the centroid alone, which leaves individual disks free to cross $x=\lambda$. We first let the gas relax under the constraint at $\lambda_0$, and then increase $\lambda$ quasistatically until the constraint no longer acts. In Eq.~\eqref{eq:piston-work} we must now replace $\mathcal Q_{\rm left}/\mathcal Q_{\rm box}$ by the equilibrium fraction $F(\lambda_0)$ of the CPV with $R_x\le\lambda_0$. For $\lambda_0=L/2$ this fraction is exactly $1/2$ by symmetry, which gives only $W=0.067\,E_0$. Starting closer to the initial centroid we can do better: for $\lambda_0=0.4\,L$, none of $2.5\times10^5$ sampled initial configurations violated the constraint, and Monte Carlo integration gives $F=0.082$ and hence $W=0.22\,E_0$. The piston gives more work because at the mid-plane it excludes every configuration in which any disk protrudes into the right half, whereas the same constraint on the centroid alone still allows many of them.

\begin{figure}[!tbp]
\centering
\includegraphics[width=\columnwidth]{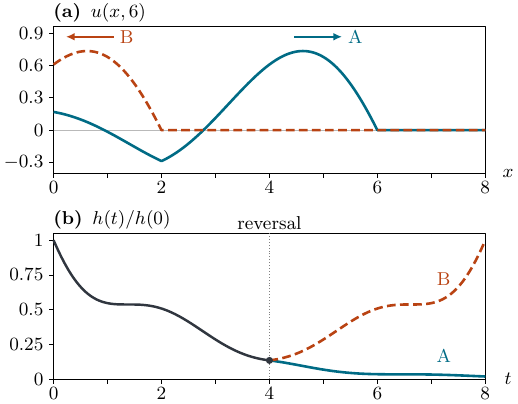}
\caption{Reversal at $\tau=4$ of the particle alone (A, solid) or of the particle and string (B, dashed). (a) String profiles at $t=6$. The arrows show the directions of propagation. (b) Particle energy in units of its initial value. The two preparations have identical particle states just after reversal. We take $m=c=1$, $V=q^2/2$, $G(q)=q$, $\gamma=0.45$, $q_0=0$ and $p_0=1$. The curves are the analytic solutions of the wave and particle equations.}
\label{fig:string}
\end{figure}

\subsection{Damping of a particle by a string}
\label{sec:string}
Friction contracts the area that an ensemble of particles occupies in the $(q,p)$ plane, and the transported CPV records the loss (Sec.~\ref{sec:pumped}). A particle attached to the end of a string shows where this area goes. The wave that the particle sets up carries energy away, and we now show that it also carries exactly the area that the particle loses. The same model shows how a Hamiltonian system gives exact friction, what we have to reverse to undo it, and why one Langevin equation can belong to different thermodynamics.

Let $u(x,t)$ be the transverse displacement of a semi-infinite string with mass per unit length $\varrho$ and tension $\varrho c^2$, and $\pi=\varrho\,\partial_tu$ its momentum density. Following Lamb~\cite{Lamb1900}, we attach a particle of mass $m$ to the end $x=0$. To allow for position-dependent friction, we take the displacement of the end to be a smooth function $G$ of the particle coordinate $q$:
\begin{align}
 H&=\frac{p^2}{2m}+V(q)+\int_0^\infty\!\dd x\Big[\frac{\pi^2}{2\varrho}+\frac{\varrho c^2}2(\partial_xu)^2\Big],\nonumber\\
 u(0,t)&=G\big(q(t)\big).
 \label{eq:lamb}
\end{align}
If the string is initially straight and at rest, the wave equation gives $u(x,t)=G(q_{t-x/c})$ for $0<x<ct$, while beyond the wave front the string is undisturbed. The string at $x$ thus records where the particle was at the earlier time $t-x/c$. The slope at the end is $-G'(q)\dot q/c$, and a displacement $\delta q$ moves the end by $G'(q)\delta q$. The force on the particle is therefore $\varrho c^2 G'(q)\partial_xu(0,t)=-\varrho c[G'(q)]^2\dot q$, and with $p=m\dot q$ we obtain
\begin{equation}
 \dot p=-V'(q)-\gamma(q)\,p,\qquad
 \gamma(q)=\frac{\varrho c\,G'(q)^2}m .
 \label{eq:string-eq}
\end{equation}
For $G(q)=q$ this is exactly the linear damping of Eq.~\eqref{eq:damped}, with $\gamma=\varrho c/m$. The friction requires no separation of time scales, only a preparation in which no wave comes in from infinity. The power radiated into the string, $\gamma(q)p^2/m$, equals the rate of loss of the particle energy $h=p^2/(2m)+V(q)$.

To calculate the area, we vary the two initial data $q_0,p_0$. The corresponding states of the full system lie on a two-dimensional surface $\mathcal S_t$. We write $\omega_t=\delta q_t\wedge\delta p_t$ for the area form of its projection onto the particle plane, which obeys $\dot\omega_t=-\gamma(q_t)\omega_t$. The wave now at $x$ left the particle at $t'=t-x/c$, where $\delta u=G'(q_{t'})\delta q_{t'}$ and $\delta\pi=\varrho\,\dd(\delta u)/\dd t'$. In $\delta u\wedge\delta\pi$ the term containing $G''$ drops out, which leaves the area $\gamma(q_{t'})\,\omega_{t'}/c$ per unit length, exactly what the particle lost at $t'$. Integrating over the string, we obtain
\begin{equation}
\int_0^{ct}\!\dd x\,\delta u\wedge\delta\pi
 =\int_0^t\!\dd t'\,\gamma(q_{t'})\,\omega_{t'}
 =\omega_0-\omega_t .
 \label{eq:string-area}
\end{equation}
The outgoing wave thus carries exactly the symplectic area lost by the particle. Area and energy are not lost together: at a turning point, $p=0$, the radiated power vanishes, whereas for $\gamma(q)>0$ an element of area about that point continues to contract.

In Sec.~\ref{sec:pumped} we obtained the transported CPV from the equation of motion of the particle alone. We can now see what it measures. It is the area of particle and wave together per unit area of the particle, the ratio of two area forms on the same surface,
\begin{equation}
 \Omega^{\rm tr}_t(q_t,p_t)=\frac{\omega_t+\int_0^{ct}\!\dd x\,\delta u\wedge\delta\pi}{\omega_t}
 =\frac{\omega_0}{\omega_t}=e^{a_t},
 \label{eq:area-cpv}
\end{equation}
with $\Omega_0=1$ and $a_t=\int_0^t\dd t'\,\gamma(q_{t'})$, and its logarithm is the entropy pumped along the trajectory. The state of the particle at $t$ fixes $q_0,p_0$ and with them the state of the string, and the number of string states compatible with it therefore does not grow. What grows is the area of the complete system that a unit area of the particle plane represents. This is why we define the CPV as a measure and not as a number of states.

Energy, area and entropy thus obey three parallel balances,
\begin{align}
 h_t+E_{\rm str}(t)&=h_0,\nonumber\\
 \omega_t+\omega_{\rm str}(t)&=\omega_0,\nonumber\\
 S^G_t+\langle a_t\rangle&=S^G_0,
 \label{eq:three-balances}
\end{align}
where $E_{\rm str}$ and $\omega_{\rm str}$ are the energy and the area carried by the wave. The first two are standard mechanics. The transported CPV links the second to the third, which is the conservation of the MDE.

The result is not limited to the string. Let a Hamiltonian agent be prepared in a definite state, and suppose that the particle motion $\dot q=p/m$, $\dot p=-V'(q)+f(q,p)$ is invertible over $[0,t]$, so that the final particle coordinates parametrize $\mathcal S_t$. The full Liouville volume vanishes on this surface, but the total symplectic form $\omega_{\rm tot}$ restricts initially to $\omega_0$ and is preserved by the Hamiltonian evolution, whereas the particle area contracts at the rate $\gamma_f=-\partial_p f$. Hence
\begin{equation}
 \omega_{\rm tot}\big|_{\mathcal S_t}=e^{a_t}\,\omega_t,\qquad
 a_t=\int_0^t\dd t'\,\gamma_f(q_{t'},p_{t'}),
 \label{eq:general-area}
\end{equation}
and the agent contributes $(e^{a_t}-1)\omega_t$. For $d$ degrees of freedom, with $\gamma_f=-\nabla_p\!\cdot f$, the induced $2d$-dimensional volume $(\omega_{\rm tot}|_{\mathcal S_t})^d/d!$ is $e^{a_t}$ times $\omega_t^d/d!$, whereas the two-form itself is a multiple of $\omega_t$ only for a conformally symplectic flow, with the factor $e^{a_t/d}$ for isotropic linear friction. In each case the CPV is the induced symplectic volume per unit particle volume. Another such agent is a cold gas of light particles that the particle reflects, which gives a drag quadratic in the velocity. Each collision multiplies the momentum of the particle by $(m-m_{\rm g})/(m+m_{\rm g})$, the struck gas particle carries away the lost area, and the record is the number of gas particles struck.

\textit{Reversing the motion.} So far the motion of the particle does not depend on the history recorded in the wave. To see when this changes, let $G(q)=q$ and allow for an incident wave, $u=u_{\rm in}(x+ct)+u_{\rm out}(x-ct)$. Eliminating $u_{\rm out}'$ with the boundary condition gives $\dot p=-V'(q)-\gamma p+2\varrho c^2u_{\rm in}'(ct)$. The incident force depends on the part of the initial string motion that is just reaching the particle. Let $q_F(t),p_F(t)$ be the solution with the string initially at rest, and consider two preparations at time $\tau$. In both we reverse the particle momentum, replacing $p_F(\tau)$ by $-p_F(\tau)$. In preparation A we leave the string alone, whereas in B we also reverse $\pi(x,\tau)$ everywhere on the string. The two have the same particle state, string profile and total energy. In A the wave continues outwards, and Eq.~\eqref{eq:string-eq} still applies. In B the wave returns, and for $0<s<\tau$ time reversal gives $q_B(\tau+s)=q_F(\tau-s)$ and $p_B(\tau+s)=-p_F(\tau-s)$. The incident force is now $2\gamma p_B$, and friction turns into antifriction, $\dot p_B=-V'(q_B)+\gamma p_B$. At $2\tau$ the string is again at rest, and the particle has recovered all its initial energy. For the harmonic oscillator of Fig.~\ref{fig:string}, $q_F(t)=e^{-\gamma t/2}\sin(\nu t)/\nu$ with $\nu^2=1-\gamma^2/4$ in the units of the figure, and at $2\tau$ the particle in A has only $1.97\%$ of its initial energy left. A finite string longer than $2c\tau$ gives exactly the same result, since no disturbance reaches its far end during the experiment.

Relative to its value just after reversal, the area occupied by an ensemble in the particle phase plane changes by the factor $e^{-\gamma s}$ in A and $e^{\gamma s}$ in B. The expansion in B depends on the correlation between the particle and its returning wave, since each member receives its {\em own} wave back. If the incident wave were held fixed while the initial particle state is varied, the incident force would have zero derivative with respect to $p$, and the area would contract. Such a force, common to all members of the ensemble, could return one of them to its initial energy, but it could not undo the contraction. Even if the total energy is selected along with $(q,p)$, the two ensembles have identical reduced distributions just after reversal, and the kernel~\eqref{eq:count-kernel} of a given counting measure cannot satisfy Eq.~\eqref{eq:closure} for both preparations. A record of the past in the unmonitored variables thus does not by itself destroy autonomy. It does so only when it acts back on the selected variables.

\label{sec:thermal-string}
\textit{Thermal input.} Suppose instead that the incident wave is sampled at temperature $T$. For the ideal classical string of infinite bandwidth, the incident force is then Gaussian white noise with covariance $2m\gamma T\delta(t-s)$. For general $G$ it acquires a factor $G'(q)$, which gives a noise amplitude $\sqrt{2m\gamma(q)T}$ up to a sign; It\^o and Stratonovich conventions agree, since the noise acts on the momentum and its amplitude depends only on position. For linear coupling, the forward operator of the particle after averaging over the input is $\mathcal L_T P=-\partial_q[(p/m)P]+\partial_p[(V'+\gamma p)P]+m\gamma T\partial_p^2P$, for which $\mathcal L_T e^{-h/T}=0$ and $\mathcal L_T1=\gamma$. Thus the same Fokker--Planck equation transports both $\Omega^{\rm bath}\propto e^{-h/T}$ and $\Omega^{\rm agent}_t=e^{\gamma t}$. The first is the dependence of the thermal CPV on $(q,p)$, with the energy-shell calculation understood in the large-bath limit of a long string with a high-frequency cutoff; the bath gains entropy $\dd Q_{\rm bath}/T$. The second follows if we start with unit area density in the particle plane. For every prescribed input the map of that plane has Jacobian $e^{-\gamma t}$, and the transported density is $e^{\gamma t}$ for each input separately and also after averaging over the inputs. This measure cannot be normalized, but different inputs displace the contracting elements differently and can maintain a stationary probability distribution. In the first calculation we count all compatible states of the bath, whereas in the second we follow the surface reached for a specified input, treating the string as an agent. Neither the Hamiltonian~\eqref{eq:lamb} nor the reduced generator $\mathcal L_T$ says which CPV to use. We also have to say which microstates we count.

\label{sec:cold-damping}
\textit{A bath and an agent.} Both contributions are realized at once if we attach a second, thermal string by $u_b(0,t)=q$ and keep the first free of incoming waves, which is a Hamiltonian realization of cold damping. More generally, let the agent exert a force $f(q,p)$ without noise, as in the velocity feedback for which entropy pumping was introduced~\cite{KimQian2004,KimQian2007}. We count the thermal string on its energy shell and the agent by its prescribed input. With the mechanical momentum $p=m\dot q$, for which $\dd q\,\dd p$ is the Liouville measure of the particle, the motion is $\dot p=-V'(q)-\gamma_bp+\xi_b+f(q,p)$, where $\langle\xi_b(t)\xi_b(s)\rangle=2m\gamma_bT\,\delta(t-s)$. For a density $\rho(q,p,t)$ the Gibbs entropy obeys a balance with one entry for each part, the particle, the bath and the agent:
\begin{equation}
 \dot S^G+\frac{\dot Q_{\rm bath}}T+\langle\dot a_t\rangle=\sigma_b\ge0 .
 \label{eq:kq-three}
\end{equation}
Here $\langle\dot a_t\rangle=\langle\gamma_f\rangle$, with $\gamma_f=-\partial_pf$, is positive for damping, $\dot Q_{\rm bath}=\gamma_b(\langle p^2\rangle/m-T)$ is the heat that the bath receives, and $\sigma_b=\langle(\gamma_bp+m\gamma_bT\partial_p\log\rho)^2\rangle/(m\gamma_bT)$ is the entropy production associated with the bath. Our $\Delta a$ is minus the entropy pumping variable of Ref.~\cite{MunakataRosinberg2012}. The entropy production $\dot S^G+\dot Q_{\rm bath}/T=\sigma_b-\langle\gamma_f\rangle$ of Ref.~\cite{KimQian2004} can be negative; Kim and Qian split it into a nonnegative part and the entropy pumping, which here is the entry of the agent.

The MDE contains the same three entries. For linear friction, $f=-\gamma p$, the pumped entropy is $\gamma t$ on every trajectory. With the energy $E$ of particle and thermal string selected along with $(q,p)$, the CPV is $\Omega_{E_{\rm bath}}(E-h)\,e^{\gamma t}$, the instantaneous CPV times $e^{\sigma_\Omega}$ with $\sigma_\Omega=\gamma t$ (Sec.~\ref{sec:thermo}). The motion of $(q,p,E)$ transports this CPV, and relative to it the MDE never decreases (Appendix~\ref{app:record}), whereas without the entry of the agent it could. Besides the three entries the MDE contains the entropy of $E$ at given $(q,p)$, which also grows, but at a rate that vanishes at long times, as $1/2t$ if $E$ spreads diffusively, like $\zeta$ in Appendix~\ref{app:division}.

In the steady state entropy passes from the bath through the particle to the agent. The particle relaxes to the Gibbs state at the lower temperature $T_*=T\gamma_b/(\gamma_b+\gamma)$. There $S^G$ is constant, the pumped entropy grows at the rate $\gamma$, and the entropy of the bath, which supplies as heat the energy that the agent removes, changes at the rate $-\gamma_b\gamma/(\gamma_b+\gamma)$. The sum of these rates is the entropy production $\sigma_b=\gamma^2/(\gamma_b+\gamma)$, at which the MDE grows at long times; for $\gamma_b=\gamma$, for example, the three rates are $\gamma$, $-\gamma/2$ and $\gamma/2$. We assign the agent no temperature. By the convention of Sec.~\ref{sec:heat} the energy it takes is work, although the bath supplies it as heat, a dual role discussed in Ref.~\cite{KimQian2007}. The entropy it takes is recorded separately, by $a_t$. For position-dependent damping, the same final particle state can be reached along paths with different $a_t$, and to follow the pumped entropy along an individual noisy path we must then select $a$ as well as the energy $E$. Appendix~\ref{app:record} gives the exceptional forces for which the endpoints and the elapsed time suffice.

\subsection{A particle coupled to two reservoirs}\label{sec:two-reservoirs}
We now replace the agent by a second reservoir at a different temperature. For $H_X=p^2/2m+V(q)$ and two Langevin reservoirs, $\dot q=p/m$ and
\begin{equation}
 \dd p=-V'\dd t-(\gamma_1+\gamma_2)\,p\,\dd t
 +\sum_{i=1}^2\sqrt{2m\gamma_iT_i}\,\dd W_i.
 \label{eq:two-langevin}
\end{equation}
At frozen temperatures, the path statistics of $(q,p)$ are those of a single reservoir with friction $\gamma_1+\gamma_2$ at $T_*=(\gamma_1T_1+\gamma_2T_2)/(\gamma_1+\gamma_2)$, and the stationary distribution is the equilibrium one at $T_*$. A single reservoir at $T_*$ produces no entropy in the stationary state, whereas two reservoirs with $T_1>T_2$ carry the heat current and the entropy production
\begin{equation}
 J_Q=\frac{\gamma_1\gamma_2}{\gamma_1+\gamma_2}(T_1-T_2),\qquad
 \sigma=(\beta_2-\beta_1)J_Q>0.
 \label{eq:two-current}
\end{equation}
In particular, for $\gamma_1=\gamma_2=\gamma/2$ and $T_{1,2}=T_*\pm\delta$, with $0\le\delta<T_*$, neither the drift nor the noise covariance in Eq.~\eqref{eq:two-langevin} depends on $\delta$. For a given initial particle distribution the probability law of the whole particle trajectory is therefore the same for all $\delta$. Yet $J_Q=\gamma\delta/2$ and $\sigma=\gamma\delta^2/(T_*^2-\delta^2)$. Even an arbitrarily long observation of the particle therefore cannot distinguish the equilibrium case $\delta=0$ from a steady state with a nonzero heat current~\cite{Esposito2012}.

What the motion leaves undetermined is the division of energy between the reservoirs. If, besides the state $X$ of the particle, only the total energy $E_{\rm tot}$ is selected, the CPV at weak coupling is $\int\dd E_1\,\omega_1(E_1)\,\omega_2(E_{\rm tot}-H_X-E_1)$, with the densities of states $\omega_i$ of the reservoirs. It is dominated by the division of energy at which the two reservoirs have the same temperature, and the MDE relative to it is largest when the two temperatures have become equal, not in the steady state. For finite reservoirs the division changes as heat flows: the hot reservoir cools at the mean rate $J_Q/C_1$ and the cold one warms at $J_Q/C_2$, where $C_i$ are their heat capacities. We therefore select $r=(q,p,E_1)$ at fixed $E_{\rm tot}$, with $E_2=E_{\rm tot}-H_X-E_1$. We treat the reservoirs as large but finite, with their temperatures frozen at their current values over the times of interest. Letting $T_i$ follow $E_i$ in Eq.~\eqref{eq:two-langevin} would make the noise multiplicative, and keeping $\omega_1\omega_2$ stationary would then require further drift terms. Equation~\eqref{eq:bare-exact} below avoids this approximation. Energy conservation gives
\begin{equation}
 \dd E_1=\gamma_1\Big(\frac{p^2}m-T_1\Big)\dd t-\frac pm\sqrt{2m\gamma_1T_1}\,\dd W_1.
 \label{eq:two-E1}
\end{equation}
The CPV is now $\omega_1(E_1)\,\omega_2(E_{\rm tot}-H_X-E_1)$, with $\dd\log\omega_i/\dd E_i=\beta_i$. If the distribution of $E_1$ is narrow and the particle has relaxed to its stationary state at each given $E_1$, the mean reservoir energies change at the rates $\mp J_Q$, and
\begin{equation}
 \frac{\dd}{\dd t}\langle\log\Omega\rangle\simeq\beta_1\dot{\bar E}_1+\beta_2\dot{\bar E}_2\simeq\sigma.
 \label{eq:two-count-rate}
\end{equation}
The MDE of $(q,p,E_1)$ also includes the Gibbs entropy of their joint distribution, which can grow as the distribution of $E_1$ broadens. Where this contribution is negligible, as at long times for the variable $\zeta$ below, the MDE grows at the rate $\sigma$ to leading order. The MDE of $(q,p)$ relative to equilibrium at $T_*$, by contrast, stays constant. Selecting $E_1$ thus reveals the heat transfer concealed by the particle marginal~\cite{KawaguchiNakayama2013,ChunNoh2015,MurashitaEsposito2016}.

Any other coordinate that determines the division of energy can be selected instead. The choice $\zeta=E_1/D_1-E_2/D_2$, with $D_i=m\gamma_iT_i$, has noise uncorrelated with that of $p$, and in the frozen-temperature, large-reservoir approximation it gives (Appendix~\ref{app:division})
\begin{equation}
 \Omega_{X\zeta}\propto e^{-H_X/T_*+\alpha\zeta},\quad
 \alpha=(\beta_1-\beta_2)\frac{D_1D_2}{D_1+D_2}.
 \label{eq:two-count-main}
\end{equation}
The joint diffusion of $(q,p,\zeta)$ leaves this CPV exactly invariant, and the MDE with the division of energy selected therefore obeys an exact H theorem. At long times it grows at the rate $\sigma$ through the noise of $\zeta$.

The rate~\eqref{eq:two-count-rate} rests on weak coupling, a narrow distribution of $E_1$ and large reservoirs. An exact form follows if we select the bare energies $E_i=H_{B_i}$ of the reservoirs together with the complete microstate $X$ of the system. The compatible microstates are then those of the reservoirs on their energy shells. At any coupling the CPV is therefore $\prod_i\omega_i(E_i)$, and $S^{XE}_{\md}=S^G_X+H(E|X)+\sum_i\langle\log\omega_i(E_i)\rangle$, where $H(E|X)$ is the conditional entropy of the reservoir energies. If the reservoirs start canonical at temperatures $T_i$ and uncorrelated with the system, then $I_{\rm hid}(0)=0$, and, exactly, for finite reservoirs and at any coupling,
\begin{align}
 \Delta S^{XE}_{\md}={}&\Delta S^G_X+\sum_i\beta_i\Delta\langle E_i\rangle\nonumber\\
 &-\big\langle\KL\big(P_t(E|X)\big\|\textstyle\prod_ip^{\rm can}_i\big)\big\rangle_X\ge0,
 \label{eq:bare-exact}
\end{align}
where the inequality is Eq.~\eqref{eq:hidden-production}. The first two terms are the entropy production $\Sigma$ of Ref.~\cite{EspositoLindenbergVdB2010}, and the subtracted term is the part of $\Sigma$ that is visible in the reservoir energies. The MDE thus grows by the remaining part of $\Sigma$.

The agent of Sec.~\ref{sec:cold-damping} differs from a second reservoir. With linear friction, its equation of motion is Eq.~\eqref{eq:two-langevin} with the second reservoir at zero temperature, and the path statistics of the particle, which are those of a single reservoir at $T_*$ with friction $\gamma_b+\gamma$, determine $\gamma_b+\gamma$ and $\gamma_bT$ but not $\gamma$. The marginal therefore conceals the agent, as it conceals a second reservoir, but the two enter the entropy balance differently. A second reservoir at $T_2$ enters through $\beta_2J_Q$, and its CPV degenerates as $T_2\to0$, whereas the agent enters through its pumped entropy, which grows at the finite rate $\gamma$, and the CPV counted by input stays finite. Determining $\gamma$ requires information about the agent: either its force law, as here, or the reverse process, in which the feedback is reversed as well~\cite{KimQian2004,MunakataRosinberg2012}.

\subsection{Synchronization without a Hamiltonian}
\label{sec:kuramoto}
In our last example no microscopic Hamiltonian is given from which to calculate the CPV. We know only the dynamics of the phases of $N$ oscillators with natural frequencies $\omega_i$, coupled as in the Kuramoto model~\cite{Acebron2005},
\begin{equation}
 \dot\theta_i=\omega_i+\frac KN\sum_{j=1}^N\sin(\theta_j-\theta_i),\quad Re^{i\psi}=\frac1N\sum_{j=1}^Ne^{i\theta_j}.
 \label{eq:kuramoto}
\end{equation}
The phases are even under time reversal, and the flow does not conserve the volume of the torus: $\nabla\!\cdot v=K(1-NR^2)$. Above a threshold $K_c$ the phases synchronize and the flow contracts. Witthaut and Timme~\cite{WitthautTimme2014} constructed a Hamiltonian system with twice as many variables whose dynamics on a family of invariant tori is exactly Eq.~\eqref{eq:kuramoto}. There the directions transverse to the tori expand as the phases contract. The construction below needs no such embedding.

Once the oscillators synchronize, no smooth invariant CPV exists. A smooth positive static CPV $\Omega$ on the torus would obey Eq.~\eqref{eq:div}, that is, $\dd\log\Omega/\dd t=K(NR^2-1)$ along every trajectory. Since $\log\Omega$ is bounded, the time average along every orbit would then be $\overline{NR^2}=1$. For $N=2$, $NR^2=1+\cos\phi$, where the phase difference $\phi$ obeys the Adler equation, and this condition holds only for the running solution, whose divergence averages to zero over a period. A locked pair has $\cos\phi_*>0$ and violates it, and a synchronized state with order parameter $R_*$ violates it by $NR_*^2-1$. We therefore calculate the CPV at time $t$ by transport. Starting from the uniform measure, $\Omega_0=1$, at preparation, Eq.~\eqref{eq:cc-pump} gives
\begin{equation}
 \Omega_t(\bm\theta_t)=e^{a_t},\qquad a_t=K\int_0^t\dd t'\,\big(NR_{t'}^2-1\big).
 \label{eq:kuramoto-count}
\end{equation}
Relative to $\Omega_t$ the fine-grained MDE of every ensemble is conserved, while the Gibbs entropy of the phases decreases by $\langle a_t\rangle$. With the uncoupled rotation, which preserves the uniform volume, as the reference motion, $a_t$ is the entropy pumped out by the coupling, as defined in Sec.~\ref{sec:pumped}.

\begin{figure}[!tbp]
\includegraphics[width=\columnwidth]{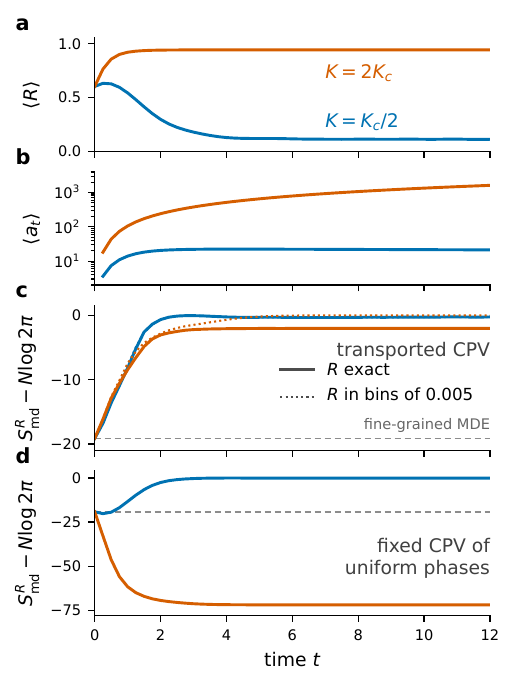}
\caption{Kuramoto oscillators~\eqref{eq:kuramoto}, $N=50$, prepared uniformly on the shell $0.59\le R<0.63$, below ($K=K_c/2$, blue) and above ($K=2K_c$, orange) the synchronization threshold. (a) Mean order parameter. (b) Mean contraction $\langle a_t\rangle$, by which the Gibbs entropy of the phases decreases. (c) MDE of $R$, measured from its maximum $N\log2\pi$, relative to the transported CPV~\eqref{eq:kuramoto-R-count}, for unbinned $R$ (solid) and for $R$ recorded in bins of $0.005$ (dotted). (d) The same in bins of $0.005$, relative to the measure of uniform phases held fixed, Eq.~\eqref{eq:bessel}. Dashed lines: the initial value, which relative to the transported CPV is also the conserved fine-grained MDE. Averages over $1.2\times10^5$ weighted trajectories (Appendix~\ref{app:phase}); time in units of the inverse width of the frequency distribution.}
\label{fig:kuramoto}
\end{figure}

We now select the order parameter $R$ alone, with the induced CPV
\begin{equation}
 \Omega_t(R)=\int\dd^N\theta\,\Omega_t(\bm\theta)\,\delta[R-R(\bm\theta)],
 \label{eq:kuramoto-R-count}
\end{equation}
which is $(2\pi)^N$ times the distribution of $R$ at time $t$ for phases that were uniform at $t=0$, when it is the CPV~\eqref{eq:bessel}. We prepare the phases uniformly on the shell of states with $0.59\le R<0.63$, a fraction $f_A$ of the torus. The MDE of $R$ is $S^R_{\md}=N\log2\pi-\KL\big(P_t\big\|\Omega_t/(2\pi)^N\big)$, with maximum $N\log2\pi$. The preparation is conditionally equilibrated, and by Eq.~\eqref{eq:hidden-production} the MDE of $R$ never falls below its initial value, $N\log2\pi+\log f_A$, which is also the conserved fine-grained MDE. Figure~\ref{fig:kuramoto} shows results for $N=50$, with natural frequencies at the quantiles of a Gaussian of unit variance, for which the mean-field threshold is $K_c=2/[\pi g(0)]=1.60$, where $g$ is the frequency distribution~\cite{Acebron2005}. We take $K=K_c/2$ and $2K_c$, with $\log f_A=-19.1$ in both cases (Appendix~\ref{app:phase}).

Above threshold $\langle R\rangle$ reaches $R_*=0.94$ by $t\approx3$. Thereafter $\langle a_t\rangle$ increases at the rate $K(NR_*^2-1)=138$, and the Gibbs entropy of the phases decreases without bound. The MDE of $R$, measured relative to its maximum, nevertheless increases monotonically from $-19.1$ to $-2.0$ by $t\approx5$ and then levels off. The remaining deficit of $2.0$ is information about the initial phases. At late times $R_t-R_*\propto e^{-\lambda t}$, with the same decay rate for all trajectories but an amplitude that depends on the initial phases. Given $R_t$ to sufficient accuracy, we can still recover this amplitude, but with a fixed resolution this becomes impossible once $R_t-R_*$ is too small to resolve. For bins of width $0.005$ the MDE comes within $0.01$ of its maximum by $t\approx7$.

Below threshold $\langle R\rangle$ decays to about $0.11$, and the prepared phases contract by $\langle a_t\rangle\approx22$ while it decays. The MDE of $R$ rises to $-0.05$ by $t=3$, falls back by about $0.3$ by $t\approx7$, and recovers slowly, to $-0.19$ at $t=15$. This decrease is information that returns from the phase differences to $R$ (Sec.~\ref{sec:closure}): the prepared phases, once dephased, stay at $N\langle R^2\rangle\approx0.8$, whereas initially uniform phases, which define the transported CPV, develop correlations that raise $N\langle R^2\rangle$ to $2.2$ before it relaxes.

Transporting the measure is essential [Fig.~\ref{fig:kuramoto}(d)]. Relative to the fixed measure of initially uniform phases we would have found above threshold a decrease to $-71.9$ for bins of width $0.005$, and an unbounded decrease for exact $R$, since only a very small fraction of the initial volume corresponds to synchronized states. Below threshold the MDE would first fall below its initial value, by $1.05$ at $t=0.25$, which Eq.~\eqref{eq:hidden-production} excludes for the transported CPV. To interpret the contraction $a_t$ as entropy transferred to a physical environment would require further information about the origin of Eq.~\eqref{eq:kuramoto}.

\section{Quantum CPV and maximal work}
\label{sec:quantum}
In quantum mechanics the choice of a subsystem $X$ leaves open which of its observables we measure. Two preparations of a qubit, for example, may give identical probabilities for its two energy levels and yet allow quite different amounts of work to be extracted. The measure must therefore be defined before any measurement is chosen. We now show that the quantum CPV is a positive operator on the Hilbert space of $X$, and that the deficit of the corresponding MDE bounds the work that control of $X$ alone can guarantee.

Let $\Pi_E$ project onto an energy window of the Hamiltonian of $XY$. The analogue of integrating out $Y$ in Eq.~\eqref{eq:energy-count} is a partial trace. With $\rho_X$ the state of $X$ on the window and $D$ Umegaki's relative entropy~\cite{Umegaki1962}, the CPV and the counterpart of the shell MDE~\eqref{eq:shell} are
\begin{align}
 \hat\Omega_X&=\operatorname{Tr}_Y\Pi_E,\nonumber\\
 -D(\rho_X\|\hat\Omega_X)&=S(\rho_X)+\operatorname{Tr}(\rho_X\log\hat\Omega_X).
 \label{eq:quantum-mde}
\end{align}
The MDE is maximal at the reduced microcanonical state $\hat\Omega_X/\operatorname{Tr}\hat\Omega_X$ of canonical typicality~\cite{PopescuShortWinter2006,GoldsteinLebowitzTumulkaZanghi2006}. For the canonical counterpart $\operatorname{Tr}_Ye^{-\beta H}$ of the CPV, the unnormalized mean-force Gibbs state~\cite{TalknerHanggi2020}, the same expression gives the nonequilibrium free energy of strong-coupling thermodynamics~\cite{StrasbergEsposito2020}. The logarithm $\log\hat\Omega_X$, the Boltzmann entropy of the unmonitored variables, is an observable on its support, which need not commute with observables of the subsystem. This differs from assigning a Boltzmann entropy to each member of a fixed decomposition into orthogonal macro-spaces~\cite{GoldsteinLebowitzTumulkaZanghi2019}.

As in the classical case, we transport the CPV by the same quantum channel as the state of $X$, $\rho_t=\Lambda_{t,s}\rho_s$ and $\hat\Omega_t=\Lambda_{t,s}\hat\Omega_s$. A unitary channel conserves the MDE $-D(\rho_t\|\hat\Omega_t)$ of every state, as in Eq.~\eqref{eq:cc-DS}, and no channel can decrease it~\cite{Lindblad1975}, which is the quantum form of Eq.~\eqref{eq:channel-second}. If $X$ and $Y$ together evolve unitarily under $H_{XY}$, the window $\Pi_E$ and with it $\hat\Omega_X$ do not change. Let the initial state satisfy $D(\rho_{XY}\|\Pi_E)=D(\rho_X\|\hat\Omega_X)$, the quantum counterpart of conditional equilibrium. The evolution conserves the left side, and the partial trace is itself a channel. The MDE of $X$ therefore never falls below its initial value. The microcanonical state satisfies the initial equality at any coupling, but for a given $\rho_X$ a joint state that satisfies it need not exist (Sec.~\ref{sec:guaranteed-work}). In place of the counting of copies in Sec.~\ref{sec:lift}, Eq.~\eqref{eq:quantum-mde} is an upper bound on the logarithm per copy of the number of realizations compatible with $\rho_X$. Equality holds for the reduced microcanonical state, and also when the selected observables form an algebra, which is the case if we select $X$ and the bath energy, but in general not if we select $X$ and the total energy.

\subsection{Relation to observational entropy}
\label{sec:oe}
Classically the MDE coincides with observational entropy (OE) for the same choice of cells. For quantum systems the two differ, because OE refers to a chosen measurement and the quantum CPV does not. OE, which goes back to von Neumann's macroscopic entropy~\cite{vonNeumann1929}, is defined in terms of the probabilities $p_x$ and volumes $V_x$ associated with the outcomes of a coarse-grained measurement~\cite{Safranek2019,Safranek2020,Safranek2021}. Generalized OE, which includes noncommuting priors, maximum-entropy constraints and second laws and contains standard stochastic thermodynamics at weak coupling, replaces the uniform volumes by a prior state $\tau$, which encodes physical constraints, and admits any measurement $M=\{M_x\}$~\cite{Schindler2025}:
\begin{align}
 S_{\rm OE}&=-\sum_xp_x\log\frac{p_x}{V_x},\nonumber\\
 S_M^\tau(\rho)&=S(\tau)-D_M(\rho\|\tau),\quad V_x=e^{S(\tau)}\operatorname{Tr}(M_x\tau),
 \label{eq:generalized-oe}
\end{align}
where $D_M$ is the relative entropy between the outcome distributions of $\rho$ and $\tau$, and $S_M^\tau$ has the form of $S_{\rm OE}$ with the volumes given. Reference~\cite{Bai2024} proposes a variant with $-\operatorname{Tr}(\rho\log\tau)$ in place of $S(\tau)$. Classically, with the prior $\tau=\mu/Z$ and entropy and trace taken relative to the counting measure $\mu$, $V_x$ is the phase-space volume of the observed cell, and $S_M^\tau$ is the MDE~\eqref{eq:geometric}. With the entropy taken relative to coordinate volume instead, the nonuniform prior shifts it by $S(\tau)-\log Z$. The two approaches differ in how the counting measure is chosen, which for the MDE comes from the microscopic model, before any measurement or probability is introduced. They can also treat the interaction energy differently. The Hamiltonian CPV at fixed total energy includes it, and the matching of Sec.~\ref{sec:energy} assigns it relative to the reference bath, whereas coarse-graining the system state and the bare bath energy~\cite{StrasbergWinter2021} assigns it to neither side.

In the quantum case, an OE of $X$ with the volumes $V_x=\operatorname{Tr}(M_x\hat\Omega_X)$ differs from $S_M^{\tau_X}$, with $\tau_X=\hat\Omega_X/\operatorname{Tr}\hat\Omega_X$, only by a constant. It exceeds the MDE~\eqref{eq:quantum-mde} by
\begin{equation}
 D(\rho_X\|\tau_X)-D_M(\rho_X\|\tau_X)\ge0,
 \label{eq:oe-mde-gap}
\end{equation}
the part of the distinguishability from the normalized CPV that the measurement misses. The measured relative entropy is smaller than Umegaki's unless the arguments commute~\cite{BertaFawziTomamichel2017}. For full-rank $\rho_X$, equality for some measurement therefore requires $[\rho_X,\hat\Omega_X]=0$. For rank-one projectors onto an eigenbasis of $\hat\Omega_X$, the OE is the MDE of the state $\Delta\rho_X$ dephased in that basis, and its excess is the relative entropy of coherence, $C_{\rm coh}(\rho_X)=S(\Delta\rho_X)-S(\rho_X)$~\cite{Baumgratz2014}. Generalized OE reaches the Umegaki form only through collective measurements on many copies~\cite{HiaiPetz1991,Schindler2025}.

\subsection{Work extractable by controlling the selected subsystem}
\label{sec:guaranteed-work}
Consider a system $XY$ with Hamiltonian $H_{XY}$ in contact with a large heat bath at temperature $T$, with no weak-coupling assumption between $X$ and $Y$. The canonical counterpart of the normalized CPV is $\tau_X=\operatorname{Tr}_Y\tau_{XY}$, with $\tau_{XY}=e^{-\beta H_{XY}}/Z_0$. Suppose that we know $H_{XY}$ and the initial state $\rho_X$ of $X$, but have no further information about $Y$, and that we can add to the Hamiltonian an arbitrary term $V_X$ acting on $X$ alone, restoring $H_{XY}$ at the end of the protocol. The maximum work that can be extracted on average whatever the initial joint state compatible with $\rho_X$ is
\begin{align}
 W_{\rm guar}(\rho_X)&=T\min_{\operatorname{Tr}_Y\sigma_{XY}=\rho_X}D(\sigma_{XY}\|\tau_{XY})\nonumber\\
 &\ge T\,D(\rho_X\|\tau_X).
 \label{eq:quantum-max-work}
\end{align}
To show this, consider a sudden change $H_{XY}\to H_{XY}-V_X$, equilibration with the bath and an isothermal quasistatic return. For every compatible joint state this extracts $\operatorname{Tr}(\rho_XV_X)-T\log[Z(V_X)/Z_0]$, with $Z(V_X)=\operatorname{Tr}e^{-\beta(H_{XY}-V_X)}$. By the Gibbs variational principle the supremum of this work over $V_X$ is the minimum in Eq.~\eqref{eq:quantum-max-work}, and the second law, applied to the compatible state that attains the minimum, shows that no protocol can guarantee more. The inequality is the data-processing inequality for the partial trace. Thus, at any coupling, the guaranteed mean work is at least $T$ times the deficit of the MDE below its equilibrium value. Work extraction at strong coupling by quenches and isothermal processes is studied in Ref.~\cite{PerarnauLlobet2018}.

Classically the bound is attained at any coupling. The distribution $p_X(x)\,\tau(y|x)$, with the unmonitored variables in conditional equilibrium, is compatible with $p_X$, and the chain rule gives $D(p_X\tau_{Y|X}\|\tau_{XY})=D(p_X\|\tau_X)$. This is the conditional equilibrium of MDE~I and II, assumed in Eq.~\eqref{eq:min-work}. Quantum mechanically, equality requires a compatible joint state that saturates the data-processing inequality, that is, one that the Petz map of $\tau_{XY}$ recovers from $\rho_X$~\cite{Petz1986,Petz1988}. At weak coupling $\rho_X\otimes\tau_Y$ does so, and $W_{\rm guar}=T\,D(\rho_X\|\tau_X)$ with $\tau_X=e^{-\beta H_X}/Z$. At strong coupling such a state need not exist, even if $[\rho_X,\tau_X]=0$. For two spins with $H_{XY}=J\sigma_z^X\sigma_z^Y$ and $\rho_X=|{+}\rangle\langle{+}|$, for example, $\tau_X=1_X/2$ for every $J$, and the deficit of the MDE is $\log2$. Every compatible joint state has the form $|{+}\rangle\langle{+}|\otimes\sigma_Y$, the minimum is attained at $\sigma_Y=1_Y/2$, and $W_{\rm guar}=T\log[2\cosh(\beta J)]$, which a strong field along $x$ approaches. The equilibrium state $\tau_X$ does not reveal $J$, but the equilibrium response of $X$ to a local field does.

At weak coupling, where the bound is attained, the OE for a measurement $M$ would give only $T\,D_M(\rho_X\|\tau_X)$ for the available work. With a nondegenerate $H_X$, for example, measurement in the energy basis gives the work available from the state obtained by dephasing between distinct energies, which is less by $T\,C_{\rm coh}$. Such dephasing is relevant when no phase reference is available, as for thermal operations~\cite{LostaglioJenningsRudolph2015}. The work bounds used here are familiar~\cite{EspositoVdB2011,KammerlanderAnders2016,LostaglioJenningsRudolph2015}. What interests us is that they distinguish experimentally between entropies that coincide in the corresponding classical description. A change of the off-diagonal elements of the density matrix in an eigenbasis of the CPV does not change the outcome probabilities in that basis. The resulting state can have maximal OE for this measurement and still yield work under coherent control. In all this we assume that the initial state $\rho_X$ is known. If instead our knowledge of an unknown source comes from a specified coarse-grained measurement, the OE can itself quantify the extractable work~\cite{SafranekRosaBinder2023}.

\subsection{Work extraction from a coherently prepared qubit}
\label{sec:qubit}
We now calculate the work for two preparations with identical energy statistics, of a qubit with Hamiltonian $H_X=\omega|1\rangle\langle1|$ weakly coupled to a large bath at temperature $T$, with $\hbar=k_{\rm B}=1$. We prepare the qubit either in the pure state $|{+}\rangle=(|0\rangle+|1\rangle)/\sqrt2$ or in the equal incoherent mixture $\rho_{\rm d}=1_X/2=\Delta|{+}\rangle\langle{+}|$, where $\Delta$ removes the off-diagonal elements in the energy basis. An external field, phase-locked to $|{+}\rangle$, can rotate the qubit and change its level spacing. Let $W$ be the mean work extracted by this drive and $Q$ the mean heat received by the bath, both opposite in sign to the work and heat of Sec.~\ref{sec:heat}. The bath starts canonical and uncorrelated with the qubit, and the gap ends as it started. At weak coupling therefore $W+Q=\operatorname{Tr}[(\rho_0-\rho_1)H_X]$. With the bare energy $E_Y$ of the bath selected, the CPV is $\nu_Y(E_Y)1_X$, where $\nu_Y$ is the density of states of the bath. For a large bath the MDE of the qubit at a fixed thermal reference is then $S^X_{\md}(\rho)=\log\nu_Y(E)-\beta F(\rho)$, with the nonequilibrium free energy $F(\rho)=\operatorname{Tr}(\rho H_X)-TS(\rho)$ (Appendix~\ref{app:qubit-details}), and the first law gives
\begin{equation}
 \beta W=\Delta S^X_{\md}-\Sigma,\qquad\Sigma=\Delta S(\rho)+\beta Q\ge0,
 \label{eq:qubit-balance}
\end{equation}
where $\Sigma$ is the entropy production of qubit and bath, nonnegative for a canonical bath of any size~\cite{EspositoLindenbergVdB2010}. The work is thus $T$ times the growth of the MDE of the qubit, minus $T$ times the entropy produced, and $W\le F(\rho_0)-F(\rho_1)$. It is largest for a protocol that ends in the Gibbs state $\rho_{\rm eq}=e^{-\beta H_X}/Z$, $Z=1+e^{-\beta\omega}$,
\begin{align}
 W_{\max}&=T\,D(\rho_0\|\rho_{\rm eq})\nonumber\\
 &=T\,D(\Delta\rho_0\|\rho_{\rm eq})+T\,C_{\rm coh}(\rho_0),
 \label{eq:qubit-work}
\end{align}
the common value of the two sides of Eq.~\eqref{eq:quantum-max-work}. Because $\rho_{\rm eq}$ is diagonal in the energy basis, $D(\rho_0\|\rho_{\rm eq})$ splits into the relative entropy of the dephased state, whose work the OE in the energy basis gives, and the relative entropy of coherence, the gap~\eqref{eq:oe-mde-gap} for that measurement. For the two preparations
\begin{align}
 W_{\max}(|{+}\rangle)&=\frac\omega2+T\log(1+e^{-\beta\omega}),\nonumber\\
 W_{\max}(\rho_{\rm d})&=W_{\max}(|{+}\rangle)-T\log2.
 \label{eq:qubit-wmax}
\end{align}
At $\beta\omega=0.2$, $1$ and $3$ the first is $0.698\,T$, $0.813\,T$ and $1.549\,T$, and the second $0.005\,T$, $0.120\,T$ and $0.855\,T$. The best measurement on a single copy, which can be taken to be projective~\cite{BertaFawziTomamichel2017}, gives intermediate values for $T$ times the OE deficit of $|{+}\rangle$, $0.694\,T$, $0.732\,T$ and $1.140\,T$, which are not the maximum work for either choice of control. They approach the MDE results as $\beta\omega\to0$ and the thermal reference becomes proportional to the identity.

For $|{+}\rangle$ the work is extracted in three steps. We write $\rho=(1_X+\bm r\cdot\bm\sigma)/2$ with $\sigma_z|0\rangle=|0\rangle$, so that $\operatorname{Tr}(\rho H_X)=\omega(1-r_z)/2$ and $|{+}\rangle$ has $\bm r=(1,0,0)$. First, a resonant $\pi/2$ pulse, phase-locked to the coherence and short compared with the relaxation time of the bath, acts as $U_{\rm p}=e^{i\pi\sigma_y/4}$ in the frame that rotates with $H_X$ and turns $|{+}\rangle$ into the ground state $|0\rangle$, with $r_z'=1$. No heat flows and the qubit remains pure. Hence $\Sigma=0$, and the drive receives the energy that the qubit loses, $W_{\rm p}=(\omega/2)(r_z'-r_z)=\omega/2$. Second, the empty excited level is raised suddenly to $\omega'$ at zero work cost. Third, the gap is lowered quasistatically back to $\omega$ in contact with the bath. The qubit then passes through the Gibbs states of the instantaneous gap $x$, with excited population $1/(1+e^{\beta x})$, and the drive receives
\begin{equation}
 W_{\rm iso}=\int_\omega^{\omega'}\frac{\dd x}{1+e^{\beta x}}
 =T\log\frac{1+e^{-\beta\omega}}{1+e^{-\beta\omega'}}.
 \label{eq:qubit-isotherm}
\end{equation}
As $\omega'\to\infty$, $W_{\rm p}+W_{\rm iso}$ reaches $W_{\max}(|{+}\rangle)$; at $\beta\omega=1$ the two steps give $0.500\,T$ and $0.313\,T$. At finite $\omega'$ the relaxation from $|0\rangle$ to the Gibbs state at $\omega'$ produces the entropy $\Sigma=\log(1+e^{-\beta\omega'})$, and by Eq.~\eqref{eq:qubit-balance} the protocol falls short of $W_{\max}$ by $T\Sigma$.

From $\rho_{\rm d}$ no pulse produces a pure state. An optimal protocol lowers $\omega$ suddenly to $0$, which gives the drive $\omega/2$ and leaves the Gibbs state of zero gap, and then raises it quasistatically back to $\omega$, which costs $T[\log2-\log(1+e^{-\beta\omega})]$. The drive thus gains $W_{\max}(\rho_{\rm d})$. In both protocols the first step delivers $\omega/2$ and leaves the qubit with zero energy, pure after the pulse and with entropy $\log2$ after the sudden step. The isotherms that follow therefore differ by $T\log2=T\,C_{\rm coh}(|{+}\rangle)$, the work value of the coherence for these controls. Protocols of this kind give $T\,C_{\rm coh}(\rho)$ as the optimal work that can be drawn when an unread measurement of the energy removes the coherence~\cite{KammerlanderAnders2016}. If the axis of the pulse is off by an angle $\phi$ from the phase of the coherence, it ends at $r_z'=\cos\phi$ and delivers $(\omega/2)\cos\phi$, which averages to zero over an unknown phase. Without a phase reference, the two preparations therefore yield the same maximal work in the single-copy setting considered here~\cite{LostaglioJenningsRudolph2015}.

Appendix~\ref{app:qubit-details} gives the entropy balance with the bath energy selected, and shows that the phase can be lost from the reduced state of the qubit and yet be recoverable from the bath energy.

\section{Conclusion}
\label{sec:discussion}
We have constructed a thermodynamics for finite systems with arbitrary dynamics, whose entropy, the MDE, is the Gibbs entropy of the selected variables with the CPV as its measure. Three arguments lead to this entropy: the counting of the microstates of many copies (Sec.~\ref{sec:lift}), the maximum work that a finite system can deliver in contact with a heat bath (Sec.~\ref{sec:work}), and its conservation under invertible motion (Sec.~\ref{sec:transported}). The last holds for every ensemble if the motion transports the measure, and for no other choice of the measure. The entropy and its evolution need only the counting measure at preparation and the motion that transports it. An energy is needed only when we ask for work, heat or temperature.

This entropy gives a direct picture of irreversibility in a finite system. Invertible motion of all the variables transports probability and CPV together, and no entropy is produced. The entropy of the selected variables grows because information passes to the variables that we do not monitor, or because noise averages the ratio of probability to CPV over different histories, and at short times the two cases have the same form [Eq.~\eqref{eq:displacement-entropy}]. From a preparation in conditional equilibrium the entropy grows in both directions of time, and the direction that we observe is set by the preparation. A force that contracts phase space pumps entropy out of the system, and the transported CPV records it. When a string damps a particle, the lost area is found in the outgoing wave, and the CPV is the area of both together per unit area of the particle. None of this requires the thermodynamic limit or a large heat bath.

The motion of the selected variables need not reveal the thermodynamics. Even the full trajectory statistics of a Brownian particle coupled to two reservoirs can leave their steady heat current undetermined. The microscopic model or reference preparation supplies the initial volume~\cite{GallavottiCohen1995,EvansSearles2002,TuckermanMundyKlein1997,CohenRondoni1998}, and transport fixes its subsequent evolution without requiring an energy. The variables selected determine whether particle labels contribute~\cite{Jaynes1992,Frenkel2014} and whether we count a shell or the volume below it~\cite{DunkelHilbert2014,FrenkelWarren2015}. Heat and temperature require in addition the relative weights of different energy shells, which can be measured with a thermometer (Sec.~\ref{sec:heat}).

Between finite bodies temperature need not order the exchange of heat, although each pair obeys the entropy inequality. To test the cycle in Fig.~\ref{fig:temperature}(d), each pair should be prepared independently and the final distribution of the energy division measured. Before inferring the sign of a small mean transfer, one should check that this distribution agrees with the normalized CPV of Eq.~\eqref{eq:net-heat}. The contact and the collisions within each gas must allow energy exchange between translation and rotation.

In quantum mechanics the CPV is an operator that does not depend on the measurement, and we transport it by the channel that evolves the state. At any coupling, $T$ times the deficit of the MDE bounds from below the mean work that control of the selected subsystem can guarantee, with equality classically and, in quantum mechanics, at weak coupling [Eq.~\eqref{eq:quantum-max-work}]. With a phase reference, the two qubit preparations of Sec.~\ref{sec:qubit} have identical energy statistics but differ by $T\log2$ in available work.

An open problem is to select variables whose evolution is autonomous to a prescribed accuracy. Under autonomy the MDE cannot decrease, but for a growing MDE autonomy is in general only approximate: recurrences can undo entropy growth~\cite{Loschmidt1876,Zermelo1896,Gibbs1902,Uffink2007}, and for smooth undriven Hamiltonian motion exact autonomy at every time would keep the MDE constant (Sec.~\ref{sec:closure}). Kinetic theory obtains it in scaling limits~\cite{Lanford1975,DengHaniMa2024,DengHaniMa2025}. For a gas as small as that in Fig.~\ref{fig:box}, the relative entropy $I_{\rm ret}$ between predictions with and without resampling [Eq.~\eqref{eq:ret-split}] gives a measurable target through the bound in Eq.~\eqref{eq:ret-bound}. A second open problem concerns work without a heat bath. Equation~\eqref{eq:isolated-work} bounds the work of an isolated system by its mean energy and MDE, and many copies under joint control attain the bound. We do not yet have a general answer for the work that an agent can extract from a single small system by acting on the selected variables alone. For the gas the piston and the constraint on the centroid give very different answers.

\section*{Data Availability}
The centroid data in Fig.~\ref{fig:box} are those of Ref.~\cite{MDE1}. All other numerical results can be reproduced from the parameters and methods given in the text and the appendices.

\section*{AI Use Disclosure}
The author made extensive use of Claude Opus 5.5 and 5.6 (Anthropic), ChatGPT (OpenAI) and GPT Astra (OpenAI) throughout this work. They assisted with the derivations, checked the theory, ran simulations to test it and wrote up their details, and edited the whole text. They also helped to prepare the figures and to search the literature. The author takes responsibility for the manuscript.

\appendix

\section{Simulations of the gas}
\label{app:simulation}
\textit{Release from the left half.} For Fig.~\ref{fig:box}(c) we estimate $S_{\md}-\log Z$ in Eq.~\eqref{eq:shell} by minus the relative entropy of the two-dimensional centroid histogram with respect to the Monte Carlo histogram; on this single shell $\log Z$ is a constant. For $N=10$ and $15$ we use $1500$ and $2000$ trajectories, with grids of $80\times80$ and $60\times60$ cells. We group successive frames into windows of width $\Delta(tv/L)=0.1/\sqrt{N}$, which is about $0.032$ ($w=5$ frames) for $N=10$ and about $0.026$ ($w=20$ frames) for $N=15$, and plot each estimate at the mean time of the frames used. We add half a count per cell to each histogram before normalization. For the separate point at $t=0$ we use only the initial frame and add $1/(2w)$ per cell to its histogram, which keeps the relative weight of the added counts fixed. The estimated relative entropy stays positive at late times because of finite sampling and the added counts, and for each $N$ we therefore subtract the mean of the estimated entropy for $tv/L\ge10$. This constant does not affect entropy changes.

\textit{Release from conditional equilibrium.} For Fig.~\ref{fig:relaxation} we sample configurations of ten disks by Monte Carlo moves of single disks, with the weight $e^{-40R_x/L}$ that the field gives them. The momenta are uniformly distributed on the energy shell $E=10\,T$, without a constraint on the total momentum. We then follow the disks from collision to collision without a time step. After a reversal at $tv/L=0.5$ they return to their initial positions within $10^{-9}L$. The equilibrium density of $R_x$, which is the CPV normalized on the shell, follows from Monte Carlo runs in fields of eight different strengths, reweighted to zero field and symmetrized about the centre of the box. The MDE measured from its maximum is minus the relative entropy of the histogram of $R_x$ with respect to this density, in bins of width $0.002\,L$. With $10^6$ trajectories its standard error is at most $0.004$. The dotted curve in Fig.~\ref{fig:relaxation}(a) has the curvature $1600\,\langle\dot R_x^2\rangle/L^2=160\,(v/L)^2$ given by Eq.~\eqref{eq:sym-curvature}.

\section{A purely even flow with nonlinear energy matching}
\label{sec:even-example}
In this example the flow preserves a common volume element for all controls. Then $\sigma_\Omega=0$ and the MDE of the full system is conserved, while the energy assigned to the bath depends nonlinearly on its stiffness. Let the complete state be $\Gamma=(q,y_1,\ldots,y_n)$ with $n\ge3$ odd and all variables even under time reversal, and
\begin{align}
 \dd\mu^\Gamma&=w(q)\,\dd q\,\dd^ny,\qquad
 \mathcal H_\lambda=V(q;\lambda)+\tfrac12a(q;\lambda)|y|^2,\nonumber\\
 F&=\frac{\chi}{w(q)}J\nabla\mathcal H_\lambda ,
 \label{eq:even-data}
\end{align}
with $w>0$ fixed, $a$ bounded away from zero and $V$ confining; for instance $w=2+\sin q$, $V=q^2/2$ and $a=a_0(1+\eta\tanh q)$ with $|\eta|<1$. The units of $y$ are fixed, $J$ is a constant nondegenerate antisymmetric $(n+1)\times(n+1)$ matrix, and $\chi$ is a control that can be reversed. Then $F\cdot\nabla\mathcal H_\lambda=0$ and $\nabla\!\cdot(wF)=0$: the flow follows the trajectories of $J\nabla\mathcal H_\lambda$ at a speed rescaled by $1/w$, which the invariant measure $w\,\dd\Gamma$ compensates, and on compact energy levels it exists for all times. For nonconstant $w$ the coordinate divergence $\nabla\!\cdot F=-F_q\partial_q\log w$ is nonzero, and $J/w$ violates the Jacobi identity. The generator is therefore not a Poisson bracket: for $n=3$, with $J_{12}=J_{34}=1$, $J_{21}=J_{43}=-1$ and the other entries zero, the component $(2,3,4)$ of the Jacobi tensor of $J/w$ is $w'(q)/w(q)^3$.

We select $q$ and the energy, and count per unit $\dd u=w\,\dd q$, because the microscopic volume is the product of $w\,\dd q$ and $\dd^ny$. For $E>V$, radial integration over $y$, with $k=n/2-1$ and $C_n=(2\pi)^{n/2}/\Gamma(n/2)$, and matching to the finite reference $\Omega^0_{uE}(\epsilon)=C_na_0^{-n/2}\epsilon^k$ give
\begin{align}
 \Omega_{uE}(q,E;\lambda)&=C_na^{-n/2}(E-V)^k ,\nonumber\\
 E_Y&=A(E-V),\qquad A=(a_0/a)^{n/(n-2)},\nonumber\\
 \beta_0(E_Y)&=\frac{k}{A(E-V)},\qquad \beta_Y=\frac{k}{E-V}.
 \label{eq:even-energies}
\end{align}
At $a=a_0$, $E_X=V$; otherwise $E_X$ depends on $E$ as well as on $q$. The two inverse temperatures satisfy Eq.~\eqref{eq:beta-distinct}, and $\beta_0(E_Y)\,\dd E_Y=k\,\dd\log(E-V)-\frac n2\,\dd\log a=\dd\log\Omega_{uE}$ for any change of $E$, $V$ or $a$, including changes of the control. The $y$ modes have the energy $E-V$ and the surface temperature $1/\beta_Y$, whereas $1/\beta_0(E_Y)$ is the temperature of the reference at the assigned energy. The CPV has the product form~\eqref{eq:product-count}. In the alternative assignment of Appendix~\ref{sec:thermometry}, $\widetilde E_X=V$, $\widetilde E_Y=E-V$, and the internal entropy assigned to $q$ is $s_X^{\rm int}=k\log A=\frac n2\log(a_0/a)$, so that a change of stiffness at fixed $E-V$ changes $\log\Omega_{uE}$ through $s_X^{\rm int}$ and not through $E_Y$ as in Eq.~\eqref{eq:even-energies}, and leaves the surface temperature unchanged. The factor $w(q)$ belongs to the volume of $q$ and is not an interaction energy: the equilibrium density in $\dd q$ is proportional to $w\Omega_{uE}$, while the matching uses $\Omega_{uE}$.

Reversing $\chi$ produces the inverse motion without changing the parity of any variable; together with the reversed $\lambda$ protocol it gives the reverse process of Sec.~\ref{sec:ft}, although at fixed $\chi\neq0$ the model is not invariant under the identity reversal. We assume neither mixing nor autonomy of $(q,E)$, and therefore do not claim that the MDE is monotonic. The counting measure and the energy are model input. The example thus shows that the construction is consistent and nontrivial, not that it is unique for a given material.

\section{The record of state-dependent pumping}
\label{app:record}
For constant damping the pumped entropy is fixed by the elapsed time, but if $\gamma_f$ depends on the state, $a_t=\int\gamma_f\,\dd t$ in general depends on the noisy path and not only on $(t,q_t,p_t)$. A CPV $\log\Omega_t=\psi(t,q,p)$ of the particle alone carries it along every path if and only if the noise term in It\^o's formula for $\dd\psi$ vanishes and its drift equals $\gamma_f$, that is, $\partial_p\psi=0$ and $(\partial_t+\mathcal L^\dagger)\psi=\gamma_f$, where $\mathcal L^\dagger$ is the backward generator of the particle. For a time-independent force and a nondegenerate thermal noise in $p$, this requires $\gamma_f=\gamma_0+(p/m)\chi'(q)$ with a constant $\gamma_0$, for which the state-dependent contraction is a boundary term, $a_t=\gamma_0t+\chi(q_t)-\chi(q_0)$. For the friction $\gamma(q)p$ of a string with nonconstant $\gamma$ no such CPV exists, and the record must be selected.

If we select the record $a$, with $\dot a=\gamma_f$, and the energy $E$ of particle and thermal string, with $\dot E=fp/m$, the joint CPV $\Omega_{E_{\rm bath}}(E-h)\,e^{a}$ counts the bath on its shell and the agent by its record, and along every path $\Delta\log\Omega=Q_{\rm bath}/T+\Delta a$. For a large bath the reduced dynamics of $(q,p,E,a)$ leaves this CPV invariant. To check this, let $D_b=m\gamma_bT$, so that at fixed bath temperature the joint counting density is proportional to $G=e^{\beta(E-h)+a}$. Applying the forward operator gives
\begin{align}
 \mathcal L G={}&-\partial_q[(p/m)G]
 -\partial_p[(-V'+f)G]-\partial_E[(fp/m)G]\nonumber\\
 &-\partial_a(\gamma_f G)+\partial_p[\gamma_bpG+D_b\partial_pG]\nonumber\\
 ={}&\big[-\partial_p f+\beta fp/m-\beta fp/m-\gamma_f\big]G=0,
\end{align}
because the Hamiltonian terms cancel and $D_b\partial_pG=-\gamma_bpG$. Thus $G$ is invariant, although it need not be normalizable, and for every ensemble with a smooth joint density $P(q,p,E,a)$ and vanishing boundary terms Eq.~\eqref{eq:diff-rate} gives
\begin{equation}
 \dot S_{\md}=\sigma_b=D_b\big\langle
 \big[\partial_p\log P+\beta p/m\big]^2\big\rangle\ge0.
 \label{eq:string-second}
\end{equation}
For a sharp record, as for constant $\gamma_f$ and a given initial record, this applies on its support, where the joint CPV reduces to that of the bath times the factor $e^{\gamma t}$ of Sec.~\ref{sec:pumped}.

\section{A static CPV that carries a contraction}
\label{sec:transfer-example}
The CPV of a reduced description can change along a trajectory even when the full microscopic volume and the energy are conserved. Consider the canonical pair $(y,X)$, with $y$ the coordinate and $X$ its momentum, on $X>0$, $y>0$, with uniform counting and $\mathcal H=\gamma Xy$, so that $\dot X=-\gamma X$ and $\dot y=\gamma y$. This is the motion over a parabolic barrier, $\mathcal H=(P^2-\gamma^2Q^2)/2$, with $y=(P+\gamma Q)/\sqrt{2\gamma}$ and $X=(P-\gamma Q)/\sqrt{2\gamma}$, and it is invertible. For $E>0$ the CPV of $(X,E)$ is $\Omega_{XE}=\int_0^\infty\dd y\,\delta(E-\gamma Xy)=1/(\gamma X)$, and for regular ensembles with finite entropy $\dot S^G_{XE}=-\gamma$, $\dd\langle\log\Omega_{XE}\rangle/\dd t=\gamma$ and $\dot S^{XE}_{\md}=0$, an exact exchange with zero MDE production. This CPV is static, is transported by $\dot X=-\gamma X$, and is singular as $X\to0$, as allowed in Sec.~\ref{sec:transport}. Since it does not depend on energy, the matching of Sec.~\ref{sec:energy} is not available, and no temperature or heat is inferred. The unmonitored variable $y$ grows without limit and is not a bounded reservoir, and the same cancellation as in Eq.~\eqref{eq:cc-pump} occurs without a heat bath or an agent.

\section{Work in a single run and Hill's thermodynamics}
\label{app:single-run}
Equation~\eqref{eq:single-shot} holds in every run, because on $A$ the ratio of the prepared distribution to the equilibrium density~\eqref{eq:microcanonical-reference} is constant. For a general distribution $P$ it is not. With an ideal bath and sufficient control, the minimum work sufficient to prepare $P$ in every run is then $T D_\infty(P\|P_\beta)$ and the maximum work guaranteed on extraction is $T D_0(P\|P_\beta)$~\cite{HorodeckiOppenheim2013}. Here the R\'enyi relative entropy of order $\infty$ is the logarithm of the essential supremum of $P/P_\beta$, and that of order zero is minus the logarithm of the equilibrium probability of the set where $P>0$. These values bracket $T\,\KL(P\|P_\beta)$. For many independent copies and a small allowed failure probability, both approach this value per copy. The logarithm of the phase-space volume of a cell and the MDE thus measure single-shot and mean work, respectively.

If the number of copies can vary, the assembly of Sec.~\ref{sec:work} also gives Hill's thermodynamics of small systems~\cite{Hill1962,HillBook,Hill2001}. Write $(U,V,n)=(E_t,V_t,n_t)/\mathcal N$ for the energy, volume and particle number per copy, and let $S(U,V,n)$ be the equilibrium MDE of a copy, equal to its full Gibbs entropy, with derivatives $1/T$, $p/T$ and $-\mu_c/T$. Since $S_t=\mathcal N S$ is homogeneous of degree one in $(E_t,V_t,n_t,\mathcal N)$ even for a nonextensive copy, differentiation and Euler's theorem give Hill's subdivision potential and first law,
\begin{align}
 \mathcal E&=-T\frac{\partial S_t}{\partial\mathcal N}=U-TS+pV-\mu_cn,\nonumber\\
 \dd E_t&=T\dd S_t-p\dd V_t+\mu_c\dd n_t+\mathcal E\,\dd\mathcal N,
 \label{eq:hill}
\end{align}
and the Gibbs--Duhem relation $\dd\mathcal E=-S\dd T+V\dd p-n\dd\mu_c$. For an extensive copy $\mathcal E=0$, whereas for a finite one the nonextensive part of the CPV can give $\mathcal E\ne0$. The factor $1/n!$ for $n$ ideal particles, for instance, gives $\mathcal E\simeq(T/2)\log(2\pi n/e)$.

\section{Initial curvature of the MDE}
\label{app:initial-mde}
The MDE of a conditionally equilibrated ensemble grows only if averaging over the surfaces of fixed $X$ does not commute with the Hamiltonian evolution (Sec.~\ref{sec:closure}). We first state when the two commute, and then derive Eq.~\eqref{eq:sym-curvature}. On the energy shell write $\dd\mu_E=\dd\Gamma\,\delta(E-\mathcal H)$, and let $u_t$ be the density relative to $\mu_E$. The averaging operation $\Pi$ of Sec.~\ref{sec:closure} then gives $(\Pi u_t)(\Gamma)=\tilde p_t(X)=P_t(X)/\Omega_{XE}(X,E)$, where $P_t$ is the density of $X$.

If $\dot X_i=\{\mathcal X_i,\mathcal H\}=a_i(X)$ defines a unique flow in $X$, each surface of fixed $X$ maps onto another. Since the Hamiltonian flow preserves $\mu_E$, it also transports the conditional measures. Averaging and evolution then commute, which is a stronger property than autonomy~\eqref{eq:closure} for a given preparation. Conversely, let $\mathcal X$ have full rank, write $\mathcal L A=\{A,\mathcal H\}$, and let $V$ be any smooth vector field tangent to the surfaces of fixed $X$. A flow that maps each surface onto another carries such fields into tangent fields, and the Lie bracket $[V,\mathcal L]$ must again be tangent. Since $V\mathcal X_i=0$, we have $[V,\mathcal L]\mathcal X_i=V\dot X_i$. The Lie bracket is therefore tangent for all such $V$ if and only if $\dot X$ is constant on each connected component of a surface. This local condition does not suffice when a surface has more than one component, as for the particle on a ring below.

\textit{Derivation of Eq.~\eqref{eq:sym-curvature}.} Let $u_0=\Pi u_0=\tilde p_0(X)>0$, and assume that we can differentiate twice under the integral. With $b=\dot X\cdot\nabla_X\log\tilde p_0$, Liouville's equation gives $\dot u_0=-\mathcal L\tilde p_0=-\tilde p_0b$. Differentiating $\KL(u_t\|\Pi u_t)$ in Eq.~\eqref{eq:prepared-gain} twice and using normalization gives
\begin{equation}
 \ddot S_{\md}^{X|E}(0)=\int\dd\mu_E\,\frac{(\dot u_0-\Pi\dot u_0)^2}{u_0}.
 \label{eq:sym-hessian}
\end{equation}
Since $\Pi\dot u_0=-\tilde p_0\langle b\rangle_{X,E}$, averaging first at fixed $X$ gives Eq.~\eqref{eq:sym-curvature}. The numerator is $([\Pi,\mathcal L]u_0)^2$, which can vanish for a particular preparation even when the operators do not commute. For coarse-graining at intervals $\tau$, the same quadratic form multiplied by $\tau/2$ gives the leading entropy production rate, as in Eq.~(9) of Ref.~\cite{Gorban2001}, whereas here we coarse-grain only at $t=0$, and the microscopic motion is uninterrupted thereafter.

\textit{A particle on a ring.} On the ring of Sec.~\ref{sec:closure}, let $L$ be the circumference. At fixed $x$ the two points with velocities $\sigma v$ lie on distinct components of the shell. Thus $\dot x$ is constant on each component but differs between them, and the sign $\sigma=\pm1$ is conserved. With equal initial weights at each $x$, $P_t(x)=\frac12[P_0(x-vt)+P_0(x+vt)]$. The CPV is constant in $x$, and at given $\sigma$ the positional entropy is unchanged by translation. Since initially $x$ and $\sigma$ are independent, $S_{\md}^{x|E}(t)-S_{\md}^{x|E}(0)=I_t(x{:}\sigma)$, which vanishes at $t=L/(2v)$, where the two translated densities coincide. For smooth positive $P_0$, Eq.~\eqref{eq:sym-curvature} gives $\ddot S_{\md}^{x|E}(0)=v^2\int_0^L\dd x\,(P'_0)^2/P_0$, the squared speed times the Fisher information for translations. This is the periodic counterpart of the small-displacement expansion with which Ref.~\cite{Rioul2011} proves de Bruijn's identity (Proposition~7 there). For example, for $P_0(x)=(1+c\cos kx)/L$, with $k=2\pi/L$ and $0<|c|<1$, the amplitude at time $t$ is $c\cos(kvt)$, the position is uniform at $t=L/(4v)$, and the initial curvature is $k^2v^2(1-\sqrt{1-c^2})$.

\section{Decrease of the MDE without autonomy}
\label{app:return}
We bound the decrease of the MDE when autonomy fails, in the notation of Eq.~\eqref{eq:ret-split}. With $\hat s_t=-\log(\hat P_t/\Omega_r)$, the trajectory MDE of the prediction, we have exactly
\begin{align}
 S^r_{\md}(t)-S^r_{\md}(s)&=\big\{S^r_{\md}[\hat P_t]-S^r_{\md}(s)\big\}-I_{\rm ret}\nonumber\\
 &\quad+\langle\hat s_t\rangle_{P_t}-\langle\hat s_t\rangle_{\hat P_t},
 \label{eq:ret-exact}
\end{align}
where the braces are nonnegative by Eq.~\eqref{eq:second}. The last two terms differ by at most $\delta\operatorname{osc}\hat s_t$, where $\operatorname{osc}\hat s_t=\sup\hat s_t-\inf\hat s_t$ and $\delta=\frac12\int\dd r\,|P_t-\hat P_t|$ is the total variation distance, and Pinsker's inequality~\cite{CoverThomas2006} gives
\begin{equation}
 S^r_{\md}(t)-S^r_{\md}(s)\ge-I_{\rm ret}-\delta\operatorname{osc}\hat s_t,\quad\delta\le\sqrt{I_{\rm ret}/2}.
 \label{eq:ret-bound}
\end{equation}
In particular, if $I_{\rm ret}=0$, the MDE has not decreased. If $\hat s_t$ is unbounded, the Cauchy--Schwarz inequality bounds the cross term instead by $[\mathrm{Var}_{\hat P_t}(\hat s_t)\,\chi^2(P_t\|\hat P_t)]^{1/2}$. The term $-I_{\rm ret}$ alone is not a bound: for permutation dynamics on a few cells, decreases larger than $I_{\rm ret}$ are easily found. For a small and regular departure, $P_t=\hat P_t(1+\epsilon g)$ with $g$ fixed and bounded and $\epsilon\to0$, $I_{\rm ret}\simeq\frac{\epsilon^2}2\langle g^2\rangle_{\hat P_t}$ is of second order in $\delta=\frac\epsilon2\langle|g|\rangle_{\hat P_t}$, whereas the cross term is of first order. The MDE can thus fall by an amount of order $\delta$. Without such regularity, a small $\delta$ does not make $I_{\rm ret}$ small. Both $\delta$ and $I_{\rm ret}$ can be sampled, because $\hat P_t$ is the reduced distribution obtained by preparing conditional equilibrium at time $s$.

The bound $-I_{\rm hid}(s)$ of Eq.~\eqref{eq:hidden-production} also holds. Although $I_{\rm ret}\le I_{\rm hid}(s)$, Eq.~\eqref{eq:ret-bound} is the stronger bound only when $I_{\rm ret}+\delta\operatorname{osc}\hat s_t<I_{\rm hid}(s)$. For this it suffices that $I_{\rm ret}$ be small compared with $[I_{\rm hid}(s)/\operatorname{osc}\hat s_t]^2$, but not that most of the hidden information stays hidden. For permutation dynamics on six cells, grouped into two or three selected states, we find cases in which less than $10^{-3}$ of it returns and yet Eq.~\eqref{eq:ret-bound} is the weaker bound. Near conditional equilibrium, where $I_{\rm hid}(s)$ is of second order in the departure while $\delta$ can be of first order, $-I_{\rm hid}(s)$ is usually the stronger bound. The returned information is positive whenever autonomy fails, even while the MDE grows (Sec.~\ref{sec:box}).

\textit{Growth without autonomy.} Let the equilibrium two-time distribution of a selected coordinate $r$ be Gaussian, as in the linear regime, with mean $\bar r$, variance $\langle\delta r^2\rangle$ and normalized autocorrelation function $C(t)$, and let $\mathcal G_c(r|r')$, for $|c|\le1$, be the Gaussian density in $r$ with mean $\bar r+c\,(r'-\bar r)$ and variance $(1-c^2)\langle\delta r^2\rangle$. This Ornstein--Uhlenbeck kernel carries the CPV into itself and obeys $\mathcal G_a\mathcal G_b=\mathcal G_{ab}$. An ensemble conditionally equilibrated at time $0$ then evolves as $P_t=\mathcal G_{C(t)}P_0=\mathcal G_{C(t)/C(s)}P_s$. Therefore $S^r_{\md}(t)\ge S^r_{\md}(s)$ whenever $|C(t)|\le|C(s)|$, whereas the prediction from conditional equilibrium at $s$ is $\hat P_t=\mathcal G_{C(t-s)}P_s$. Autonomy at every $s$ therefore requires $C(t)=C(s)\,C(t-s)$, that is, an exponential $C$, as in Doob's theorem for stationary Gaussian Markov processes~\cite{Doob1942}. For a smooth selected variable under deterministic dynamics $C(t)=1-O(t^2)$, and autonomy is at best approximate, through a separation of time scales. The MDE nevertheless grows as long as $|C|$ decreases, and $P_t$ obeys a Fokker--Planck equation whose coefficients depend on the time since the preparation, as for non-Markovian Gaussian processes~\cite{Adelman1976,HanggiThomas1977}.

\section{Selecting the division of energy}
\label{app:division}
Any variable $\zeta=A(E_1,E_2)$ that specifies the division of energy at fixed $E_{\rm tot}$ can replace the energy of one reservoir in Sec.~\ref{sec:two-reservoirs}. Its CPV is
\begin{align}
 \Omega_{X\zeta}&=\int\dd E_1\dd E_2\,\omega_1(E_1)\,\omega_2(E_2)\,\delta[\zeta-A(E_1,E_2)]\nonumber\\
 &\quad\times\delta[E_{\rm tot}-H_X-E_1-E_2],
 \label{eq:two-count}
\end{align}
which on a regular branch equals $\omega_1(E_1^*)\omega_2(E_2^*)/|\partial_1A-\partial_2A|$; contributions from several branches add, and the Jacobian is part of the CPV. With locally constant $D_i=m\gamma_iT_i$ and exponential densities of states of the reservoirs, $\omega_i\propto e^{\beta_iE_i}$, the choice $\zeta=E_1/D_1-E_2/D_2$ gives Eq.~\eqref{eq:two-count-main}, since $(D_1\beta_1+D_2\beta_2)/(D_1+D_2)=1/T_*$. At fixed $\zeta$ the normalized CPV of the particle is thus the observed stationary distribution at $T_*$: selecting the division of energy reproduces the equilibrium marginal and adds its entropy production.

The noise of $\zeta$ is the source of this production. By Eq.~\eqref{eq:two-E1} its quadratic variation is $\dd[\zeta]_t=2D_\zeta\,\dd t$ with $D_\zeta=(p/m)^2(D_1^{-1}+D_2^{-1})$, its noise is uncorrelated with that of $p$, and its drift is $(\beta_1-\beta_2)(p/m)^2=\alpha D_\zeta$ at every state, the Einstein relation for $\zeta$. The joint diffusion of $(q,p,\zeta)$ therefore has the form~\eqref{eq:generator} with the CPV~\eqref{eq:two-count-main}, which it leaves exactly invariant, and Eq.~\eqref{eq:diff-rate} is an exact H theorem for the MDE with the division of energy selected. Equivalently, $\dot S_{\md}=\sigma_{\rm tot}+\dd H(\zeta|q,p)/\dd t$, where $\sigma_{\rm tot}$ is the entropy production of particle and reservoirs.

No normalizable distribution is stationary, since $\zeta$ drifts and spreads without bound. The density $P\propto e^{-H_X/T_*}$, independent of $\zeta$, is a stationary solution that cannot be normalized on $\zeta\in\mathbb R$. Relative to the CPV it reads $\tilde p\propto e^{-\alpha\zeta}$, so that the integrand of Eq.~\eqref{eq:diff-rate} is $\alpha^2D_\zeta$ per unit of probability, with mean
\begin{equation}
 \alpha^2\langle D_\zeta\rangle=(\beta_2-\beta_1)J_Q=\sigma.
 \label{eq:two-einstein}
\end{equation}
For a normalizable distribution this is the rate at long times. For $P=\pi_*(q,p)\,g(\zeta)$, with $\pi_*$ the normalized equilibrium density at $T_*$ and $g$ normalized, Eq.~\eqref{eq:diff-rate} gives $\dot S_{\md}=\sigma+\langle D_\zeta\rangle\int\dd\zeta\,g'^2/g$, which tends to $\sigma$ as $g$ widens. In general the excess over $\sigma_{\rm tot}$ is $\dd H(\zeta|q,p)/\dd t$, and $\sigma_{\rm tot}\to\sigma$ as the particle relaxes. If, given $(q,p)$, $\zeta$ spreads diffusively with a nondegenerate and asymptotically Gaussian conditional distribution, which requires a limit theorem for $\zeta$, the excess decays as $1/2t$. The long-time diffusion coefficient of $\zeta$ also contains the fluctuations of $p^2$ in the drift, of order $(\beta_1-\beta_2)^2$, and the thermodynamic uncertainty relation for $\zeta$ is therefore not saturated. For finite reservoirs the temperatures and the Jacobian vary, the CPV need not be exponential in $H_X$, and Eq.~\eqref{eq:bare-exact} takes the place of Eq.~\eqref{eq:two-einstein}.

\section{Phase-space contraction after projection}
\label{app:projected-count}
In this Appendix we compare the correction $\sigma_\Omega$ of Sec.~\ref{sec:balances} with the entropy pumped by the agent, and show what is lost when the contraction of a moving cell is averaged over the unmonitored variables.

\textit{Pumped entropy and the change of the reference volume.} For the force $f=\kappa(t)(-q_2,q_1)-\gamma p$ of Sec.~\ref{sec:balances}, with constant $\gamma>0$, the factor $e^{2\gamma t}$ cannot be removed by adjusting the initial measure. To see this, we decouple the bath and select $X=(q,p)$ and $E=h(X)+E_{\rm bath}$. The closed flow of $(X,E_{\rm bath})$ conserves the bath energy and has Jacobian $e^{-2\gamma t}$, and switching to $(X,E)$ has unit Jacobian. Any initial measure projecting to $\Omega^0_{XE}(E-h(X))$ therefore projects at $t$ to $e^{2\gamma t}\Omega^0_{XE}(E-h(X))$, and no initial measure that agrees with the instantaneous CPV at $t=0$ can remove the factor.

In general $\sigma_\Omega$ differs from the entropy $a_t$ pumped by the agent for two reasons. First, the counting measure $w_\lambda$ can itself change with the control. For smooth invertible motion let $A_t$ be the logarithmic loss of volume of a moving cell, measured with $w$ at the start and with $w_t=w_{\lambda_t}$ at time $t$, whereas $a_t$ measures the final volume with the transported reference density. On common support, Eq.~\eqref{eq:moving} gives
\begin{align}
 A_t&=\log\frac{\Omega_\Gamma(\Gamma_t,t)}{w_t(\Gamma_t)}
     =a_t+\log\frac{\Omega_\Gamma^{\rm ref}(\Gamma_t,t)}{w_t(\Gamma_t)},\nonumber\\
 \dot A_t&=-\frac{\partial_tw_t+\nabla_\Gamma\!\cdot(w_t F)}
                    {w_t}(\Gamma_t).
 \label{eq:cell-loss}
\end{align}
Thus $\partial_tw_t+\nabla_\Gamma\!\cdot(w_t F)=0$ suffices for the two CPVs to agree, as for Liouville volume and the flow of Appendix~\ref{sec:even-example}. For a frozen stationary family $\dot A_t=-\partial_t\log w_t-w_t^{-1}\nabla_\Gamma\!\cdot(w_t F_{\rm ag})$ along the trajectory, whose first term can persist even without the agent.

Second, only averages survive the projection. Let $\Omega^{\rm ref}_{XE}$ be the projection of $w$ transported with the agent switched off, which equals the instantaneous CPV if all reference motions preserve a common $w_\lambda=w$. Projecting $\Omega_\Gamma=w_te^{A_t}=\Omega_\Gamma^{\rm ref}e^{a_t}$ with Eq.~\eqref{eq:fiber} gives
\begin{align}
 e^{\sigma_\Omega(X,E,t)}&=\langle e^{A_t}\rangle^{w}_{X,E,t},\nonumber\\
 \sigma_\Omega&=\log\frac{\Omega_{XE}^{\rm ref}}{\Omega_{XE}^{\rm inst}}
 +\log\langle e^{a_t}\rangle^{\rm ref}_{X,E,t},
 \label{eq:proj-mean}
\end{align}
where the averages are taken at given $X,E$ with $w_t\,\dd\Gamma$ and with $\Omega_\Gamma^{\rm ref}\,\dd\Gamma$, respectively. For the CPVs to agree, only the first conditional mean has to equal one. In the second line the first term is the change of the reference volume, and the second is an average of the pumped entropy. For a fixed instantaneous family, changing the agent designation can change each term while preserving their sum. If $\Omega_\Gamma^{\rm ref}=w_t$, the first term vanishes, $a_t=A_t$, and $\sigma_\Omega=a_t$ almost surely if and only if $(X,E,t)$ determines $a_t$.

If the selected state does not determine $a_t$, we can select $a$ as a further variable, the record of the pumping, and specify its counting measure. In the large-bath model of Appendix~\ref{app:record} the joint dynamics preserves $\Omega_{XE}e^a$. Whenever the transported CPV has this form, $\Delta\log\Omega^{\rm tr}=-\int\beta_0(E_Y)\,\delta Q+\Delta a$, where $-\int\beta_0\,\delta Q$ can be replaced by $\Delta s_X^{\rm int}-\int\beta_Y\,\delta\widetilde Q$ when temperature matching is possible. The trajectory MDE changes by $\Delta\log\Omega^{\rm tr}-\Delta\log P$, where $P$ is the joint density of the selected variables, including the record if it is selected, and under the reversal conditions of Sec.~\ref{sec:ft}, Eq.~\eqref{eq:weights} gives $\log(K_F/K_R)=\Delta\log\Omega^{\rm tr}$.

\textit{Conditional averages and hidden information.} At time $t$ let $q^{w}$ and $q^0$ be the conditionals of $w_t\,\dd\Gamma$ and $\Omega_\Gamma\,\dd\Gamma$ at $r=(X,E)$. Assume common support, finite entropies and smooth invertible motion. Normalizing the microscopic density ratio, and averaging its logarithm with each measure in turn, gives, with all averages at given $r,t$,
\begin{align}
 \frac{\dd q^0}{\dd q^{w}}
 &=\frac{e^{A_t}}{\langle e^{A_t}\rangle^{w}}
 =e^{A_t-\sigma_\Omega(r,t)} ,\nonumber\\
 \sigma_\Omega-\langle A_t\rangle^{w}
 &=\KL(q^{w}\|q^0),\nonumber\\
 \langle A_t\rangle^0-\sigma_\Omega
 &=\KL(q^0\|q^{w}).
 \label{eq:proj-gaps}
\end{align}
Neither of the resulting bounds on $\sigma_\Omega$ extends to arbitrary conditionals. Equality in either holds exactly when $A_t$ is almost surely constant at given $r,t$. For the instantaneous measure define $S^{w}=-\int\dd r\,P\log(P/\Omega^{\rm inst}_{XE})$ and $I^{w}_{\rm hid}=\int\dd r\,P\,\KL(q\|q^{w})$. By Eq.~\eqref{eq:energy-split}, $S^{XE}_{\md}=S^{w}+\langle\sigma_\Omega\rangle_P$. Averaging the logarithm of the density ratio with the actual microscopic ensemble $\rho_t$ gives the first of the relations
\begin{align}
 \langle A_t\rangle_{\rho_t}-\langle\sigma_\Omega\rangle_{P_t}
 &=I^{w}_{\rm hid}(t)-I_{\rm hid}(t),\nonumber\\
 \Delta S^{w}+\langle A_t\rangle_{\rho_t}&=\Delta I^{w}_{\rm hid},\nonumber\\
 \Delta S^{w}+\langle\sigma_\Omega\rangle_{P_t}&=\Delta I_{\rm hid},
 \label{eq:proj-two}
\end{align}
where $I_{\rm hid}$ is given by Eq.~\eqref{eq:chain}. The other two hold from preparation to $t$, since at preparation $q^0=q^{w}$ and the fine-grained MDE is conserved. Both of their right sides are nonnegative for a preparation in conditional equilibrium, where both initial divergences vanish. The final divergences measure the information lost by restoring $q^{w}$ and $q^0$, respectively (see also Ref.~\cite{AltanerVollmer2012}).

The choice of the final measure also changes the reverse kernel. Keep the reverse dynamics of Sec.~\ref{sec:ft} but start $K_R^{w}$ from reversed $q^{w}$. By Eq.~\eqref{eq:proj-gaps}, $K_R^{w}/K_R$ averages $e^{\sigma_\Omega(r_t,t)-A_t}$ over the original reverse paths conditioned on $r_0^*$. Since $\sigma_\Omega(r_0,0)=0$, Eq.~\eqref{eq:thermal-weights} gives
\begin{equation}
 \log\frac{K_F}{K_R^{w}}=-\int\beta_0\,\delta Q
                 -\log\langle e^{-A_t}\rangle^0_{r_0,r_t},
 \label{eq:reset-kernel}
\end{equation}
where the average is over forward trajectories counted from $w$ and conditioned on both endpoints. If $r_t$ determines $A_t$, the last term reduces to $\sigma_\Omega(r_t,t)$ and the two reverse preparations coincide.

\textit{Changing the energy or the reference volume.} Keep $X$, the motion and $w_t\,\dd\Gamma$ fixed. A smooth energy change $E'=g_t(X,E)$ with $j=\partial_Eg_t>0$ preserves the compatible microstates. Then $P$, $\Omega_{XE}^{\rm tr}$ and $\Omega_{XE}^{\rm inst}$ are all divided by $j$, and $\sigma_\Omega$ and $s_{\md}$ are invariant. For decreasing bijections the same holds with the absolute Jacobian. A coordinate change carries the energy measure along. If we instead match per unit $\dd E'$ to the same curve $S_0=\log\Omega^0_{XE}$ on a common invertible branch, then $S_0(E'_Y)=S_0(E_Y)-\log j$ and $\beta_0(E'_Y)\,\delta Q'=\beta_0(E_Y)\,\delta Q+\dd\log j$, where the last term cancels the change in $-\dd\log P$ in Eq.~\eqref{eq:path-balance}. Preserving $E_Y$ requires $j=1$, hence $E'=E+U(X,t)$ on a connected interval (Sec.~\ref{sec:heat}). Heat alone is unchanged whenever $E'_Y-E_Y$ is constant along the motion.

Now fix the energy and motion but replace $w_\lambda$ by $b_\lambda w_\lambda$, $b_\lambda>0$. Frozen stationarity requires $b_\lambda$ constant along reference orbits almost everywhere. Writing $b_s=b_{\lambda_s}$ gives
\begin{align}
A'_t-A_t&=\log\frac{b_0(\Gamma_0)}{b_t(\Gamma_t)},\nonumber\\
 \sigma'_\Omega-\sigma_\Omega
 &=\log\frac{\langle b_0(\Gamma_0)\rangle^0_{r,t}}
                 {\langle b_t(\Gamma_t)\rangle^{w}_{r,t}} ,
 \label{eq:proj-w}
\end{align}
where both averages use the original endpoint measures, and the numerator samples the initial weight along arriving paths. For shell weights alone the denominator is the current shell factor (Appendix~\ref{app:normalization}).

\textit{Equal densities of states with different transported CPVs.} Two choices of the energy can give instantaneous CPVs with the same energy dependence but different transported CPVs. Hold $X$ and $u,v\ge0$ fixed and let $\dot\theta=-\gamma\sin\theta$, $\gamma>0$, with the fixed volume $\dd X\,\dd u\,\dd v\,\dd\theta/(2\pi)$. Since $\tan(\theta_t/2)=e^{-\gamma t}\tan(\theta_0/2)$, the transported density is $R_t(\theta)=[\cosh(\gamma t)-\sinh(\gamma t)\cos\theta]^{-1}$. Its angular integral with $\dd\theta/(2\pi)$ is one, and multiplying the denominator by $R_t$ and integrating shows that the average of $\cos\theta$ weighted with $R_t$ is $\tanh(\gamma t/2)$. For $\mathcal H=h(X)+u+v$ the integral over $u,v$ on the shell is $B=E-h(X)>0$, independently of $\theta$, so that both CPVs equal $B$ and $\sigma_\Omega=0$, while $A_t=\log R_t(\theta_t)$ varies over the shell. Keep the same motion and initial volume and choose $\mathcal H'=\mathcal H+\epsilon\cos\theta$. At $B'=E'-h(X)>|\epsilon|$ the integral over $u,v$ becomes $B'-\epsilon\cos\theta$. Averaging this expression first with the uniform angle and then with the transported angle gives
\begin{align}
 \Omega^{\rm inst}_{XE'}&=B',\qquad
 \Omega^{\rm tr}_{XE'}=B'-\epsilon\tanh(\gamma t/2),\nonumber\\
 \sigma'_\Omega&=\log\left[1-\frac{\epsilon}{B'}\tanh(\gamma t/2)\right],
 \label{eq:proj-angle}
\end{align}
which can have either sign. For fixed $w_t=w$, $A_0=0$ makes the derivative of the normalized conditional measure drop out, giving $\partial_t\sigma_\Omega(r,0)=-\langle w^{-1}\nabla_\Gamma\!\cdot(wF)\rangle^{w}_{r,0}$. Here the local contraction rate is $\gamma\cos\theta$, which averages to zero at fixed $X,E$, whereas at fixed $X,E'$ the weight $B'-\epsilon\cos\theta$ gives $-\gamma\epsilon/(2B')$, in agreement with Eq.~\eqref{eq:proj-angle}. Resolving the hidden angle through $E'$ changes the assigned power to $\dot E'=\epsilon\gamma\sin^2\theta$ without changing the flow or initial measure.

\section{Shell weights and thermal contact}
\label{app:normalization}
A trajectory on one shell does not determine the weight of this shell relative to others (Sec.~\ref{sec:heat}). We now show how a change of the weights affects transport and thermal contact, and which measurement fixes them.

\textit{Transport.} Moving $Z$ into the energy measure as in Sec.~\ref{sec:equilibrium} preserves the counting measure. A change of the weights does not. Reweight each shell by $e^{C(E,\lambda)}$ at fixed $\dd E$. With $C_s=C(E_s,\lambda_s)$, Eq.~\eqref{eq:proj-w} gives
\begin{equation}
 \frac{\Omega^{\rm tr\,\prime}_{XE}}{\Omega^{\rm tr}_{XE}}
     =\langle e^{C_0}\rangle^0_{r,t},\quad
 \sigma'_\Omega-\sigma_\Omega
     =\log\langle e^{C_0}\rangle^0_{r,t}-C_t .
 \label{eq:norm-propagate}
\end{equation}
At fixed probability the trajectory MDE shifts by the logarithm of the first ratio, which is constant for one initial shell or a single global rescaling. Otherwise several initial energies can contribute to one endpoint, and instantaneous normalization can differ from transport. Equation~\eqref{eq:norm-propagate} requires common support. For a sharp initial shell, we transport its probability measure, using cells if the projection is singular. Reweighting also changes the division of energy. A common unit change on both sides of Eq.~\eqref{eq:matching} preserves $E_Y$. With the reference bath fixed and $C_0=0$, reweighting the target alone shifts $-\int\beta_0\,\delta Q$ by $\Delta C$ and $\Delta\sigma_\Omega$ by $-\Delta C$ wherever the new match exists.

\textit{Composition.} Normalizing the joint shell of two bodies changes no prediction, but normalizing the shells of each body separately does. Take $\Omega_1(e)\propto e$ and a harmonic oscillator with $\Omega_2$ constant, both with minimum energy zero. By Eq.~\eqref{eq:net-heat}, the oscillator energy $u=E-e$ has density $2(E-u)/E^2$ on $(0,E)$ and mean $E/3$. Normalizing the joint shell preserves this mean, whereas setting both densities of states to one predicts $E/2$. Writing $P_{12}\propto m(e_1,e_2)\Omega_1\Omega_2$ makes the distinction explicit. We may absorb $\Omega_i\mapsto e^{C_i}\Omega_i$ into $m\mapsto e^{-C_1-C_2}m$, and with conditional CPVs of unit mass, $m$ carries the entire dependence on the division.

Contact restricts the admissible reweightings. With the product rule $m=1$ fixed, preserving $P_{12}$ requires the multiplier to be constant on each joint shell, $C_1(e_1)+C_2(e_2)=C_{12}(e_1+e_2)$. A single total energy $E$ constrains $C_1$ and $C_2$ only along the line $e_1+e_2=E$. At fixed controls, assume differentiability on a product of connected open intervals. Varying the division gives $C_1'(e_1)=C_2'(e_2)$. Since the energies vary independently across shells, both derivatives are constant, so that $C_i(e_i)=a e_i+b_i$. Conversely $e^{aE+b_1+b_2}$ cancels on normalization. At fixed $E$, $\partial_e\log P_{12}(e|E)=\beta_1(e)-\beta_2(E-e)$. Contacts on overlapping intervals thus leave a common shift $a$ in the surface inverse temperatures of all bodies connected in this way. Work protocols can further constrain this freedom.

\textit{Calibration.} A calibrated continuous probe fixes $a$. Reweighting only the body at fixed $X,E,\lambda$ replaces the distribution $p(u)$ of the probe energy in Eq.~\eqref{eq:probe} by one proportional to $e^{C(E-u,\lambda)}p(u)$. Normalizing each shell while keeping its weight in the energy measure leaves all predictions unchanged. With the probe and the product rule fixed, reweighting the body changes the predicted distribution of $u$ unless $C(E-u,\lambda)$ is constant almost surely under $p$. The observed $p(u)/g(u)$ therefore fixes the relative weights on the sampled interval where $g>0$. A fixed gap $\epsilon$ cannot detect shifts satisfying $C(E-\epsilon)=C(E)$. Arbitrarily small gaps remove this ambiguity on a connected interval.

Thus $C$ is a gauge freedom for isolated shell probabilities, but contact limits it. At fixed $\lambda$, fitting a prescribed surface inverse temperature requires its shift $\partial_E C$ to be independent of $X$ and consistent with any contact data. Nor can a reweighting remove the cycle in Eq.~\eqref{eq:heat-triangle}: as long as it keeps the signs of the transfers, no temperatures order them. Changing the energy assignment (Appendix~\ref{sec:thermometry}) is a separate operation.

\section{Energy and entropy assignments compatible with thermometry}
\label{sec:thermometry}
The Clausius relation~\eqref{eq:clausius} contains $\beta_0(E_Y)$, whereas a thermometer reads $\beta_Y$, because part of the energy that it takes up comes out of the share assigned to $X$. When a small-gap probe takes up energy $\epsilon$ at fixed $X$ and $\lambda$, Eq.~\eqref{eq:beta-distinct} gives to first order $\Delta E_Y=-\epsilon\,\partial_E E_Y$ and $\beta_0(E_Y)\,\Delta E_Y=-\beta_Y\epsilon$: the change in $\log\Omega_{XE}$ is $\beta_0$ times the energy change assigned to $Y$, or $\beta_Y$ times that of $X$ and $Y$ together. To measure $\beta_0(E_Y)$ directly we could couple the probe to the reference bath at $E_Y$, if such a bath can be realized.

Suppose first that we change only the division of energy, and keep the entire entropy $S=\log\Omega_{XE}(X,E;\lambda)$ assigned to the bath. Wherever $S$ is smooth and $\beta_Y=\partial_E S\ne0$, the surface temperature can appear in the Clausius relation only if $\dd S=\beta_Y\,\dd\widehat E_Y$ for a state function $\widehat E_Y$ and independent variations of $X$, $E$ and $\lambda$. The coefficients of $\dd E$ give $\widehat E_Y=E-h(X;\lambda)$ for some $h$, and hence $\dd S=0$ at fixed $E-h$. Locally we then have $\Omega_{XE}(X,E;\lambda)=\omega(E-h(X;\lambda))$, and conversely this form gives the required relation. Changing the energy assignment alone therefore suffices locally if and only if varying $X$ or $\lambda$ merely shifts the CPV curve along the energy axis. This test needs no reference bath; imposing Eq.~\eqref{eq:matching} also fixes the common curve to that of the reference, up to the energy zero.

Even a factor independent of energy can spoil this property. Take Eq.~\eqref{eq:product-count} with $\Omega^0_{XE}(\epsilon)=C\epsilon^k$, $k>0$, and put $E_b=E-h_X>0$. Then $\beta_Y=k/E_b$ and $\dd S/\beta_Y=\dd E_b+(E_b/k)\,\dd\sigma_X$. If we first increase $E_b$ by $\Delta E_b$ and then $\sigma_X$ by $\Delta\sigma_X$, the integral exceeds that for the reverse order by $\Delta E_b\,\Delta\sigma_X/k$, although the endpoints are the same. We then have to divide the entropy as well as the energy. The CPV matching gives $E_Y=E_b\exp(\sigma_X/k)$ here. If instead we assign both the energy $h_X$ and the internal entropy $\sigma_X$ to $X$, the bath has energy $E_b$ and entropy $\log\Omega^0_{XE}(E_b)$, and its inverse temperature $k/E_b$ agrees with the probe.

More generally, let $S_0(\epsilon)=\log\Omega^0_{XE}(\epsilon)$. On a branch where $\beta_0=S_0'$ is smoothly invertible and $\beta_Y$ lies in its range, we can match temperatures by solving $\beta_0(\widetilde E_Y)=\beta_Y$. With $\widetilde E_X=E-\widetilde E_Y$, $\delta\widetilde Q=-\dd\widetilde E_Y$ and the remaining entropy $s_X^{\rm int}=S-S_0(\widetilde E_Y)$ assigned to $X$, we obtain
\begin{align}
 \dd\widetilde E_X&=\dd E+\delta\widetilde Q,\nonumber\\
 \dd S&=\dd s_X^{\rm int}-\beta_Y\,\delta\widetilde Q
       =-\beta_0(E_Y)\,\delta Q,
 \label{eq:temp-matching}
\end{align}
and Eq.~\eqref{eq:path-balance} holds with $\Delta s_X^{\rm int}-\int\beta_Y\,\delta\widetilde Q$ in place of $-\int\beta_0\,\delta Q$. In general $s_X^{\rm int}$ also depends on $E$, since $\partial_E s_X^{\rm int}=\beta_Y\partial_E\widetilde E_X$. If we require it to depend only on $X$ and $\lambda$, then $\widetilde E_X$ too is independent of $E$, and we recover the product form~\eqref{eq:product-count}. Temperature matching can, however, fail where CPV matching does not. For $\Omega^0_{XE}(\epsilon)\propto\exp(b\epsilon)$ with $b\ne0$, every reference energy matches $\beta_Y=b$ and no energy matches any other reading, whereas $S_0(E_Y)=S$ fixes $E_Y$ uniquely for every $S$ in the range of $S_0$. We therefore use the CPV matching of MDE~II. The choice does not affect the MDE or the fluctuation relations, because both assignments use the full CPV.

\section{Heat exchange between finite bodies}
\label{app:temperature-numerics}
\subsection{Currents in the diffusion model}
For Fig.~\ref{fig:temperature}(a,b) we discretize the energy $e$ of the smaller gas as $k\epsilon$, $k=1,\ldots,K-1$, with $K\epsilon=22\,\theta$ and $\epsilon=0.005\,\theta$. With $\pi_k\propto\Omega_{12}(k\epsilon)$, we take the rates from $k$ to $j=k\pm1$ to be $D((k+j)\epsilon/2)\sqrt{\pi_j/\pi_k}/\epsilon^2$, with reflecting ends. These rates satisfy detailed balance with respect to $\pi$ and give the diffusion of Eq.~\eqref{eq:two-body-current} in the continuum limit. For the two couplings we use $D_A/D_0=[E_2/(20\theta)](2\theta/E_1)^{1/2}$ and $D_B/D_0=[E_1/(2\theta)](20\theta/E_2)^{1/2}$, where the subscript denotes the faster observable in Eq.~\eqref{eq:kubo-D}. Starting at $E_1=1.7\,\theta$, we evolve with the slow modes of the symmetric tridiagonal representation of the generator and plot $-\KL(P_t\|\pi)$ in panel~(b). At the first plotted time, $D_0t/\theta^2=0.01$, every omitted mode has decayed by at least a factor $e^{60}$. For $\epsilon/\theta=0.01$, $0.005$ and $0.0025$ the current for $D_A$ changes sign at the dimensionless times $0.404655$, $0.404661$ and $0.404663$. The continuum equilibrium expectation of $\beta_1-\beta_2$ vanishes by integration of $\partial_e\Omega_{12}$, whereas the grid leaves an $O(\epsilon)$ offset. Subtracting the grid equilibrium value from the time-dependent expectation gives probe crossings at $0.2434$, $0.2440$ and $0.2443$ for $D_A$, and at $1.869$, $1.875$ and $1.878$ for $D_B$; without the subtraction the latter are $2.00$, $1.94$ and $1.91$.

\subsection{Initial flux at an elastic contact}
\label{app:elastic-contact}
The initial current through the elastic contact of Sec.~\ref{sec:contact-current} can change sign with the orientation of the contact, but only if the two kinetic temperatures are close, Eq.~\eqref{eq:elastic-window}. Let $x$ and $y$ be the components of the mass-weighted velocities of one disk in each gas along the chosen coordinate directions. At preparation they are independent, and on a shell of $N_i$ disks with no momentum constraint a component $z$ has density proportional to $(2E_i-z^2)^{N_i-3/2}$ on $|z|<\sqrt{2E_i}$. Integration by parts gives
\begin{equation}
 \langle z f(z)\rangle=\langle \tau_i(z)f'(z)\rangle,\qquad
 \tau_i(z)=\frac{2E_i-z^2}{2N_i-1}.
 \label{eq:shell-ibp}
\end{equation}
The reflecting patch can be a finite part of a plane $a\sqrt{m_1}\,q_1-b\sqrt{m_2}\,q_2=\mathrm{const}$ inside the allowed configuration region; both sides are accessible and the patch has zero thickness. Put $g=ax-by$ and $h=bx+ay$. Reflection takes $g$ to $-g$ and leaves $h$ unchanged. Hence $\Delta E_1=-2abgh$, and the incoming flux from the two sides weights a velocity by $|g|$. Applying Eq.~\eqref{eq:shell-ibp} to $g|g|$ gives
\begin{align}
 J_1(0^+)/\mathcal A
 &=\langle |g|\,\Delta E_1\rangle\nonumber\\
 &=4a^2b^2\langle |g|\,[\tau_2(y)-\tau_1(x)]\rangle ,
 \label{eq:elastic-current}
\end{align}
where $\mathcal A>0$ is the area of the patch per allowed configuration volume in mass-weighted coordinates. A one-sided hard-core collision gives half the velocity integral, by simultaneous velocity reversal, and its local mass-weighted normal has $a/b=\sqrt{m_2/m_1}$. For isotropic velocity shells, integrating over the contact geometry changes only the positive prefactor.

Write $\bar\tau_i=\langle |g|\tau_i\rangle/\langle |g|\rangle$. For fixed $r=|x|$, averaging over the signs gives a weight $w(r)=\langle\max(ar,b|y|)\rangle_y$, which increases weakly with $r$, while $w(r)/r$ decreases weakly. Since $\tau_1$ decreases with $r$, its average with weight $w$ lies between those with weights $r$ and 1, and the same holds for $|y|$. Integrating over the velocity sphere then gives the first of the relations
\begin{align}
 &\frac{2E_i}{2N_i+1}
 =\frac{\langle |z|\tau_i(z)\rangle}{\langle |z|\rangle}
 \le\bar\tau_i\le\langle\tau_i\rangle=T_i^{\rm kin},\nonumber\\
 &\frac{2N_1}{2N_1+1}
 <\frac{T_2^{\rm kin}}{T_1^{\rm kin}}
 <\frac{2N_2+1}{2N_2},
 \label{eq:elastic-window}
\end{align}
where $T_i^{\rm kin}=E_i/N_i$ are the kinetic temperatures. The initial current changes sign as the orientation varies if and only if the second holds. Indeed, as $\lambda=a/b$ goes from 0 to infinity, $\bar\tau_2-\bar\tau_1$ goes from the lower bound for gas~2 minus the upper bound for gas~1 to the upper bound for gas~2 minus the lower bound for gas~1; the current itself vanishes at the endpoints. Inside this window there is exactly one reversal, because $\bar\tau_2-\bar\tau_1$ increases strictly with $\lambda$. To see this, put $r=|x|$ and $s=|y|$. After averaging over signs the weight is proportional to $\max(\lambda r,s)$, and the marginal weight of $r$ is $m(\lambda r)$, with $m(t)=\langle\max(t,s)\rangle_s$. Its derivative $\partial\log m/\partial\log\lambda$ is $t\,\Pr(s<t)/m(t)$ at $t=\lambda r$, which increases with $r$, since $m(t)/t$ is nonincreasing, and is nonconstant for every finite $\lambda>0$. Its covariance with the decreasing $\tau_1(r)$ in the weighted distribution is therefore negative, and $\bar\tau_1$ decreases strictly with $\lambda$. Interchanging the gases and replacing $\lambda$ by $1/\lambda$ shows that $\bar\tau_2$ increases strictly.

For Fig.~\ref{fig:temperature}(a), $\bar\tau_2/\theta\ge40.6/41>0.85\ge\bar\tau_1/\theta$, which proves the sign for all positive mass ratios. At $(E_1,E_2)/\theta=(1.98,20.02)$ the ratio $1.001/0.99$ lies inside the window. Integrating the incident flux over the two velocity shells gives a mean gain per encounter of $-0.000455\,\theta$ at $\lambda=0.1$ and $0.00811\,\theta$ at $\lambda=10$.

\subsection{A particle in a uniform gravitational field}
\label{app:box-cycles}
We measure energy in units of $mgL$. For the box let $s=E_A+n\theta$ and $z=\max(s-1,0)$. Integrating $(s-e)^k\min(e,1)$ from 0 to $s$ gives $(s^{k+2}-z^{k+2})/[(k+1)(k+2)]$, and the ratio for $k=n$ and $n-1$ gives the final mean energy of the gas. Hence
\begin{equation}
 Q_{A\leftarrow G_n}=n\theta-
 \frac{n}{n+2}\frac{s^{n+2}-z^{n+2}}{s^{n+1}-z^{n+1}} .
 \label{eq:box-transfer}
\end{equation}
Figure~\ref{fig:temperature}(c) uses the zero of Eq.~\eqref{eq:box-transfer} and $u_A=2\theta-1/(\exp(1/\theta)-1)$. The box also gives a cycle. At $E_A=0.867$ and $\theta=1/2$, A gains $0.01086$ from $G_2$ and loses $0.01698$ to $G_{20}$ on average. With $B=G_2$, $C=G_{20}$ and $(E_A,E_B,E_C)=(0.867,0.990,10.100)$, the mean transfers from B to A, A to C and C to B are $0.006998\ldots$, $0.011006\ldots$ and $1/55$ respectively.

The corner in $\Omega_A$ plays no essential role. Let the box instead extend upwards with horizontal width $w_0(1+2y/L)$ at height $y\ge0$. In two dimensions the momentum integral on a shell is constant wherever the position is accessible, and integrating the width up to the turning height gives $\Omega_A(e)\propto e(1+e)$, which increases strictly and whose logarithm is strictly concave for $e>0$. Integrating the two powers separately yields
\begin{equation}
 Q_{A\leftarrow G_n}=
 \frac{2s(n+3+3s)}{(n+3)(n+2+2s)}-E_A .
 \label{eq:wedge-transfer}
\end{equation}
For gases $B=G_2$ and $C=G_{10}$ and the initial energies $E_A=31/25$, $E_B=1$ and $E_C=499/100$, the mean transfers are $Q_{B\leftarrow A}=11/6625$, $Q_{C\leftarrow B}=1/600$ and $Q_{A\leftarrow C}=2811/1589900$, a cycle in the opposite direction, in which A gives heat to B, B to C and C to A. Both examples assume that the contact allows the joint shell to be sampled. The isolated particle need not explore its own shell.

\subsection{Heat exchange between polar gases}
\label{app:polar-gases}
We use $\theta_0=2\mu\mathcal E/3$ as the energy unit. For a rigid linear molecule of moment of inertia $I$ the rotational kinetic energy is $(p_\alpha^2+p_\phi^2/\sin^2\alpha)/(2I)$, where $\phi$ is the azimuth. Integrating over the five momenta gives a factor $\beta^{-5/2}\sin\alpha$, and $\sin\alpha\,\dd\alpha$ is proportional to $\dd v$ for $v=3(1-\cos\alpha)/2$. The partition function of A is therefore $Z_A(\beta)\propto\beta^{-25}(\int_0^3 e^{-\beta v}\,\dd v)^{10}=\beta^{-35}(1-e^{-3\beta})^{10}$, and its canonical mean energy at temperature $\theta=1/\beta$ is $u_A=35\theta-30/(\exp(3/\theta)-1)$. Expanding the last factor of $Z_A$ and inverting the Laplace transform gives $\Omega_A(e)\propto W_{34}(e)$, where, with $x_+=\max(x,0)$,
\begin{equation}
 W_k(s)=\sum_{j=0}^{10}(-1)^j\binom{10}{j}(s-3j)_+^k.
 \label{eq:polar-weight}
\end{equation}
Since $\int_0^e W_{34}(x)\,\dd x=W_{35}(e)/35$, the volume temperature, which equals the kinetic temperature, is $W_{35}(e)/[35W_{34}(e)]$. Let $g$ be the initial energy of the gas in zero field and $y$ its final energy. Put $s=E_A+g$ and take $n=15$ for B or $50$ for C. The density of $y$ is proportional to $y^{n-1}W_{34}(s-y)$, and integrating each term gives
\begin{align}
 \langle y\rangle&=\frac{n}{n+35}\frac{W_{n+35}(s)}{W_{n+34}(s)},\nonumber\\
 \langle y^2\rangle&=\frac{n(n+1)}{(n+35)(n+36)}
 \frac{W_{n+36}(s)}{W_{n+34}(s)} .
 \label{eq:polar-moments}
\end{align}
The mean heat received by A is $g-\langle y\rangle$, and setting this to zero at $g=n$ gives Eq.~\eqref{eq:neutral-polar}. For B and C together, the energy fraction $E_B'/(E_B+E_C)$ has the beta distribution of Sec.~\ref{sec:cyclic-heat} with parameters $15$ and $50$, giving $Q_{B\leftarrow C}=3/650$ at the energies in Fig.~\ref{fig:temperature}(d).

In the order of Eq.~\eqref{eq:heat-triangle}, the standard deviations of the transfers are $3.1312$, $4.3119$ and $3.3720$. For the first pair, about $6.0\times10^6$ independent final samples would give a standard error of one third of the mean. Correlations along one trajectory would have to be taken into account. The signs also persist if each initial energy is drawn independently and uniformly within $10\%$ of its specified value and each gas is prepared microcanonically at the energy drawn: averaging the conditional means over these intervals gives $0.001354$, $0.009380$ and $0.004615$ in the same order.

\subsection{Zero mean heat exchange and the power-law criterion}
\label{app:gas-criterion}
For a general body A of initial energy $a$, define $Q_n(a,\theta)=Q_{A\leftarrow G_n}$. The equilibrium weight of its final energy $e$ is proportional to $\Omega_A(e)[1-(e-a)/(n\theta)]_+^{n-1}$, with zero weight for $e>a+n\theta$. Let $\langle\cdot\rangle_\theta$ denote the canonical average for A and $v=(e-a)/\theta$. Relative to the canonical weight, and apart from a constant, the gas contributes $\exp(v)(1-v/n)_+^{n-1}=1+(v-v^2/2)/n+O(n^{-2})$ at fixed $v$. This expansion can be integrated for the normalization and the first moment, uniformly for $a$ near $u_A$ and $\theta$ in compact subintervals of the stated temperature interval. Indeed, $v$ is bounded below; up to $v=n^{1/4}$ the remainder is bounded by a constant times $(1+|v|^4)/n^2$; and above this cutoff the gas factor is bounded by $\exp(v/n)\le \exp(1)$ on its support, while the canonical tail is exponentially small in $n^{1/4}$ because the partition function is finite at a slightly higher temperature. Differentiation in $a$ gives the same control, with the power of the gas factor reduced by one.

Put $u=u_A(\theta)$, $C=C_A(\theta)$ and $\delta=a-u$, and let $\kappa_j$ be the canonical energy cumulants, with $\kappa_2=\theta^2 C$ and $\kappa_3=\theta^2\dd\kappa_2/\dd\theta$. Expanding the normalized mean gives
\begin{align}
 Q_n&=-\delta+\frac{\operatorname{Cov}_\theta(e,v-v^2/2)}{n}
       +O(n^{-2}),\nonumber\\
 \operatorname{Cov}_\theta(e,v-v^2/2)
 &=\frac{\kappa_2}{\theta}-\frac{\kappa_3}{2\theta^2}
    +\frac{\delta\kappa_2}{\theta^2}\nonumber\\
 &=\delta C-\tfrac12\theta^2 C'(\theta).
 \label{eq:gas-cumulants}
\end{align}
The variance term cancels the part of the third cumulant present at constant heat capacity. Since $\partial_a Q_n=-1+O(n^{-1})$, the nearby zero is unique for sufficiently large $n$, and setting $Q_n=0$ yields Eq.~\eqref{eq:neutral-shift}. For an explicit cycle write $k=-\theta^2 C'(\theta)/2\ne0$, and choose A and the two gas temperatures as
\begin{equation}
 a=u+\frac{3k}{4n},\quad
 \theta_n=\theta-\frac{k}{8nC},\quad
 \theta_{2n}=\theta+\frac{k}{8nC}.
 \label{eq:cycle-construction}
\end{equation}
Equation~\eqref{eq:gas-cumulants} gives $Q_n(a,\theta_n)=k/(8n)+O(n^{-2})$ and $Q_{2n}(a,\theta_{2n})=-k/(8n)+O(n^{-2})$, and by Eq.~\eqref{eq:power-transfer}, $Q_{G_n\leftarrow G_{2n}}=k/(6C)$ exactly. Changing the sign of $k$ reverses all three arrows.

Finally, the absence of such cycles for all gas sizes requires $C_A=c$ to be constant on the open interval, with $c>0$ because the energy variance is nonzero. Then $u_A=E_*+c\theta$, and since $u_A=-\partial_\beta\log Z_A$ with $\beta=1/\theta$, $Z_A(\beta)=K_0 e^{-\beta E_*}\beta^{-c}$. By the uniqueness of the Laplace transform on an open interval, the density is $K_0(e-E_*)^{c-1}/\Gamma(c)$ above $E_*$ and zero below it. Its lower edge fixes $E_*=E_0$, which proves Eq.~\eqref{eq:power-criterion}.

\subsection{A cycle for the bounded spectra of Hilbert, H\"anggi and Dunkel}
\label{app:hhd-cycle}
Hilbert, H\"anggi and Dunkel~\cite{HilbertHanggiDunkel2014} compared several temperatures for a pair of bodies with the densities of states of their Eq.~(69b). We use the same family for three bodies, $\Omega_i(e)\propto e(\Lambda_i-e)$ for $0\le e\le\Lambda_i$ and zero outside this interval, where $\Lambda_i$ is the upper end of the spectrum of body $i$. For a pair with $s=E_i+E_j<\min(\Lambda_i,\Lambda_j)$, the weight of the energy $x$ of body $i$ is proportional to $x(s-x)(\Lambda_i-x)(\Lambda_j-s+x)$ on $[0,s]$. Integrating this polynomial and its first moment gives the mean heat received by $j$,
\begin{align}
 Q_{j\leftarrow i}&= E_i-\langle x\rangle
 =\frac{E_i-E_j}{2}+\frac{s^2(\Lambda_j-\Lambda_i)}{D_{ij}},\nonumber\\
 D_{ij}&=20\Lambda_i\Lambda_j-10s(\Lambda_i+\Lambda_j)+4s^2 .
 \label{eq:hhd-mean}
\end{align}
In a common energy unit let $\Lambda_A=98$, $\Lambda_B=151$ and $\Lambda_C=372$. For the initial energies $E_A=21$, $E_B=22$ and $E_C=23$, the three pairwise contacts give $Q_{C\leftarrow A}=25/33129$, $Q_{B\leftarrow C}=19/29873$ and $Q_{A\leftarrow B}=73/98143$, which would require $T_A>T_C>T_B>T_A$. The largest total energy of any pair is $45$, below the smallest value of $\Lambda_i/2$, which is $49$. Each density of states therefore increases strictly over the whole range sampled in these contacts, and its logarithm is strictly concave in the interior. The decreasing parts of the spectra play no role.

\section{Finite-size counting of collective phases}
\label{app:phase}
To obtain the CPV of the order parameter of $N$ phases, we count all independent phases at fixed collective vector $\bm Z=N^{-1}\sum_j(\cos\theta_j,\sin\theta_j)$. Let $\Omega_Z(\bm Z)$ be its CPV per unit Cartesian area, without normalization, and insert the Fourier representation of the two-dimensional delta function in Eq.~\eqref{eq:fiber}. The integral over each phase gives a factor $2\pi J_0(k)$, and the azimuthal integral over $\bm k$ gives $2\pi J_0(NRk)$, with $R=|\bm Z|$. Passing to the radial counting density we obtain
\begin{align}
 \Omega_Z(R)&=N^2(2\pi)^{N-1}\int_0^\infty k\,\dd k\,J_0(NRk)[J_0(k)]^N,\nonumber\\
 \Omega_R(R)&=2\pi R\,\Omega_Z(R),\qquad \int_0^1\dd R\,\Omega_R(R)=(2\pi)^N.
 \label{eq:bessel}
\end{align}
Where the integral does not converge absolutely, it is understood as a regularized Fourier inversion. For $N=1$ the amplitude has the singular CPV $2\pi\delta(R-1)$, and for small $N$ integrable singularities can occur; below we assume a regular density and finite entropy integrals. For fixed $0<R<1$ away from the endpoints, $N^{-1}\log\Omega_R=\log(2\pi)-I(R)+o(1)$, with $I(R)=hR-\log I_0(h)$ and $h$ determined by $R=I_1(h)/I_0(h)$. The fraction of uniform phases near an ordered state, $\Omega_R/(2\pi)^N$, is thus exponentially small in $N$, whereas $\Omega_R$ itself can grow with $N$.

For the Kuramoto model we evaluate the CPV numerically. Phases drawn independently from a von Mises distribution with concentration $h$, and rotated by a common uniform angle, have the density $I_0(hNR)/[2\pi I_0(h)]^N$ on the torus, which depends on the phases only through $R$. Weighting each sample by the ratio of the uniform density to this one, and combining several concentrations by multiple importance sampling, gives $\Omega_R$ also for ordered states that uniform sampling never reaches. The same weights, carried along the trajectories, give the transported CPV and the prepared ensemble at later times. For Fig.~\ref{fig:kuramoto} we use $h=0,1,2,3,5,8,12,20$ and $40$, with $4\times10^4$ samples each, for the CPV~\eqref{eq:bessel}, which then agrees with its saddle-point evaluation, including the Gaussian prefactor, to within $0.1$ in $\log\Omega_R$ up to $R=0.98$. The trajectories start from $4\times10^4$ uniform and $8\times10^4$ von Mises samples with $h=1.55$, of which $1.8\times10^4$ lie in the prepared shell, and are integrated by a fourth-order Runge--Kutta scheme with time step $0.05$. For the nominally continuous $R$, the MDE is estimated with $100$ bins of equal probability under $P_t$. Three independent sets of samples give estimates that differ by at most $0.07$ for $t\ge3$, and by up to $0.45$ near $t=1.25$, where $P_t$ lies in the sparsely sampled tail of $\Omega_t$; halving the time step changes them by less than $0.003$.

\section{Entropy and work protocols for the qubit}
\label{app:qubit-details}
We select the complete state of the qubit of Sec.~\ref{sec:qubit} together with the bare energy $E_Y$ of the bath. The CPV is then $\operatorname{Tr}_YP_{E_Y}=\nu_Y(E_Y)\,1_X$, where $P_{E_Y}$ is the projector on the energy shell of the bath, and it commutes with every operator of the qubit. The MDE follows from counting the realizations of an ensemble of copies, as in Sec.~\ref{sec:lift}. To leading order in $\mathcal N$, the number of realizations of $\mathcal N$ copies whose qubits are in the state $\rho$ is the dimension $e^{\mathcal NS(\rho)}$ of the typical subspace of $\rho^{\otimes\mathcal N}$~\cite{Schumacher1995} times $\nu_Y(E_Y)^{\mathcal N}$. Its logarithm per copy, $S_{\md}=S(\rho)+\log\nu_Y(E_Y)$, is Eq.~\eqref{eq:quantum-mde} for this CPV. For a large bath with inverse temperature $\beta=\partial_E\log\nu_Y$, $\log\nu_Y$ is linear over the energies that the qubit exchanges, and at weak coupling and mean total energy $E$ the mean energy of the bath is $E-\operatorname{Tr}(\rho H_X)$. Replacing the bath energy by this mean gives the functional $S^X_{\md}(\rho)=\log\nu_Y(E)-\beta F(\rho)$ of the qubit alone, in which the bath enters only through $\beta$ and $F$ is the nonequilibrium free energy~\cite{EspositoVdB2011}. For comparing qubit states we keep the additive reference $\log\nu_Y(E)$ fixed, although the energy of the actual qubit and bath may change when the drive extracts work. Up to a constant this functional is $-D(\rho\|e^{-\beta H_X})$, which is Eq.~\eqref{eq:quantum-mde} with the canonical counterpart of the CPV, at weak coupling $\operatorname{Tr}_Ye^{-\beta H}=Z_Ye^{-\beta H_X}$. It is maximal at the Gibbs state $\rho_{\rm eq}$, below which its deficit is $D(\rho\|\rho_{\rm eq})=\beta[F(\rho)-F(\rho_{\rm eq})]$.

\textit{Comparison with OE.} If we measure the qubit with rank-one projectors $M_x$ and also measure the bath energy, the OE, with the volumes $\operatorname{Tr}(M_x)\nu_Y(E_Y)$, exceeds this MDE by $H(p^M)-S(\rho)\ge0$, where $p^M_x=\operatorname{Tr}(M_x\rho)$ and $H$ is the Shannon entropy, with equality only in the eigenbasis of $\rho$~\cite{Safranek2019}. OE thermodynamics of open systems lets the basis change in time~\cite{StrasbergWinter2021}. In the eigenbasis of the current state it equals the MDE, through a measurement that follows the state and therefore does not disturb it. A measurement fixed in advance, for which the energy is the natural choice, gives instead the excess $C_{\rm coh}(\rho)$, which vanishes for every state diagonal in energy, including $\rho_{\rm eq}$. For a Bloch vector $\bm r$ it is $H\big((1+r_z)/2\big)-H\big((1+|\bm r|)/2\big)$, where $H(p)$ is the entropy of the distribution $(p,1-p)$, for $|{+}\rangle$ it is $\log2$, and for an equal superposition of $d$ levels it is $\log d$. For the thermal prior $\tau=e^{-\beta H_X}/Z$, the volumes in Eq.~\eqref{eq:generalized-oe} are proportional to $\operatorname{Tr}(M_x e^{-\beta H_X})$, and the common factor drops out of the deficit $D_M(\rho\|\tau)$. When $\rho$ and $H_X$ do not commute, even the best measurement on one copy then gives less than the quantum relative entropy, as the numbers in Sec.~\ref{sec:qubit} show.

\textit{Entropy balance.} Equation~\eqref{eq:qubit-balance} follows from the joint MDE of the qubit and the bath energy, $S_{\md}^{XE}=S(\rho_{XE})+\langle\log\nu_Y(E_Y)\rangle$, where $\rho_{XE}$ is the state of the qubit and the bath-energy record and includes the correlations between the two. Qubit and bath evolve unitarily. The maximal entropy compatible with the selected data equals their actual von Neumann entropy at preparation, where the bath is canonical and uncorrelated with the qubit, and bounds it from above at later times. As in Eq.~\eqref{eq:bare-exact}, the change of the joint MDE is therefore
\begin{equation}
 \Delta S_{\md}^{XE}=\Delta S(\rho)+\beta Q-D\big(\rho_{XE}\big\|\rho_1\otimes p^{\rm can}\big)\ge0,
 \label{eq:qubit-second}
\end{equation}
with $\rho_{XE}$ taken at the end and $p^{\rm can}$ the canonical distribution of the bath energy. The last term is $I(X{:}E_Y)+D(p_{E_Y}\|p^{\rm can})$. The second contribution is small when the heat shifts the canonical energy distribution only slightly, while the first depends on what the bath energy records about the qubit and can be finite even when no heat flows. The entropy production $\Delta S(\rho)+\beta Q$ is thus nonnegative, for a canonical bath of any size~\cite{EspositoLindenbergVdB2010}, and with the first law at fixed reference this gives Eq.~\eqref{eq:qubit-balance}, the quantum form of Eq.~\eqref{eq:min-work} read backwards.

\textit{Dephasing.} Now let the qubit dephase instead, through a coupling $\sigma_z\otimes B$ to the bath with $[B,H_Y]=0$, until the qubit alone is in $\rho_{\rm d}$. The coupling conserves the energies of qubit and bath separately. No heat flows, and the distribution of the bath energy does not change. Equation~\eqref{eq:qubit-second} then gives $\Delta S_{\md}=\log2-I(X{:}E_Y)$, the entropy of the qubit at a given bath energy, averaged over the bath energy. The MDE thus grows by the part of the coherence that is lost at fixed bath energy, which depends on where the phase is recorded and not on the size of the bath.

If $B$ varies within each energy shell of the bath, so that the qubit dephases at every fixed bath energy, the phase is recorded in unmonitored variables, $I(X{:}E_Y)=0$, and the MDE grows by $C_{\rm coh}=\log2$. This is the growth of the hidden information of Eq.~\eqref{eq:hidden-production} as the coherence passes into correlations with unmonitored variables. The work available from the qubit falls by $T\log2$, from $0.813\,T$ to $0.120\,T$ at $\beta\omega=1$. The work lost is thus $T$ times the MDE produced. If instead $B=f(H_Y)$, the phase that the qubit acquires is a function of the bath energy. Choosing $f$ so that two equally probable ranges of $E_Y$ take $|{+}\rangle$ to $|{+}\rangle$ and to $|{-}\rangle$ leaves the qubit alone in $\rho_{\rm d}$, but gives $I(X{:}E_Y)=\log2$ and $\Delta S_{\md}=0$. The phase is recorded in the bath energy, which is selected, and a phase flip conditioned on this energy returns the qubit to $|{+}\rangle$ without changing the energy of qubit or bath. No work is lost. The functional $S^X_{\md}$ of the qubit alone, like $S(\rho_X)$, grows by $\log2$ in both cases, because it describes an agent who does not read the bath energy. In neither case does the OE in the energy basis change, although in the first case the process destroys work that coherent control could have extracted.

\textit{A degenerate level.} When the CPV is not uniform on the selected states, the work follows the MDE and not the von Neumann entropy of the selected state. Let the excited level be $g$-fold degenerate, with its states unresolved by the drive and equilibrated among themselves. The CPV of the two selected levels is then $\nu_Y(E_Y)\,G$ with $G=\operatorname{diag}(1,g)$, and the equilibrium state is $\rho_{\rm eq}\propto\operatorname{diag}(1,ge^{-\beta\omega})$. The state with the excited level occupied has $S(\rho_X)=0$, but its MDE is larger by $\log g$ than that of the ground state at the same bath energy. The work extractable from this state is $\omega-T\log g+T\log(1+ge^{-\beta\omega})$, which is $0.858\,T$ for $g=2$ at $\beta\omega=1$. This is the maximum work~\eqref{eq:qubit-work} with $S(\rho)$ in $F$ replaced by $S(\rho_X)+\operatorname{Tr}(\rho_X\log G)$, the MDE up to a constant. Replacing the MDE by $S(\rho_X)$ would treat the occupied level as a pure state and overstate the work by $T\log g$, which no protocol extracts.

A possible experimental test would be to prepare a superconducting qubit or a nuclear spin alternately in $|{+}\rangle$ and $\rho_{\rm d}$ and to measure the mean work delivered to the drive in the respective optimal protocols of Sec.~\ref{sec:qubit}, whose difference gives $T\,C_{\rm coh}(\rho)$. For a state diagonal in the energy basis the MDE and the OE in that basis agree, and there is no such difference in work.

\end{document}